%% file: main.tex
\documentclass{article}

\PassOptionsToPackage{numbers, compress}{natbib}

 \usepackage[preprint]{neurips_2026}

\usepackage{microtype}
\usepackage{graphicx}
\usepackage{subcaption}
\usepackage{booktabs} 
\usepackage{longtable} 
\usepackage{hyperref}

\usepackage{amsmath}
\usepackage{amssymb}
\usepackage{mathtools}
\usepackage{amsthm}
\usepackage{tabularray}
\usepackage{color}
\usepackage[utf8]{inputenc}

\usepackage{algorithm}
\usepackage{algorithmicx}
\usepackage{algpseudocode}
\usepackage{xcolor}
\usepackage{upgreek}
\usepackage{tikz}
\usetikzlibrary{positioning, arrows.meta, shapes.geometric, fit, backgrounds, calc}
\usepackage{bm}
\usepackage{xspace}
\usepackage{textgreek}
\usepackage[capitalize,noabbrev]{cleveref}
\usepackage{multirow}
\usepackage{makecell}
\usepackage[utf8]{inputenc} 
\usepackage[T1]{fontenc}    
\usepackage{hyperref}       
\usepackage{url}            
\usepackage{booktabs}       
\usepackage{amsfonts}       
\usepackage{nicefrac}       
\usepackage{microtype}      
\usepackage{xcolor}         
\usepackage{wrapfig}
\usepackage{marvosym}

\newcommand{\framework}{$\mathit{\boldsymbol{\pi}\text{-Fold}}$}

\newcommand{\gridimg}[2]{%
    \begin{tikzpicture}[baseline=(image.base)]
        \node[inner sep=0pt] (image) {\includegraphics[width=0.24\linewidth]{#1}};
        \node[
            anchor=north west,
            fill=white,
            inner sep=1pt,
            xshift=1pt,
            yshift=-1pt,
            font=\footnotesize\sffamily
        ] at (image.north west) {#2};
    \end{tikzpicture}%
}

\newcommand{\showcomments}{1} 
\newcommand{\authcomment}[3]{%
\ifnum\showcomments=1
  {\textcolor{#2}{\textbf{[#1: #3]}}}%
\fi}

\usepackage[textsize=tiny]{todonotes}

\title{
Plausible Biomolecular Structure Prediction via Physics-informed Reinforcement Learning
}

\author{Tai Dang$^{1,2\,\raisebox{0.1ex}{\scriptsize\Letter}}$, Hieu Tran$^{1}$, Long-Hung Pham$^{3}$, Sang T. Truong$^{2}$, \\
\textbf{Jeffrey S. Glenn$^{2}$, Edward A Pham$^{2\,\raisebox{0.1ex}{\scriptsize\Letter}}$, Thang Luong$^{1\,\raisebox{0.1ex}{\scriptsize\Letter}}$}
  \thanks{Corresponding authors: \texttt{taitdang@stanford.edu}, \texttt{eapham@stanford.edu}, \texttt{thang@newturing.ai}} \\
    \\
$^1$New Turing Institute, $^2$Stanford University, $^3$Imperial College London\\
}

\begin{document}

\maketitle

\input{sections/1abstract}
\input{sections/2intro}
\input{sections/4preliminary}
\input{sections/5methods}
\input{sections/6results}
\input{sections/7humanresults}

\input{sections/8conclusion}
\input{sections/9acknowledgement}

\newpage
\bibliographystyle{plainnat}
\bibliography{bibliography}

\newpage
\input{sections/3relatedwork}
\input{sections/10appendix}


\end{document}

%% file: sections/1abstract.tex
\begin{abstract}
The latest advances of diffusion models in biomolecular structure prediction are still based on distance-based supervised training without adequately accounting for physically plausible interactions needed for real-world drug discovery. We introduce \framework{}, a novel physics-informed policy-based folding approach that augments reinforcement learning with physics-aware scoring functions for training biomolecular diffusion models. Specifically, we fine-tune co-folding models using Group Relative Policy Optimization and explicit physics-based rewards such as Rosetta all-atom energy, AutoDock Vina binding affinity, and ligand strain energy. Crucially, we demonstrate that these physics-based priors translate to enhanced performance on critical downstream prediction tasks. \framework{} achieves state-of-the-art results on SKEMPI for protein--protein mutation effects, CASP16 and OpenFE for protein--ligand binding affinities, Run-N-Poses for ligand geometric validity and interface quality across diverse structural fidelity metrics. On FoldBench, \framework{} achieves the best overall MolProbity score of 1.34, halving steric clashes and nearly eliminating rotamer outliers. Human evaluation further confirms that \framework{} generates structures that are meaningful for downstream drug discovery applications. Our code is available at \href{https://github.com/newturing/pifold}{github.com/newturing/pifold}.
\end{abstract}

%% file: sections/2intro.tex
\section{Introduction}
\label{intro} 
Accurate in silico prediction of biomolecular structures and interactions remains challenging in biology and drug discovery. High-fidelity models of protein--protein, protein--nucleic acid, and protein--small molecule complexes enable a mechanistic understanding of cellular processes and are central to structure-based therapeutic design. Recent advances in deep learning have dramatically improved structure prediction, culminating in models such as AlphaFold2 \cite{jumper2021highly} and its successors, which achieve near-experimental accuracy for many protein targets. Despite this progress, modeling interacting biomolecular systems remains substantially more challenging than single-chain folding.

Classical docking pipelines decouple the problem into receptor--ligand structure prediction followed by physics-based docking and scoring \cite{trott2010autodock, friesner2004glide, verdonk2003improved, kuntz1982geometric}. While these approaches encode physical parameters, they rely on rigid or weakly flexible representations and are sensitive to initialization and search heuristics. Conversely, modern end-to-end learning-based approaches offer improved robustness and scalability but often struggle to faithfully capture fine-grained physical interactions at the atomic resolution. A major step towards unified modeling of biomolecular assemblies is the emergence of co-folding foundation models. AlphaFold3 \cite{alphafold3} and contemporaneous systems such as RoseTTAFold-All-Atom \cite{baek2024rosettafold}, Boltz1\&2 \cite{boltz2024}, and Protenix \cite{bytedance2025protenix, protenix2026protenix} extend diffusion-based generative modeling to predict proteins, nucleic acids, and small molecules within a single framework. By framing structure prediction as conditional generative modeling over atomic coordinates, co-folding models unify folding and docking into a single inference procedure, achieving state-of-the-art performance on complex biomolecular benchmarks.

\begin{figure*}[t]
    \centering
    \includegraphics[width=0.99\linewidth]{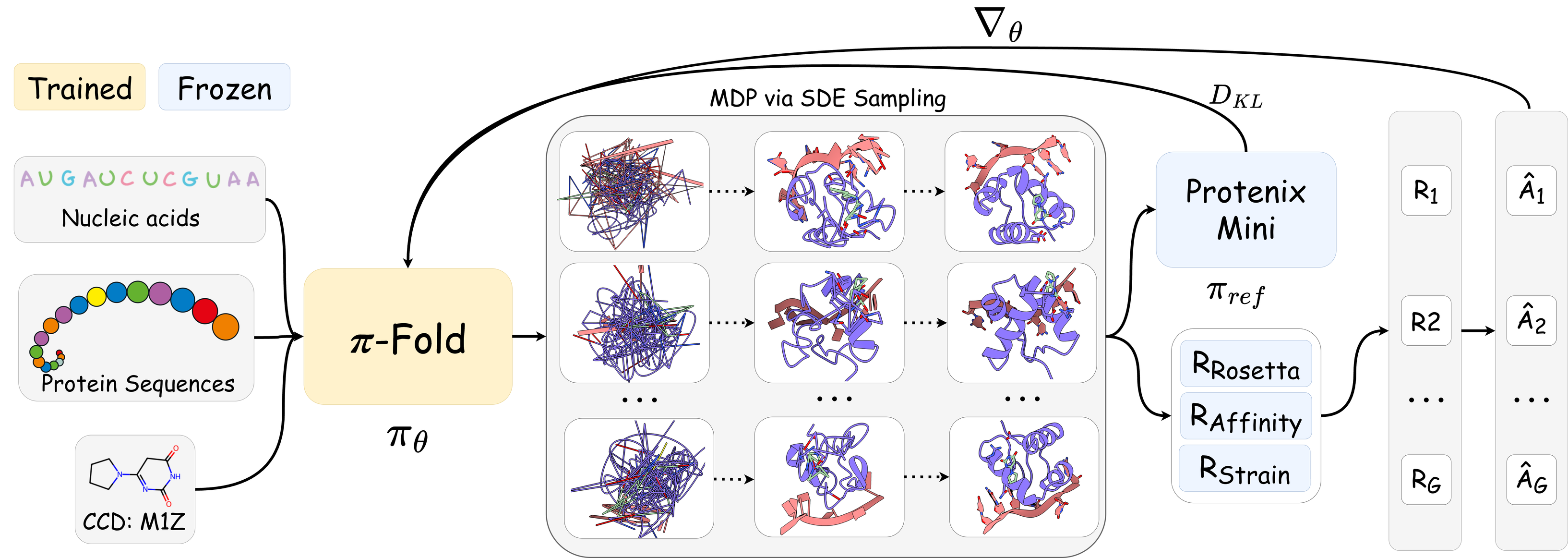}
    \caption{\textbf{\textit{\framework{}} overview.} Reverse diffusion is formulated as a Markov decision process, enabling optimization via GRPO. For each input sequence, $G$ candidate structures are sampled and evaluated using physics-based rewards, including Rosetta energy, Vina binding affinity, and RDKit Strain energy. These rewards guide policy updates toward physically plausible and strong-affinity conformations.}
    \label{fig:pipeline}
\end{figure*}

Recent analyses, however, have revealed important limitations of purely data-driven co-folding models. While excelling at predicting global poses and interaction sites, co-folding models can produce structures with implausible physical features such as steric clashes, strained geometries, or incorrect chemical bonds \cite{masters2025investigating}. More broadly, diffusion models trained via maximum likelihood are optimized to replicate the data distribution, rather than to optimize physically relevant energy functions. As a result, improvements in benchmark accuracy do not always translate to improved thermodynamic plausibility or binding affinity, particularly for protein--protein/protein--ligand systems.

In parallel, reinforcement learning (RL) has emerged as a powerful tool for fine-tuning large generative models using non-differentiable objectives and external feedback. Recent work~\cite{black2023training} has shown that diffusion model sampling can be formulated as a Markov Decision Process (MDP), enabling policy-gradient optimization over denoising trajectories. Such approaches have been successfully applied in image generation to optimize aesthetic rewards beyond likelihood-based training. In molecular modeling, RL has been primarily used for de novo design tasks, such as small-molecule generation using force-field energy rewards \cite{zhou2025guiding} and protein design \cite{wang2025proteinzero, su2025iterative, wang2024fine}. To the best of our knowledge, there have not been any studies that apply online policy-gradient RL to co-folding models.

In this work, we introduce \textbf{\framework{}}, a novel 
\underline{P}hysics-\underline{I}nformed policy-based \underline{Fold}ing approach
for high-fidelity biomolecular structure prediction. We formulate diffusion sampling as an MDP and optimize the policy using Group Relative Policy Optimization  (GRPO)~\cite{shao2024deepseekmath}. Our approach directly optimizes multiple physics-based reward functions, including Rosetta all-atom energy \cite{alford2017rosetta}, AutoDock Vina binding affinity \cite{trott2010autodock}, and ligand RDKit strain energy \cite{landrum2013rdkit}. By integrating these rewards into the generative process, we guide co-folding models towards structures with more authentic interactions, such as fewer steric clashes, correct chemical bondings, and enhanced binding affinity.

Empirically, our method improves the functional relevance of predicted conformations. On SKEMPI, our model-generated structures achieve higher Pearson correlation with experimentally measured binding affinity changes for protein–protein interaction mutations. Likewise, on OpenFE and CASP16 affinity benchmarks, AutoDock Vina evaluation of predicted 3D coordinates shows consistently stronger correlation with experimental binding affinities than existing approaches. In addition, \framework{} achieves state-of-the-art structural geometry on FoldBench, as measured by MolProbity scores across all biomolecule types, and attains state-of-the-art performance on Run-N-Poses and FoldBench protein–ligand benchmarks in PB-valid ligand metrics, free binding energy, and pocket quality measures, closely approaching ground-truth structures.

In summary, our main contributions are summarized as follows:
\begin{itemize}
    \item \textbf{Physics-Informed RL Framework:} We introduce \framework{}, to our knowledge the first to apply online policy-gradient RL with explicit physics-based rewards to co-folding models.
    \item \textbf{Downstream Predictions:} \framework{} produces structures that better align with experimental binding data, as evidenced by improved correlations on SKEMPI, OpenFE, and CASP16.
    \item \textbf{State-of-the-Art Structural Geometry:} \framework{} drastically improves global stereochemistry. It achieves an overall MolProbity score of 1.34, cuts steric clashes by over 50\%.
    \item \textbf{High Fidelity of Ligand Interfaces:} \framework{} improves protein--ligand interface quality across FoldBench and Run-N-Poses, achieving up to 68\% ligand validity, over 94\% clash-free structures, and the lowest predicted MM/GBSA scores.
\end{itemize}

%% file: sections/4preliminary.tex
\section{Preliminaries}\label{sec:preliminaries}
In this section, we provide a brief discussion of the mathematical formulation of Diffusion models and how the Diffusion sampling process can be formulated as a Markov Decision Process (MDP).

\textbf{Diffusion Models}: Given $x_T$ sampled from clean data distribution $p_{data}(x)$ with standard deviation $\sigma_{data}$. Considering the distribution $p(x, \sigma)$ by adding i.i.d Gaussian noise with the standard deviation $\sigma$ to the data (i.e the $p(x,\sigma_{max})$ is indistinguishable from pure Gaussian noise), the idea of diffusion is to sample a noisy sample $x_0 \sim \mathcal{N}(0, \sigma_{\max}^2 I)$, and sequentially denoise it into a clean sample $\hat{x}_T$ with noise levels $\sigma_0 = \sigma_{max} > \sigma_1 > ... > \sigma_T$ so that each noise level corresponding to $x_i \sim p(x_i,\sigma_i)$. Following the EDM framework \cite{karras2022elucidating}, the diffusion process is parameterized by the noise level, and the reverse-time dynamics can be solved through multiple numerical solvers. A denoising model $D_{\theta}$ is trained to estimate the score function of the noisy distribution $\nabla_x\log{p_t(x, \sigma)} \approx (D_\theta(x,\sigma) - x)/\sigma^2$

\textbf{Sampling as an MDP.} Following \citet{black2023training}, the denoising process of a diffusion model can be formulated as a Markov Decision Process (MDP) $(\mathcal{S}, \mathcal{A}, \rho_0, P, R)$. At time step $t \in \{0,\dots,T\}$, the state is defined as $s_t \triangleq (x_t, t, c)$, where $x_t \sim p(x,\sigma_t)$ denotes the noisy sample at noise level $\sigma_t$ and $c$ is the conditioning information. The action taken by the denoising model is $a_t \triangleq x_{t+1}$, and the policy is given by $\pi(a_t \mid s_t) \triangleq p_\theta(x_{t+1} \mid x_t, \sigma_t, c)$. The environment transition is deterministic given the action, $P(s_{t+1} \mid s_t, a_t) \triangleq \delta(x_{t+1}, t+1, c)$, since all stochasticity is captured by the policy. The initial state distribution is $\rho_0(s_0) \triangleq (x_0 \sim \mathcal{N}(0, \sigma_{\max}^2 I),\, t=0,\, c \sim p(c))$, corresponding to sampling from the maximum noise level. A reward is provided only at the terminal step, with $R(s_t) \triangleq r(x_T, c)$ if $t=T$ and $0$ otherwise, where $x_T$ is the final denoised sample at zero noise.

\textbf{GRPO for Diffusion Models.} Policy gradient optimization requires stochastic actions, motivating the replacement of deterministic ODE sampling with a reverse-time Stochastic Differential Equation (SDE) \citep{black2023training, liu2025flow}. To align generation with downstream objectives, GRPO~\cite{shao2024deepseekmath} avoids explicit value-function estimation by rolling out $G$ independent trajectories for each context $c$. Given terminal sequence-level rewards $R(x_T^i, c)$, GRPO computes a group-normalized advantage and broadcasts across all timesteps. The policy $\pi_{\theta}$ is updated by maximizing a clipped surrogate objective, regularized by a Kullback-Leibler (KL) divergence penalty to limit deviation from a reference policy $\pi_{\mathrm{ref}}$:

{
\footnotesize
\begin{align}
\label{preliminary:grpo_objective}
\mathcal{L}(\theta) &= \mathbb{E}_{c, \{ x_T^i \}_{i=1}^{G} \sim \pi_{\theta_{old}}} \Bigg\{ \frac{1}{G} \sum_{i=1}^{G} \frac{1}{T} \sum_{t=0}^{T} \Big( \min \big( r_t^i(\theta) \hat{A}^i, \operatorname{clip}( r_t^i(\theta), 1 - \epsilon, 1 + \epsilon ) \hat{A}^i \big) \Big) - \beta D_{KL}(\pi_{\theta} \,||\, \pi_{\mathrm{ref}}) \Bigg\},
\end{align}
}

where $r_t^i(\theta) = \frac{{p}_{\theta}(x_{t+1}^i|x_t^i,c)}{p_{\theta_{old}}(x_{t+1}^i|x_t^i,c)}$ is the step-wise importance ratio. Because the SDE transitions are Gaussian with fixed variance $\sigma^2I$, the KL penalty simplifies to a $L_2$ distance: $D_{KL} = \frac{\| \mu_\theta - \mu_{ref} \|^2}{2\sigma^2}$.

%% file: sections/5methods.tex
\section{\texorpdfstring{$\boldsymbol{\pi}$-Fold}{pi-Fold}}
\label{methods:pifold}
In this section, we present \textbf{\textit{\framework{}}}, our RL framework for physics-informed biomolecular structure prediction. Building upon the MDP formulation described in Section \ref{sec:preliminaries}, we adapt the AlphaFold3-style architecture for policy gradient optimization. Specifically, to provide the tractable action stochasticity required by GRPO, we replace the base model's standard sampler with a reverse-time Euler-Maruyama SDE during training \cite{crowson_kdiffusion_2022}. We then guide this exploration using a composite biophysical reward function. An overview of the full pipeline is shown in Figure~\ref{fig:pipeline}, and we provide pseudocode for the full training procedure in Appendix~\ref{appendix:training}.

\subsection{Reward Design}
\label{methods:reward}
\textit{A key contribution of this work is the design of physics-based rewards suitable for RL optimization of structure prediction}. These rewards are derived from well-established principles from computational chemistry, enabling direct evaluation of structure quality. We combine three complementary reward signals to guide the model toward energetically favorable and geometrically valid structures.

\textbf{Structure reward}: We leverage the established \texttt{beta\_jan25} Rosetta energy function \cite{haddox2025using} as the primary structure quality metric. Following \citet{vazquez2024novo}, we increase the weight of hydrogen bonding interactions (\texttt{hbond\_sc} = 2.0) to emphasize meaningful interfacial contacts, and reweight electrostatics (\texttt{fa\_elec} = 1.4) to better capture affinity contributions. We further introduce a term (\texttt{cart\_bonded} = 0.5) to penalize deviations from ideal bond geometry. While these modifications improve the physical fidelity of the underlying energy model, raw Rosetta scores still scale with structure size, complicating optimization across complexes. We address this by first defining the per-residue normalized score as $R_{\mathrm{r_{norm}}}(x_T, c) = \frac{f_{\mathrm{beta\_jan25}}(x_T, c)}{N_{\mathrm{res}}(c)}$. We then clip $R_{\mathrm{r_{norm}}}$ to a pre-defined range, and apply min-max normalization to $[0,1]$, yielding the final reward:
\begin{equation}
R_{\mathrm{Rosetta}}(x_T, c)
= 1 - \frac{R_{\mathrm{r_{norm}}}(x_T, c) - R_{\min}^{\mathrm{Rosetta}}}{R_{\max}^{\mathrm{Rosetta}} - R_{\min}^{\mathrm{Rosetta}}}.
\end{equation}

\textbf{Ligand rewards}: For protein-ligand interactions, we employ the Vina scoring function \cite{trott2010autodock} to measure binding affinity. However, since the Vina function does not penalize distorted geometries, optimizing solely for binding affinity can produce ligand conformations with incorrect bond lengths or torsion angles that nonetheless score favorably. \textit{Our contribution:} We introduce a strain energy penalty, computed via RDKit's Universal Force Field \cite{landrum2013rdkit}, to ensure geometric validity. This energy measures the difference between the ligand's predicted conformation energy and its relaxed global minimum, meaning the ligand must incur an energetic cost to adopt that binding conformation. This prevents reward hacking, in which the model produces strong affinity but physically implausible ligand poses. We provide the pseudocode for the strain reward in Algorithm \ref{appendix:strain_algorithm}. Both of these rewards are also subject to clipping, and apply min-max scaling to the range $[0,1]$ to ensure training stability, where the normalized components are defined as

\begin{align}
R_{\mathrm{Affinity}}(x_T, c)
&= 1 - \frac{ R_{\mathrm{Vina}}(x_T, c) - R_{\min}^{\mathrm{Vina}} }
{ R_{\max}^{\mathrm{Vina}} - R_{\min}^{\mathrm{Vina}} }, \quad
R_{\mathrm{Strain}}(x_T, c)
= 1 - \frac{ R_{\mathrm{UFF}}(x_T, c) - R_{\min}^{\mathrm{UFF}} }
{ R_{\max}^{\mathrm{UFF}} - R_{\min}^{\mathrm{UFF}} }.
\end{align}

with the final reward being the weighted combination of the three reward objectives
\begin{align}
\label{eq:combined_reward}
R = w_{\text{Rosetta}} \, R_{\text{Rosetta}}
  + w_{\text{Affinity}} \, R_{\text{Affinity}}
  + w_{\text{Strain}} \, R_{\text{Strain}}.
\end{align}

\subsection{Training Datasets}\label{methods:training}
\textbf{PDB dataset.} To prevent data leakage and ensure a fair comparison with established baselines, we strictly adhere to the AlphaFold3 training data cutoff, sourcing experimentally determined structures deposited in the Protein Data Bank (PDB) before September 30, 2021. The PDB is an invaluable resource, and the global folds our model learns are drawn directly from it. The difficulty lies instead at the level of local geometry: experimental depositions vary in resolution and in the extent of stereochemical refinement. Training generative models to maximize the likelihood inherently forces the model to replicate the noise, experimental artifacts, and often leads to predicted structures with unphysical atomic clashes and degraded ligand geometries. As detailed in Appendix \ref{exp:pdb_quality}, our analysis of wwPDB validation reports reveals that only 10--15\% of the database meets strict, high-quality biophysical thresholds (e.g., Clashscore $\le 10$, Resolution $< 2.5$\,\AA). This scarcity of high-quality data provides the motivation for our physics-informed reinforcement learning framework and necessitates the creation of higher-quality, augmented training distributions as detailed below.

\textbf{ph4 dataset.} To address the limited ligand diversity in the PDB, we generate synthetic 3D protein--ligand complexes (the ph4 dataset) via pharmacophore alignment of Papyrus protein--ligand interaction data \cite{bequignon2023papyrus}, which contains approximately $260{,}000$ active ligands across $1{,}300$ unique proteins. To prevent leakage into the evaluation sets, we retain only bioactivity data collected before 2020 with sufficiently strong activity (pChEMBL $> 5$). For each bioactivity record, we use the corresponding UniProt ID to retrieve PDB structures of the target protein deposited before the AlphaFold3 cutoff (September 30, 2021); from these we generate multiple pharmacophore feature sets, often covering different pockets of the same protein. Each ligand's 3D conformations are aligned to all pharmacophore sets of its target and scored by both pharmacophore overlap and AutoDock Vina, allowing different ligands of the same protein to occupy distinct pockets---effectively mimicking blind docking at substantially higher efficiency. The resulting dataset contains approximately $120{,}000$ unique ligands. We then filter ligands by a maximum Tanimoto similarity of $0.3$ to any ligand in the full PDB (through a 2025 snapshot, which therefore excludes the FoldBench and Run-N-Poses evaluation ligands), and select up to four ligands per protein, yielding $60{,}000$ protein--ligand pairs. This ensures the ph4 set introduces no ligand overlap with the evaluation benchmarks. 

\textbf{Monomer dataset.} Second, to encourage the RL framework to model beyond known protein-ligand interactions, we construct a BindingDB-PDB pairings dataset. BindingDB \cite{Liu2024BindingDB} ligands are filtered to a representative set as follows: activity threshold of $ < 10 \mu M$ in $K_i$, $K_d$, $IC_{50}$, or $EC_{50}$; satisfying REOS physicochemical rules \cite{Walters1999REOS}; and taking at most 100 ligands for each protein target (sorted by activity), yielding $~200,000$ unique ligands. The ligands then undergo further Tanimoto similarity filtering, yielding $~125,000$ unique ligands. PDB structures (pre-9/2021) are pre-clustered (40\% sequence identity cutoff), and two representative sequences from each cluster are randomly selected to serve as target protein monomers. The ligands and proteins are then stochastically paired with the monomers, yielding $78,000$ unique datapoints.

All target protein sequences used in both the ph4 and monomer datasets are drawn from PDB structures deposited before the AlphaFold3 cutoff; we verified that 100\% of these sequences fall within the cutoff, so our synthetic data introduces no protein unseen by AlphaFold3 or Protenix, and any homology to the evaluation targets is homology the baselines already had.

%% file: sections/6results.tex
\section{Empirical Evaluation}
\subsection{Experimental Setup}\label{subsec:setup}
\paragraph{Implementation Details.} We initialize our model from Protenix Mini 0.5 (130M) \cite{gong2025protenix} and train for a total of 28,000 steps using the AdamW optimizer. We apply cosine annealing with 1,000 warm-up steps, a peak learning rate of $1.5 \times 10^{-5}$, and a batch size of 32 distributed across 16 NVIDIA H100 GPUs. The training dataset is a mixture of 50\% PDB structures, 25\% synthetic pharmacophore (ph4) data, and 25\% BindingDB monomer data, enabling the model to simultaneously learn structural correctness, diverse ligand and protein landscapes, and pocket variability. During training, only the diffusion module is updated, while all other model components remain frozen. 

For the composite reward (Equation \ref{eq:combined_reward}), we set the weights to $w_{\text{Rosetta}} = 1.0$, $w_{\text{Affinity}} = 1.0$, and $w_{\text{Strain}} = 0.3$. We use two separate values of $\beta$ for the KL divergence in Equation \ref{preliminary:grpo_objective}: $\beta_{\text{ligand}} = 1 \times 10^{-5}$ for the ligand and $\beta_{\text{structure}} = 2 \times 10^{-3}$ for the structure. Empirically, applying weaker KL regularization to the ligand allows it to explore different poses within the binding pocket, improving the recovery of binding interactions. In contrast, using the same KL coefficient for both ligand and structure can lead to rigid pockets, reducing conformational flexibility and potentially degrading predicted binding quality and structural geometry. During rollouts, we sample $G=24$ structures per input, using 4 Pairformer recycling cycles and 20 reverse diffusion steps, with the GRPO clipping parameter set to $\epsilon = 0.25$. Full configuration details are provided in Table \ref{appendix:training_config}.

\paragraph{Evaluation Setup.} We evaluate our models across three distinct domains, prioritizing their utility in downstream biophysical tasks before assessing global structural fidelity and local interface quality. 

First, to assess generalization to experimentally grounded settings, we evaluate the models on downstream biophysical tasks by feeding their explicitly predicted 3D coordinates without relaxation into established scoring functions. For mutation-driven effects, we use SKEMPI \cite{jankauskaite2019skempi} following PPIformer split \cite{bushuiev2023learning}, a dataset containing approximately 210 experimentally measured changes in binding free energy ($\Delta\Delta$G) upon interfacial point mutations. We score the generated 3D structures using the CATH-DDG model \cite{yu2025cath}. For binding affinity prediction, we evaluate on CASP16 \cite{gilson2026assessment} (140 protein--ligand complexes) and OpenFE \cite{Baumann2025OpenFreeEnergy} (873 measurements). The predicted 3D coordinates are scored using Gnina \cite{mcnutt2021gnina}, which combines a CNN affinity model with empirical scoring terms, jointly capturing affinity and geometric plausibility of the pose. For all downstream tasks, we report the Pearson correlation between these structurally derived evaluations and the true experimental values.

Second, to evaluate general structural geometry and physical fidelity, we use the FoldBench \cite{xu2025benchmarking} (1,522 diverse biomolecules) and Run-N-Poses \cite{vskrinjar2025have} (2,600 complexes) benchmarks. In these datasets, overall structural validity is assessed using the MolProbity metrics \cite{chen2010molprobity}. Specifically, we measure the clashscore, which quantifies the number of severe, non-physical atomic overlaps per 1,000 atoms. We also report Ramachandran metrics, which assess whether protein backbone dihedral angles fall within energetically allowed regions, and rotamer metrics, which evaluate the conformational validity of amino acid side-chains. These metrics are synthesized into an overall MolProbity score, a weighted combination where lower values indicate better, physically realistic stereochemistry.

Finally, for precise protein--ligand interface quality, we measure ligand geometric integrity using the PoseBusters criteria (PB-valid) \cite{buttenschoen2024posebusters}. Interface thermodynamics are estimated via MM/GBSA (Molecular Mechanics/Generalized Born Surface Area) using Uni-GBSA \cite{yang2023uni}. Furthermore, physical packing quality is evaluated using Rosetta Interfaces to calculate geometric shape complementarity (SC), which measures the spatial fit between the ligand and pocket on a scale of 0 to 1 and buried surface area (BSA), which quantifies the total solvent-accessible area hidden upon binding.

\subsection{Results}
Although the SDE solver is used during training, all evaluations are conducted using the original AlphaFold3 sampling procedure, which we found empirically improved for evaluation. A detailed ablation study comparing the inference-time performance of the SDE and the default sampler is provided in Appendix \ref{appendix:extended_empirical}. For fair comparison, we generate 20 samples per target for each model (4 random seeds, each producing 5 diffusion samples) and select a single best structure for evaluation. For all models, structures are selected via best-of-$N$ based on each model's own confidence score.

\begin{figure}[t]
    \centering
    \includegraphics[width=1.0\linewidth]{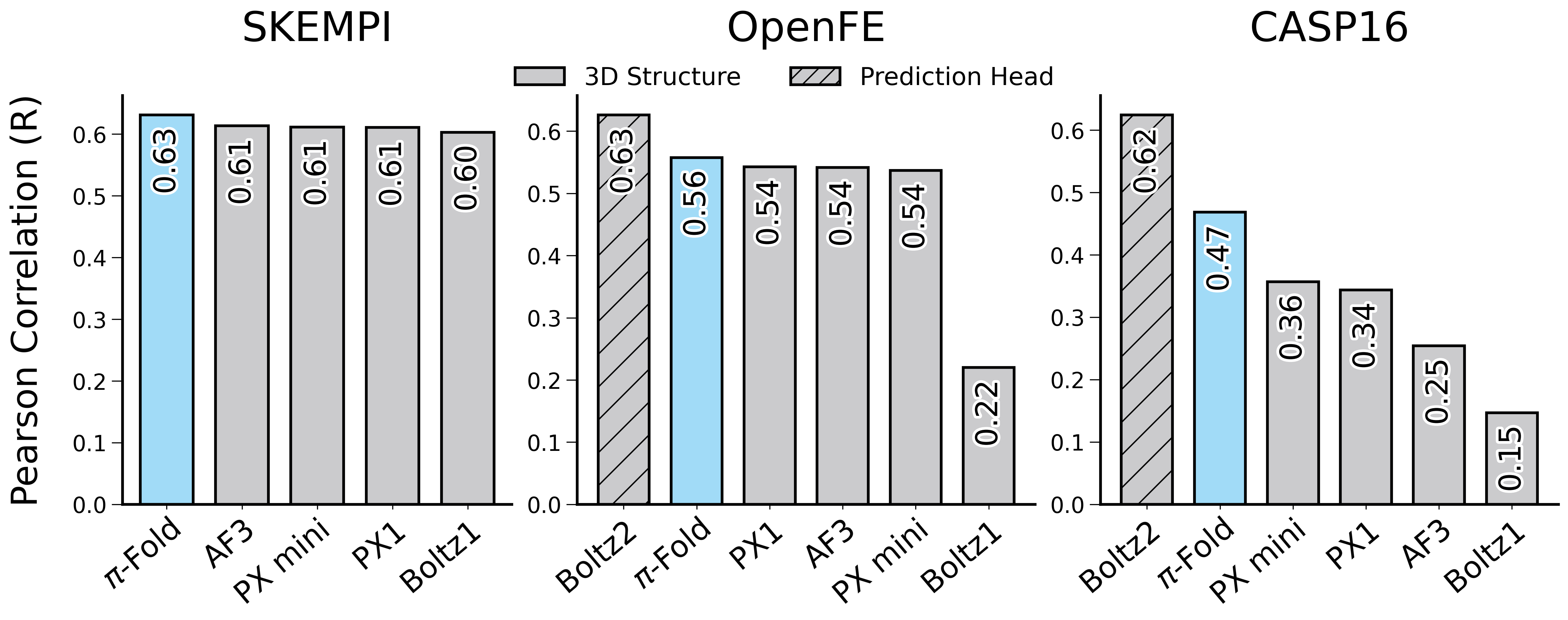}
    \caption{Performance on mutation effect and binding affinity benchmarks. Pearson correlation ($R$) across SKEMPI (protein–protein mutation $\Delta\Delta$G), OpenFE, and CASP16 (protein–ligand binding affinities). For SKEMPI, correlation is computed by evaluating the generated 3D structures with CATH-DDG, where $\pi$-Fold achieves the highest performance ($0.63$). For the OpenFE and CASP16 ligand benchmarks, the predicted 3D atomic coordinates from all models—except Boltz2—are evaluated using the Gnina scoring function. Note that Boltz2 correlations are derived directly from its internal confidence prediction head rather than structure-based Gnina scoring. Among all methods relying purely on the biophysical quality of generated 3D geometries, $\pi$-Fold (blue) consistently outperforms baseline models, demonstrating that physics-informed training yields structural conformations better suited for downstream biophysical analysis.}

    \label{fig:affinity_correlation}
\end{figure}

\textbf{Generalization to Downstream Biophysical Tasks.} As shown in Figure \ref{fig:affinity_correlation}, on the SKEMPI benchmark, we evaluate the models' ability to capture the energetic consequences of protein--protein interface mutations. This is a notoriously difficult downstream task for generative models, as it requires resolving highly subtle backbone shifts and precise side-chain repacking to accurately predict changes in binding free energy ($\Delta\Delta$G). As detailed in the extended statistical analysis (Table \ref{tab:downstream_metrics}), \framework{} generates structures that yield the highest Pearson correlation with experimental $\Delta\Delta$G shifts ($R=0.631$), outperforming both its initialization (PX Mini, $R=0.611$) and AlphaFold3 ($R=0.613$). Furthermore, \framework{} achieves highly competitive non-parametric rank correlations (Spearman $\rho = 0.564$) and maintains a centered Mean Absolute Error (MAE) of 1.288 kcal/mol, squarely matching the error bounds of established baselines. This confirms that the explicit optimization of Rosetta interaction energies during training successfully teaches the network to model fine-grained, mutation-driven steric and electrostatic redistributions at protein-protein interfaces.

For small-molecule binding, we evaluate generated structures using gnina's combined CNN--empirical score on the OpenFE and CASP16 datasets. It is important to note that Boltz-2 circumvents the need for high-quality 3D geometries by directly predicting affinity via an affinity head. In contrast, among all comparative models that rely purely on the quality of their generated 3D coordinates, \framework{} shows stronger performance. On CASP16, \framework{} achieves a correlation of $0.47$, significantly outperforming its initialization point, PX Mini ($0.36$), and AlphaFold3 ($0.25$). A similar trend is observed on OpenFE ($0.56$ vs $0.54$). These findings strongly suggest that \framework{} yields structures that are immediately actionable for virtual screening. Extended non-parametric statistical evaluations (Spearman and Kendall rank correlations) and active learning screening case studies are provided in Appendix \ref{appendix:extended_empirical}, further confirming the model's reliability in predicting protein--ligand interactions.

\begin{table*}[t]
    \centering
    \setlength{\tabcolsep}{2pt} %
    \begin{tabular}{lccccc} 
        \toprule
        \textbf{Model} & \textbf{MolProbity $\downarrow$} & \textbf{Clashscore $\downarrow$} & \textbf{Rama\_outliers $\downarrow$} & \textbf{Rota\_outliers $\downarrow$} & \textbf{Rama\_favored $\uparrow$} \\ 
        \midrule
        GT          & \underline{1.374} & \textbf{4.199} & 0.107 & 1.387 & 95.733 \\
        AF3         & 1.541 & 8.143  & 0.537 & 0.468 & 94.919 \\
        Boltz1      & 1.823 & 25.135 & 0.148 & 0.256 & 96.397\\
        PX1         & 1.697 & 13.113 & 0.936 & 0.416 & 95.089 \\
        PX Mini     & 1.672 & 16.767 & \underline{0.063} & \underline{0.117} & \underline{96.799} \\
        \midrule
        \textbf{\framework{}} & \textbf{1.341} & \underline{6.464}  & \textbf{0.050} & \textbf{0.065} & \textbf{96.858} \\
        \bottomrule
    \end{tabular}
    \caption{Structural quality comparison on FoldBench ($n=1{,}522$) using MolProbity-derived metrics. Lower values indicate improved structural quality. \framework{} achieves the best performance across all evaluated criteria, including MolProbity score, steric clash, backbone and side-chain conformational outliers, and Ramachandran favored. These results suggest that our physics-informed training improves geometric plausibility and stereochemical consistency relative to baseline methods.}
    \label{tab:molprobity}
\end{table*}

\textbf{Improvement in Structural Geometry and Stereochemistry.} Standard diffusion models optimized solely via maximum-likelihood objectives often suffer from localized physical violations, such as severe atomic overlaps or non-ideal bond geometries. We evaluate global structural fidelity on FoldBench using MolProbity \cite{williams2018molprobity}. As shown in Table \ref{tab:molprobity}, \framework{} resolves these limitations and consistently outperforms baseline architectures. 

Notably, \framework{} reduces the overall MolProbity score to 1.341, improving upon both its base model (1.672) and AlphaFold3 (1.541). This is driven by a drastic reduction in structural outliers: Ramachandran and rotamer outliers are reduced to 0.050\% and 0.065\%, respectively. Furthermore, \framework{} achieves the lowest clashscore (6.46 overlaps per 1,000 atoms), supporting the effectiveness of incorporating the Rosetta function into the RL reward. Interestingly, \framework{} achieves slightly better idealized stereochemical scores than the experimental ground truth. One possible explanation is that experimental PDB structures may contain minor crystallization artifacts or localized strain, while the Rosetta-guided policy can relax predicted structures toward more idealized geometries.

\begin{table*}[t]
\centering
\small
\begin{tabular}{l l c c c c c c}
\toprule
\textbf{Dataset} & \textbf{Model} & \textbf{PB-valid (\%) $\uparrow$} & \textbf{CF (\%) $\uparrow$} & \textbf{SC $\uparrow$} & \textbf{MM/GBSA $\downarrow$} & \textbf{BSA $\uparrow$} & \textbf{PLIP (\%) $\uparrow$} \\
\midrule
\multirow{6}{*}{FoldBench}
 & GT & \textbf{67.14} & \underline{91.24} & \textbf{0.79} & \underline{-40.50} & \underline{711.12} & -- \\
 & AF3          & 64.38 & 84.68 & 0.75 & -34.72 & 697.94 & \underline{73.73} \\
 & Boltz1       & 50.22 & 79.26 & 0.72 & -32.62 & 684.25 & 60.12 \\
 & PX1          & 63.11 & 83.68 & 0.75 & -36.32 & 703.29 & \textbf{74.40} \\
 & PX Mini      & 61.29 & 86.19 & 0.76 & -39.17 & 701.38 & 70.73 \\
 & \textbf{\framework{}} & \underline{67.00} & \textbf{93.33} & \underline{0.78} & \textbf{-41.20} & \textbf{738.62} & 72.26 \\
\midrule
\multirow{6}{*}{Run-N-Poses}
 & GT & \textbf{77.54} & \underline{90.98} & \textbf{0.79} & \underline{-48.76} & \underline{798.41} & -- \\
 & AF3          & 66.24 & 84.22 & 0.76 & -38.93 & 788.84 & \underline{67.43} \\
 & Boltz1       & 51.60 & 77.05 & 0.74 & -42.53 & 791.45 & 61.25 \\
 & PX1          & 63.37 & 85.97 & 0.76 & -43.34 & 791.35 & \textbf{68.49} \\
 & PX Mini      & 66.24 & 88.71 & 0.77 & -46.79 & 798.75 & 66.23 \\
 & \textbf{\framework{}} & \underline{68.75} & \textbf{94.28} & \textbf{0.79} & \textbf{-49.56} & \textbf{833.43} & 66.95 \\
\bottomrule
\end{tabular}
\caption{Protein--ligand evaluation on FoldBench and Run-N-Poses. Metrics: PB-valid (\%, ligand geometry), CF (\%, clash-free), MM/GBSA (kcal/mol, binding free energy), SC (shape complementarity), BSA (\AA$^2$, buried surface), and PLIP (\%, native-contact recovery vs.\ crystal). \framework{} improves ligand validity, reduces clashes, and yields more favorable interface metrics across both benchmarks. On PLIP it recovers more native contacts than its initialization, indicating the higher buried surface reflects correct contacts rather than over-burial.}
\label{tab:ligand_metrics}
\end{table*}

\textbf{Protein--Ligand Interface Quality and Geometric Integrity.} Accurately modeling non-covalent interactions at protein--ligand interfaces is critical for drug discovery. Table~\ref{tab:ligand_metrics} evaluates interface quality. We assess ligand validity using PoseBusters (PB-valid) \cite{buttenschoen2024posebusters}, which checks whether a ligand maintains chemically valid bond lengths, angles, planarities, and intermolecular consistency. Driven by the UFF strain penalty, \framework{} yields a PB-valid score of 67.00\% on FoldBench and 68.75\% on Run-N-Poses, and produces clash-free (CF) structures for over 94\% of complexes on both benchmarks---substantially above baselines, which more frequently generate strained or chemically implausible ligand conformations.

This structural rigor does not compromise binding strength: \framework{} attains the lowest predicted MM/GBSA and the highest buried surface area (BSA) among all models, exceeding even the experimental crystal structures. We caution that surpassing the ground truth on an energy-like metric such as BSA can signal reward over-optimization rather than improved accuracy. To test this, we measure recovery of native protein--ligand contacts (PLIP) against the crystal, an evaluator independent of our training rewards. \framework{} does not lead on absolute PLIP recovery, but improves over its own initialization (FoldBench $70.73 \rightarrow 72.26$; Run-N-Poses $66.23 \rightarrow 66.95$), indicating the increased buried surface corresponds to additional \emph{correct} contacts rather than spurious burial. Controlled ablations (Appendix~\ref{appendix:extended_empirical}) confirm these gains stem from our RL framework: training-time RL outperforms both Supervised Fine-Tuning and inference-time physical steering (e.g., Boltz2x), showing that internalizing physics into the policy is more effective than post-hoc correction.

\begin{wrapfigure}{r}{0.5\textwidth}
    \centering
    \vspace{-1.0em}
    \includegraphics[width=0.48\textwidth]{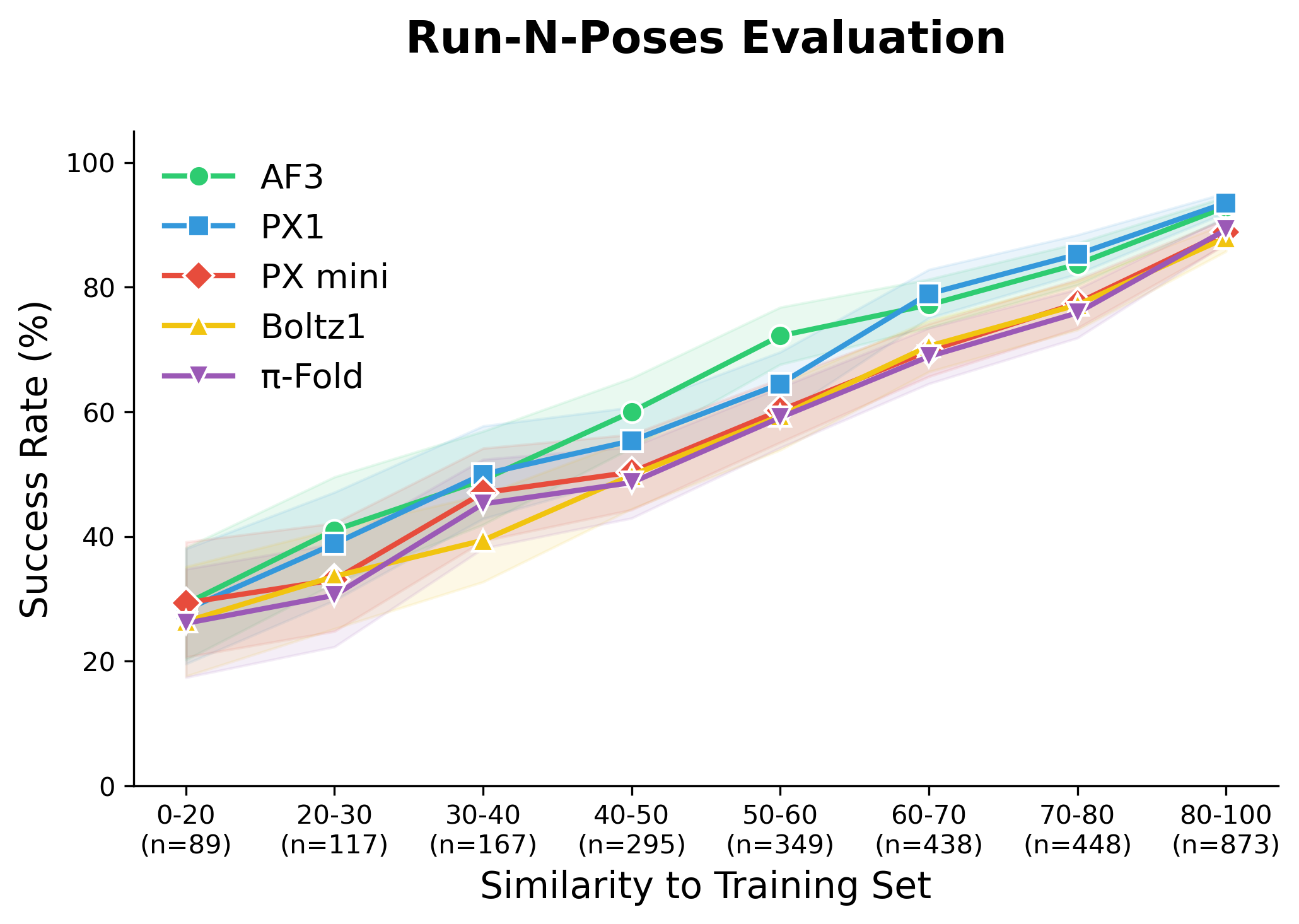}
    \caption{Run-N-Poses success rate (RMSD $\le 2$\,\AA{} and lDDT-PLI $\ge 0.8$) by sequence similarity to training; shaded regions are 95\% CIs. \framework{} tracks its PX-Mini initialization across all bins with overlapping intervals, so any accuracy trade-off is small and not statistically significant.}
    \label{fig:run_n_poses_success}
    \vspace{-1.0em}
\end{wrapfigure}

\textbf{Global Structural Accuracy.} Since our rewards target local geometry rather than coordinate accuracy, we assess whether training with physics-based rewards degrades the global fold of the base model, breaking down FoldBench performance by molecular interaction type using coordinate-distance metrics (lDDT for single chains, success rate for complex interfaces). As shown in Table \ref{tab:foldbench_domains}, \framework{} remains close to its PX-Mini initialization across domains: it maintains an identical 0.87 monomer lDDT, shows only minor variation on most interface types, and matches or slightly outperforms PX Mini on pure RNA targets. We further stratify Run-N-Poses success rate by sequence similarity to training (Fig. \ref{fig:run_n_poses_success}); \framework{} tracks its initialization across all similarity bins, with 95\% confidence intervals overlapping throughout. Together, these results indicate a small trade-off---minor declines on some domains and gains on others---rather than a loss of global accuracy or generalization.  The RL framework thus acts as a local refinement mechanism, resolving stereochemistry, clearing atomic overlaps, and eliminating interfacial strain, while the underlying fold from the base model is preserved.

\begin{table}[t]
\centering
\setlength{\tabcolsep}{2pt} 
\small
\begin{tabular}{l ccc cccc cc}
\toprule
\textbf{Domain} & \textbf{Monomer} & \textbf{Prot-Prot} & \textbf{Ab-Ag} & \textbf{Prot-Lig} & \textbf{Prot-RNA} & \textbf{Prot-DNA} & \textbf{Prot-Pep} & \textbf{DNA} & \textbf{RNA} \\
\midrule
Metric & lDDT & SR (\%) & SR (\%) & SR (\%) & SR (\%) & SR (\%) & SR (\%) & lDDT & lDDT \\
\# chains/interfaces & 334 & 266 & 167 & 547 & 69 & 317 & 50 & 14 & 15 \\
\midrule
AF3              & 0.88 & 68.84 & 44.10 & \textbf{60.41} & 61.19 & \textbf{75.63} & 78.57 & 0.48 & 0.62 \\
Boltz1           & 0.86 & 68.52 & 33.93 & 53.26 & 55.74 & 66.77 & 81.82 & 0.36 & 0.46 \\
PX1              & \textbf{0.89} & \textbf{71.38} & \textbf{51.77} & 59.30 & 63.24 & 72.76 & \textbf{88.64} & \textbf{0.57} & \textbf{0.65} \\
PX Mini          & 0.87 & 68.48 & 36.47 & 50.83 & \textbf{64.71} & 73.40 & 86.36 & 0.47 & 0.56 \\
\midrule
\textbf{\framework{}} & 0.87 & 69.11 & 34.71 & 55.63 & 63.64 & 72.12 & 84.09 & 0.45 & 0.57 \\
\bottomrule
\end{tabular}
\caption{Benchmark results across diverse molecular domains and interaction types on FoldBench ($n=1{,}522$). Performance is evaluated using traditional coordinate-distance metrics. \framework{} shows a small trade-off relative to its PX-Mini initialization---minor declines on some domains, gains on others---but remains close overall, indicating the physics-based fine-tuning does not substantially reduce global structural accuracy.}
\label{tab:foldbench_domains}
\end{table}

%% file: sections/7humanresults.tex
\section{Human Evaluation}

In addition to systematic metrics, we conduct a manual human evaluation of the poses generated by \framework{} compared to the ground-truth (GT), AlphaFold3 (AF3), and Protenix-v1 (PX1) structures. Thirty case studies selected from FoldBench and Run-n-Poses are presented in Appendix~\ref{sec:casestudies}, focusing on challenging and application-relevant structures, including cryptic or allosteric pockets, mutation-induced structural changes, and protein-RNA interactions. Two medicinal chemists evaluate the model predictions based on the visual validity of interactions and application-driven goals, such as recovering key binding residues for virtual screening, correctly sampling binding pockets, and capturing mutation-induced effects. The two chemists review each case independently before reconciling their assessments into a consensus preference.

\begin{wraptable}{r}{0.43\textwidth}
\vspace{-1em}
\centering
\renewcommand{\arraystretch}{1.08}
\setlength{\tabcolsep}{5pt}
\begin{tabular*}{\linewidth}{@{\extracolsep{\fill}}lcc}
\toprule
\textbf{Model} & \textbf{Wins} & \textbf{Win Rate (\%)} \\
\midrule
\textbf{\framework{}} & \textbf{18/30} & \textbf{60.0} \\
AF3 & 14/30 & 46.6 \\
PX1 & 12/30 & 40.0 \\
\bottomrule
\end{tabular*}
\caption{Human evaluation win rates across 30 case studies. Multiple models may be preferred for the same case. Cases where all models were judged equally good count as a win for each, so rates sum above 100\%.}
\label{tab:human_eval_winrate}
\vspace{-1em}
\end{wraptable}

\begin{figure}[t]
\centering
\setlength{\tabcolsep}{0pt} %
\begin{tabular}{|c|c|c|c|}
\hline
\gridimg{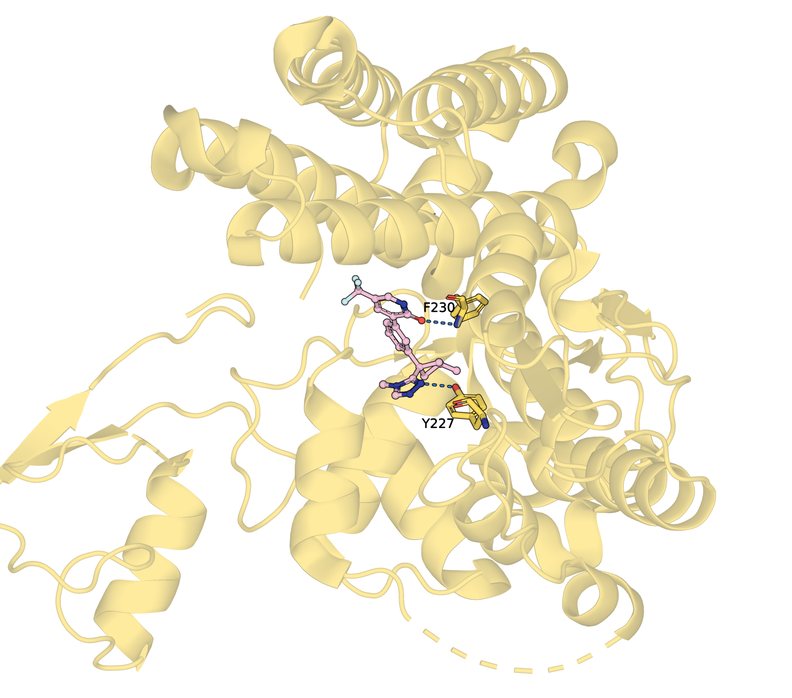}{8QTG - GT} &
\gridimg{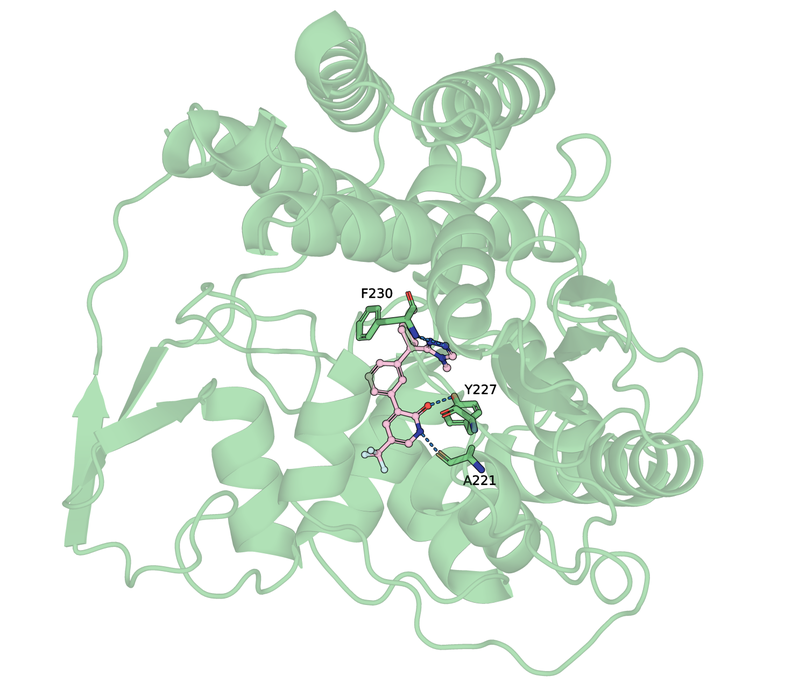}{\framework{}} &
\gridimg{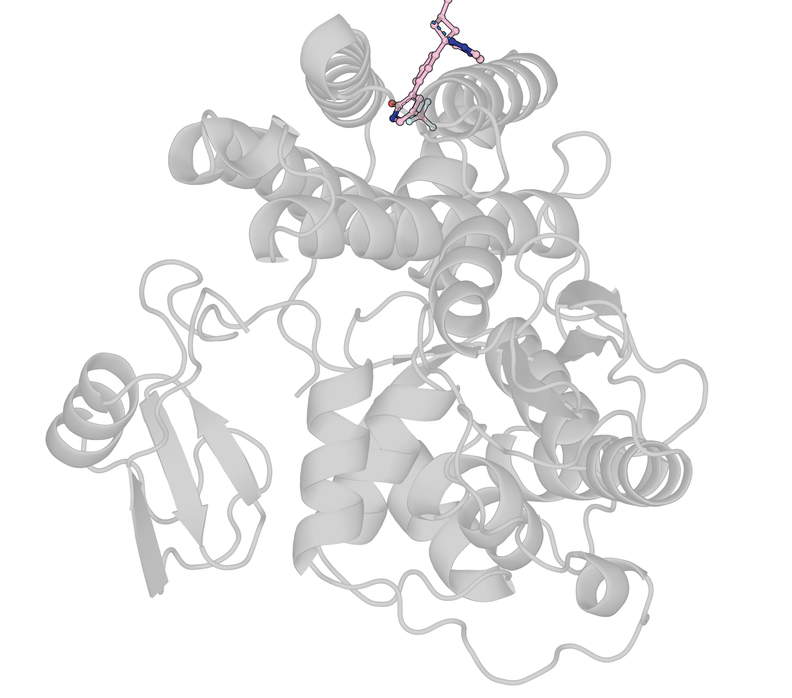}{AF3} &
\gridimg{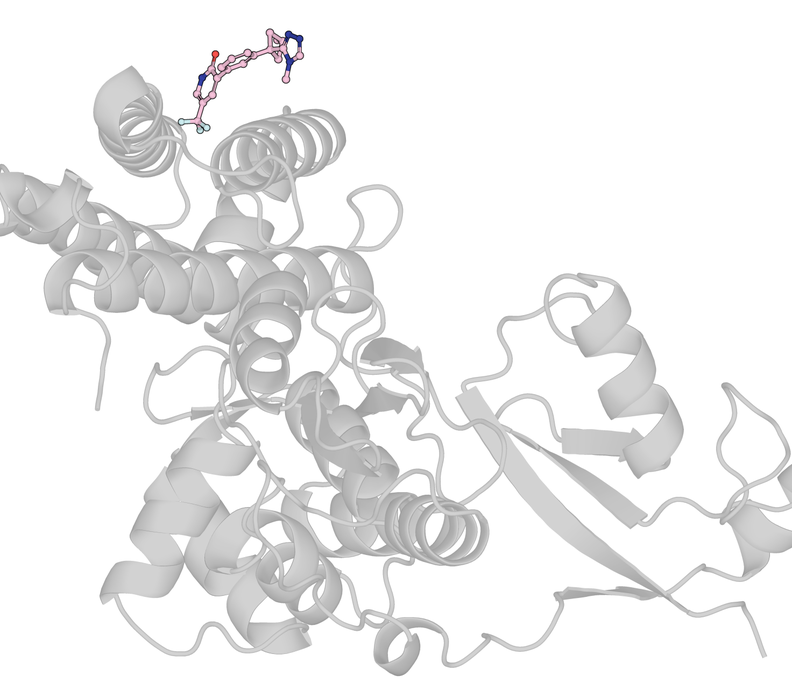}{PX1} \\
\hline
\gridimg{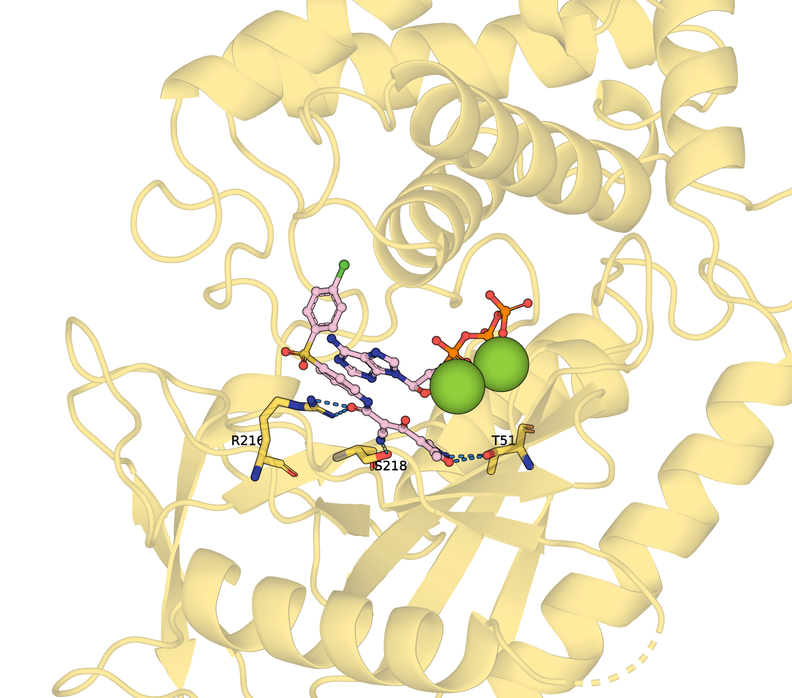}{7FTU - GT} &
\gridimg{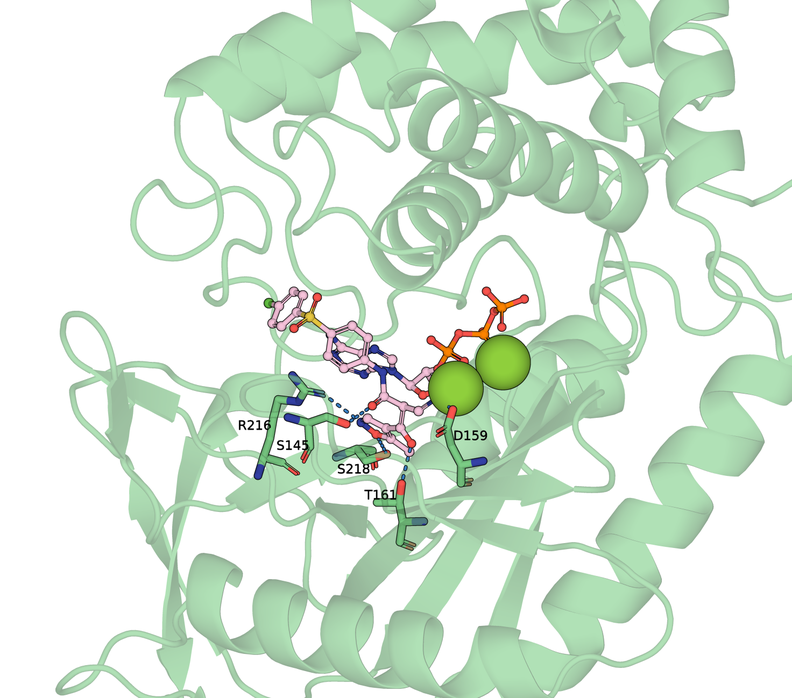}{\framework{}} &
\gridimg{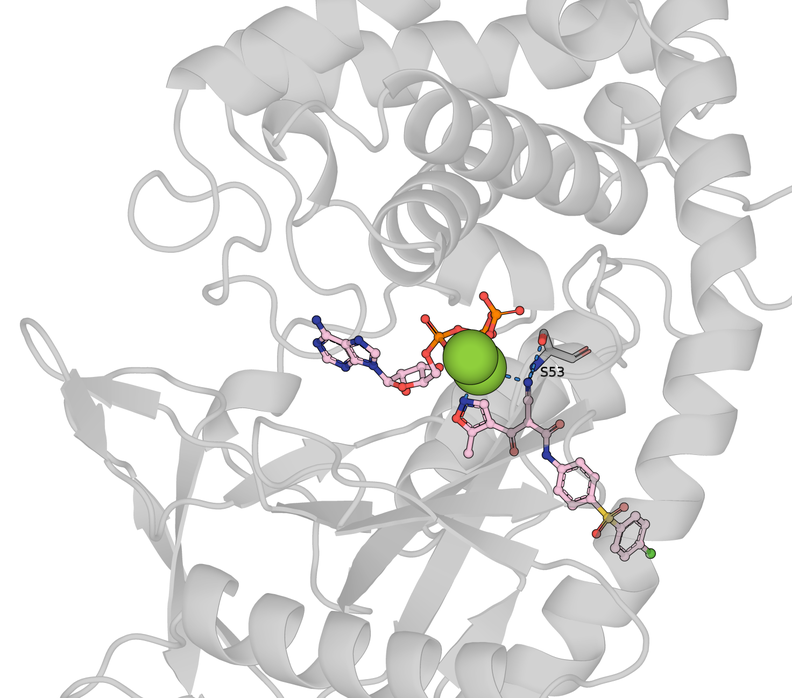}{AF3} &
\gridimg{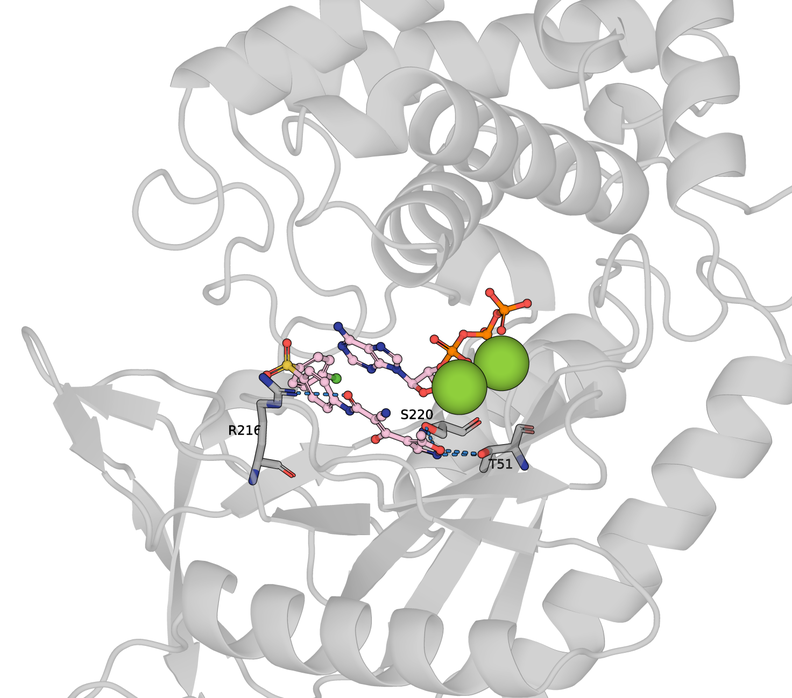}{PX1} \\
\hline
\gridimg{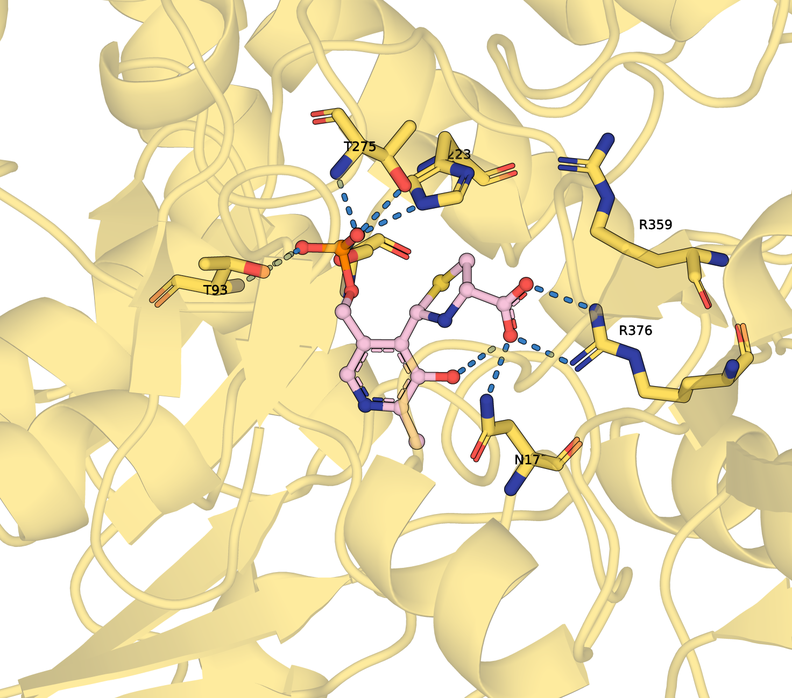}{7XEK - GT} &
\gridimg{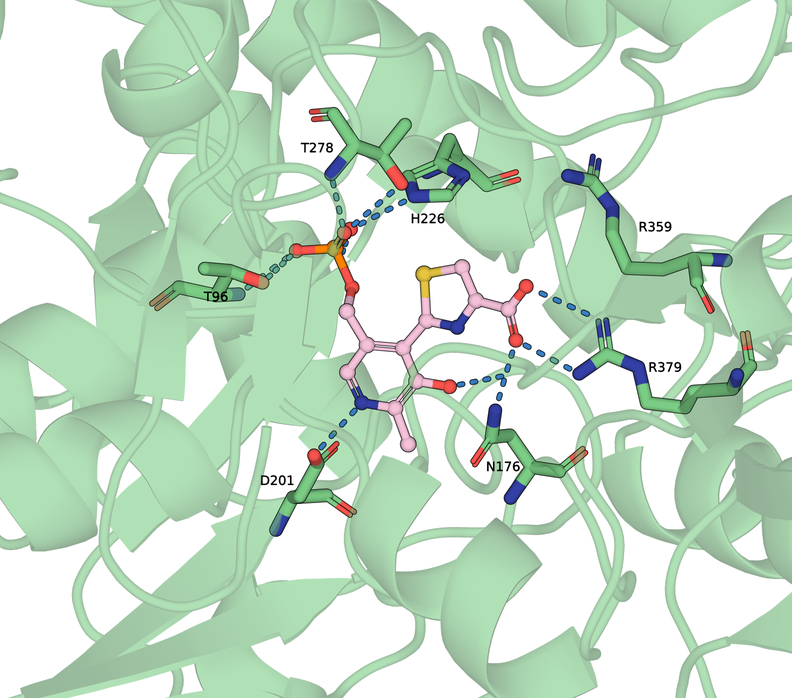}{\framework{}} &
\gridimg{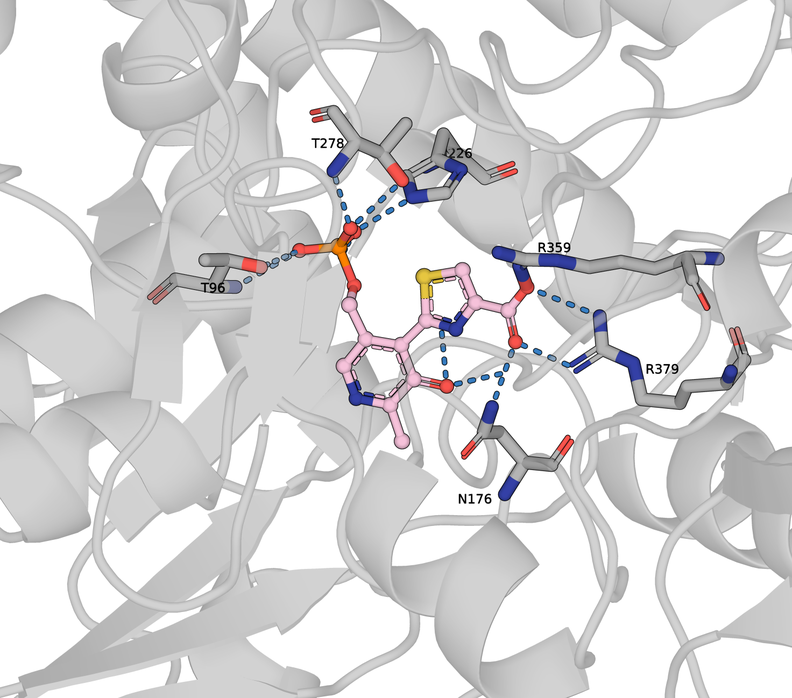}{AF3} &
\gridimg{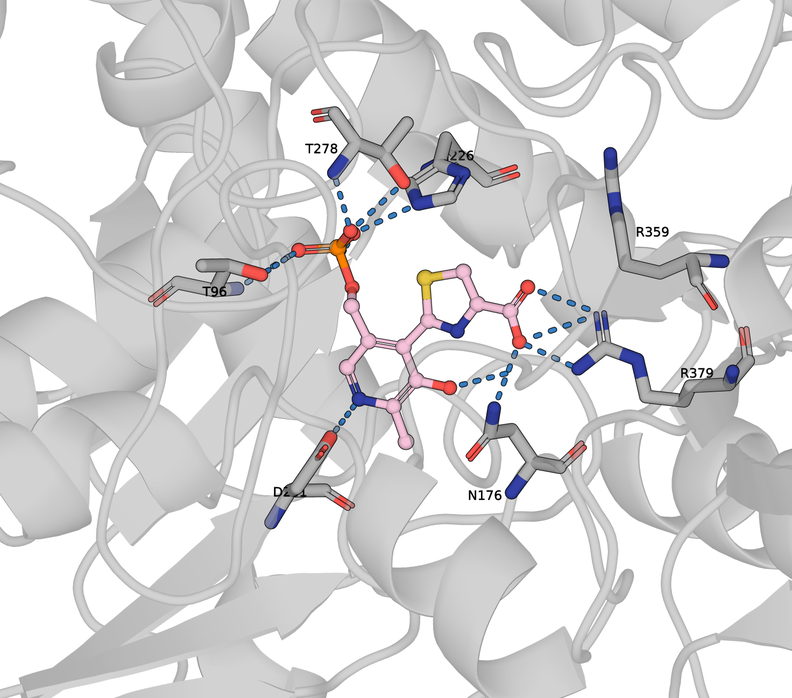}{PX1} \\
\hline
\end{tabular}
\caption{Representative case studies of human evaluation. From left to right: Experimental ground truth, \framework{}, AF3, and PX1. \framework{} correctly predicts challenging allosteric pockets (PDB 8QTG, 7FTU) and recovers key interacting residues, while AF3 frequently shows a lack of physical understanding and produces atomic clashes (PDB 7XEK).}
\label{fig:humaneval_main}
\end{figure}

As shown in Table~\ref{tab:human_eval_winrate}, \framework{} is preferred in 18 out of 30 cases, corresponding to a win rate of 60\%, compared with 46.6\% for AF3 and 40\% for PX1. Three representative examples are presented in Figure \ref{fig:humaneval_main}. In PDB 8QTG, \framework{} correctly predicts the allosteric binding site and retrieves the interacting residues (F230, Y227), while AF3 and PX1 predict the wrong pocket and establish few or no physical interactions. PDB 7FTU is a similar case but with two ligands packed in the same pocket, where AF3 predicts the wrong binding site, while \framework{} compares well to ground truth and is slightly better than PX1 in ligand orientation. In the 7XEK example, all three models predict similar poses, but the AF3 ligand severely clashes with residue R359 of the protein, illustrating the lack of physical understanding and an ambiguous hypothesis for prospective applications of chemists. These case studies demonstrate the usefulness of \framework{} in real-world drug discovery scenarios. The human preferences are consistent with our quantitative interface metrics, and the recurring failure mode of the baselines---wrong pockets and steric clashes---is precisely what the physics-based rewards are designed to correct.

%% file: sections/8conclusion.tex
\section{Conclusion}

We introduced \textbf{\framework{}}, a reinforcement learning framework for high-fidelity biomolecular structure prediction. By formulating diffusion sampling as a Markov Decision Process and applying GRPO with physics-based rewards, we demonstrated that co-folding models can be fine-tuned to produce structures with substantially improved physical plausibility. Our results demonstrate that reinforcement learning effectively amortizes physical priors into diffusion models, bridging the gap between purely data-driven structure prediction and traditional physical modeling.

Empirically, \framework{} achieves state-of-the-art results on SKEMPI for protein--protein mutation effects, CASP16 and OpenFE for protein--ligand binding affinities, FoldBench for structure geometry and stereochemistry, and Run-N-Poses for ligand geometric validity and interface quality across diverse structural fidelity metrics. A human evaluation by medicinal chemists further confirms these qualitative strengths. These results demonstrate that RL provides a principled mechanism for bridging data-driven generative modeling and physics-based molecular simulation. More broadly, RL-based fine-tuning offers a complementary path for injecting domain-specific priors and optimizing task-specific objectives that may not be captured by likelihood-based training alone.

\section{Limitations}
\label{sec:limitations}

\textbf{Local stereochemistry versus global accuracy.} The physics-based rewards improve local geometry and interface quality, but this comes at a modest cost to global structural accuracy: relative to its PX-Mini initialization, \framework{} shows small declines on several coordinate-level metrics (Table \ref{tab:foldbench_domains}). We leave jointly improving both local stereochemistry and global accuracy to future work.

\textbf{Reward--metric circularity.} Because our rewards optimize clash-free, low-strain geometry, metrics measuring those same properties (MolProbity, clashscore) improve partly by construction, and we do not treat them as independent validation. \framework{} also mildly over-optimizes the ligand interface, with MM/GBSA and BSA exceeding the ground truth. However, native-contact recovery also rises, indicating this extra burial reflects genuine crystal contacts rather than spurious over-burial.

\textbf{Frozen architecture and optimization constraints.} We fine-tune only the diffusion, which improves computational efficiency and training stability but limits the model's ability to discover alternative binding sites beyond those encoded in the pretrained Pairformer, whose bias toward frequently observed binding residues constrains RL optimization largely to local refinements of existing binding modes. Moreover, training is sensitive to hyperparameter choices, particularly the learning rate and KL coefficient, with suboptimal settings leading to reward collapse or policy divergence. Preliminary end-to-end fine-tuning also resulted in policy divergence, suggesting that more sophisticated optimization strategies or architectural changes may be required to overcome these limitations.

%% file: sections/9acknowledgement.tex
\section{Acknowledgements}
This work would not have been possible without the computational resources provided by the Marlowe \cite{marlowe2025}, Stanford University's GPU-based Computational Instrument, supported by Stanford HAI and Stanford Research Computing and the 2025 HAI-Google Cloud Credits Grant "Ultra-large Scale Drug Discovery from Expert Preferences". We would like to acknowledge Wendy Nguyen, Ron Dror, Tatsunori Hashimoto, and Sanmi Koyejo for their thoughtful discussions and support.

%% file: sections/3relatedwork.tex
\section{Related Work}
\textbf{Protein Structure Prediction}
Deep learning has fundamentally transformed protein structure prediction. AlphaFold2 \cite{jumper2021highly} demonstrated near-experimental accuracy for single-chain protein folding, establishing large neural networks trained on structural databases as a dominant paradigm. Subsequent work extended this framework to multimeric assemblies. AlphaFold-Multimer \cite{evans2021protein}, and related methods improved the prediction of protein--protein complexes, though they remained limited to amino-acid-based representations and were not designed to handle small molecules or nucleic acids.

More recent co-folding models unify structure prediction across multiple biomolecular modalities. AlphaFold3 \cite{alphafold3} introduced a diffusion generative architecture capable of jointly modeling proteins, nucleic acids, and small molecules. Contemporary systems such as NeuralPlexer \cite{qiao2024state}, ESM3 \cite{hayes2025simulating}, RoseTTAFold-All-Atom \cite{baek2024rosettafold}, Boltz1\&2 \cite{boltz2024, passaro2025boltz}, and Chai1 \cite{chai2024} adopt similar all-atom or hybrid representations and have demonstrated state-of-the-art performance on complex prediction benchmarks. Open-source reproductions and extensions, including Protenix \cite{bytedance2025protenix} and OpenFold3 \cite{openfold3-preview}, further validate the robustness of this modeling paradigm.

\textbf{Diffusion Model}
Diffusion models have recently emerged as a powerful framework for image generation. \citet{ho2020denoising} formulated generation as the reversal of a gradual noise corruption process, while \citet{song2020score} unified this approach with score-based modeling via stochastic differential equations. Meanwhile, EDM \cite{karras2022elucidating} reformulates diffusion around a denoiser, using preconditioning to decouple sampling from network training.

In recent years, diffusion models have been applied to protein backbone generation, protein design, and ligand pose prediction \cite{hoogeboom2022equivariant, corso2022diffdock, watson2023novo, nakata2023end}. In the context of structure prediction, diffusion enables iterative refinement of atomic coordinates.

\textbf{RL for Diffusion Model}
RL has been widely used to fine-tune large generative models when desired objectives are non-differentiable or poorly aligned with likelihood-based training. In language modeling, RL with verifiable rewards \cite{schulman2017proximal, ouyang2022training, rafailov2023direct, guo2025deepseek} has become a standard approach for aligning models with desired preferences. More recently, similar ideas with online and offline RL have been applied to diffusion/flow matching models \cite{black2023training, fan2023dpok, xu2023imagereward, wallace2024diffusion, xue2025dancegrpo, liu2025flow}. \citet{black2023training} showed that diffusion model sampling can be formulated as a Markov Decision Process, enabling policy gradient optimization over denoising trajectories in image generation. 

RL has seen limited application in molecular modeling, primarily being used for de novo design tasks. Recent contemporaneous work includes \cite{zhou2025guiding, pei2025enhancing}, which applies online RL to small-molecule using force-field energy rewards, and \cite{wang2025proteinzero, su2025iterative, wang2024fine}, which applies RL to protein design.

%% file: sections/10appendix.tex
\section{Notation}
\begin{longtable}{ll}
\toprule
\textbf{Symbol} & \textbf{Description} \\
\midrule
\endfirsthead

\toprule
\textbf{Symbol} & \textbf{Description} \\
\midrule
\endhead

\midrule
\endfoot

\bottomrule
\caption{Summary of key notations used in \framework{}.}
\label{tab:notations} \\
\endlastfoot

$x_t$ & Noisy sample at diffusion step $t$ \\
$x_0$ & Initial sample from Gaussian noise $\mathcal{N}(0, \sigma_{\max}^2 I)$ \\
$x_T$ & Final denoised sample (predicted structure) \\
$\hat{x}_T$ & Reconstructed clean sample \\
$c$ & Conditioning input (e.g., sequence, ligand) \\
$t$ & Diffusion timestep index \\
$T$ & Total number of diffusion steps \\
$\sigma_t$ & Noise level at step $t$ \\
$\sigma_{\max}$ & Maximum noise level \\
$d_{\theta}(x_t, \sigma_t)$ & Score function approximation / probability flow term \\
$D_{\theta}(x_t, \sigma_t)$ & Denoising network \\
$z_t$ & Gaussian noise, $z_t \sim \mathcal{N}(0, I)$ \\
$\sigma_\alpha, \sigma_\beta$ & Drift and diffusion coefficients in SDE update \\
\midrule
$s_t$ & MDP state $(x_t, t, c)$ \\
$a_t$ & Action, next sample $x_{t+1}$ \\
$\pi_\theta$ & Policy $p_\theta(x_{t+1} \mid x_t, c)$ \\
$\rho_0$ & Initial state distribution \\
$R(x_T, c)$ & Terminal reward \\
\midrule
$G$ & Number of sampled trajectories per input \\
$r_t^i(\theta)$ & Importance sampling ratio at step $t$ \\
$\hat{A}_t^i$ & Advantage estimate for trajectory $i$ \\
$\epsilon$ & Clipping parameter in GRPO \\
$\beta$ & KL regularization coefficient \\
$\mu_\theta, \Sigma_\theta$ & Mean and covariance of Gaussian policy \\
\midrule
$R_{\text{Rosetta}}$ & Structure reward from Rosetta energy \\
$R_{\text{Affinity}}$ & Binding affinity reward (Vina) \\
$R_{\text{Strain}}$ & Ligand strain energy penalty \\
\end{longtable}

\section{Strain Reward model}
\label{appendix:reward}
 As described in Section \ref{methods:reward}, evaluating protein--ligand interactions solely based on affinity (e.g., via AutoDock Vina) can lead to reward hacking, where the policy distorts ligand bond lengths or planarities to artificially satisfy binding pocket constraints. Algorithm \ref{appendix:strain_algorithm} details our mitigation strategy using the Universal Force Field (UFF) implemented in RDKit. By calculating the difference between the local constrained energy of the generated pose and the absolute global minimum of the molecule, we explicitly quantify conformational strain. Constraining the local relaxation step to a maximum atomic displacement of $0.1\,\text{\AA}$ ensures that the geometric integrity of the generated pose is evaluated exactly as predicted by the diffusion model, with only trivial steric artifacts resolved before scoring.
 
\begin{algorithm}[H]
\caption{Strain Energy Calculation Using UFF}
\label{appendix:strain_algorithm}
\begin{algorithmic}[1]

\State \textbf{def} calculate\_energy(mol):
\State \hspace{0.5cm} add\_hydrogens(mol)
\State \hspace{0.5cm} $ff \leftarrow$ UFFGetMoleculeForceField(mol)
\State \hspace{0.5cm} \textbf{return} $ff.\text{energy}()$
\State
\State \textbf{def} relax\_constrained(mol, maxDispl=0.1):
\State \hspace{0.5cm} add\_hydrogens(mol)
\State \hspace{0.5cm} $ff \leftarrow$ UFF(mol)
\State \hspace{0.5cm} \textbf{for} atom in mol:
\State \hspace{1.0cm} constrain(atom, maxDispl)
\State \hspace{0.5cm} ff.minimize()
\State \hspace{0.5cm} \textbf{return} mol
\State
\State \textbf{def} relax\_global(mol):
\State \hspace{0.5cm} GetSSSR(mol)
\State \hspace{0.5cm} add\_hydrogens(mol)
\State \hspace{0.5cm} EmbedMolecule(mol)
\State \hspace{0.5cm} UFFOptimizeMolecule(mol)
\State \hspace{0.5cm} \textbf{return} mol
\State
\State \textbf{def} strain\_energy(mol, maxDispl=0.1, n=50): \Comment{\# mol is RDKit Mol}
\State \hspace{0.5cm} $m_{\text{local}} \leftarrow$ relax\_constrained(mol, maxDispl)
\State \hspace{0.5cm} $E_{\text{local}} \leftarrow$ calculate\_energy($m_{\text{local}}$)
\State \hspace{0.5cm} $E_{\text{global}} \leftarrow \infty$
\State \hspace{0.5cm} \textbf{for} $i = 1$ to $n$:
\State \hspace{1.0cm} $m \leftarrow$ relax\_global(mol)
\State \hspace{1.0cm} $E_{\text{global}} \leftarrow \min(E_{\text{global}}, \text{calculate\_energy}(m))$
\State \hspace{0.5cm} \textbf{return} $E_{\text{local}} - E_{\text{global}}$

\end{algorithmic}
\end{algorithm}

\section{PDB Data Quality Analysis}
\label{exp:pdb_quality}

While the PDB is an invaluable resource, its nature as a community-contributed framework results in significant heterogeneity regarding resolution, experimental fit, and steric integrity. To characterize this variability, we analyze the AF3 training data, which comprises over 180,000 PDB structures deposited before September 30, 2021, using quality metrics obtained from the wwPDB validation reports. We identify a subset of high-quality structures by applying the following concurrent selection criteria: Resolution $<2.5$ \AA, $R_\mathrm{free} \le 0.27$, $R$-gap $\le 0.07$, Clashscore $\le 10$, Ramachandran outliers $\le 0.2\%$, Sidechain outliers $\le 5\%$, RSRZ outliers $\le 3\%$, and Ligand Quality Score $>0.8$.

\begin{figure}[H]
    \centering
    \includegraphics[width=0.99\linewidth]{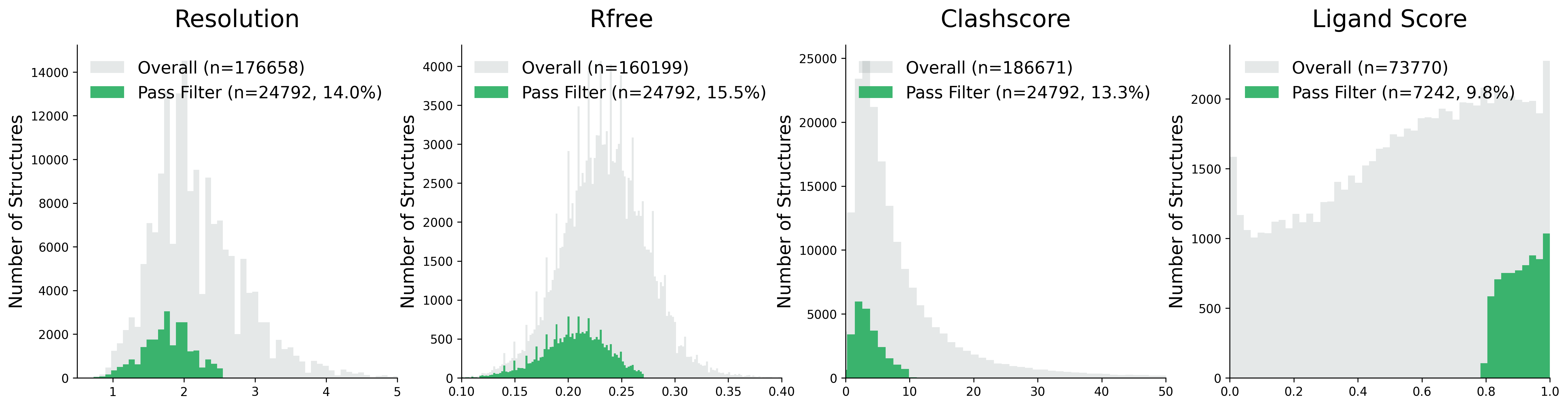}
    \caption{Quality distribution and filtering of PDB structural data before September 21, 2021. Histograms compare the overall database (grey) with the high-quality subset (green) across four primary metrics. These constraints collectively identify approximately 10--15\% of the database as high-quality data.}
    \label{fig:pdb_analysis}
\end{figure}

As illustrated in Figure \ref{fig:pdb_analysis}, these filters collectively retain around 10--15\% of the database The excluded structures are not erroneous and resolve the global fold unambiguously; what varies across them is local stereochemistry. That subset is also too small, and too narrow in fold and ligand coverage, to train on directly, which motivates enforcing local physical validity through the reward rather than through data selection.

\section{Synthetic training data}
\label{appendix:synthetic_data}
\textit{Generation of the pharmacophore (ph4) synthetic training data:} The Papyrus++ set of the Papyrus protein-ligand interactions database \cite{bequignon2023papyrus} was downloaded and further filtered with the criteria: minimum quality annotation of ``medium''; measured bioactivity type of ``IC50'', ``EC50'', ``KD'', or ``Ki''; and mean pChEMBL value of greater than 5 (equivalent to a bioactivity threshold of less than 10 \textmu M). The filtered dataset consisted of approximately 260,000 protein-ligand data points, in which there were 1,300 unique protein UniProt IDs. Proteins from Papyrus were then matched to a set of prefiltered structures from PDBScan22 \cite{flachsenberg2023PDBScan}. For efficient generation of 3D protein-ligand poses, we extracted pharmacophore features from PDBScan22 pockets using CDPKit \cite{CDPKit}, and generated 50 conformations for each Papyrus ligand using Conforge \cite{seidel2023conforge}. Papyrus protein-ligand pairs were then aligned in 3D space using CDPKit, based on shape and electrostatic properties, and the top-fitted conformation was retained for each pair. The aligned poses are further minimized for binding affinity using the Vinardo scoring function \cite{quiroga2016vinardo} implemented in Smina \cite{smina}.

\textit{Analysis of the drug-like properties space:} To verify that our augmented training sets capture the chemical space necessary for training, we analyzed the physicochemical property distributions of the synthetic \texttt{ph4} and \texttt{BD} datasets compared to the baseline ligands found in the PDB. 

\begin{figure}[H]
    \vspace*{\fill}
    \centering
    \includegraphics[width=0.99\linewidth]{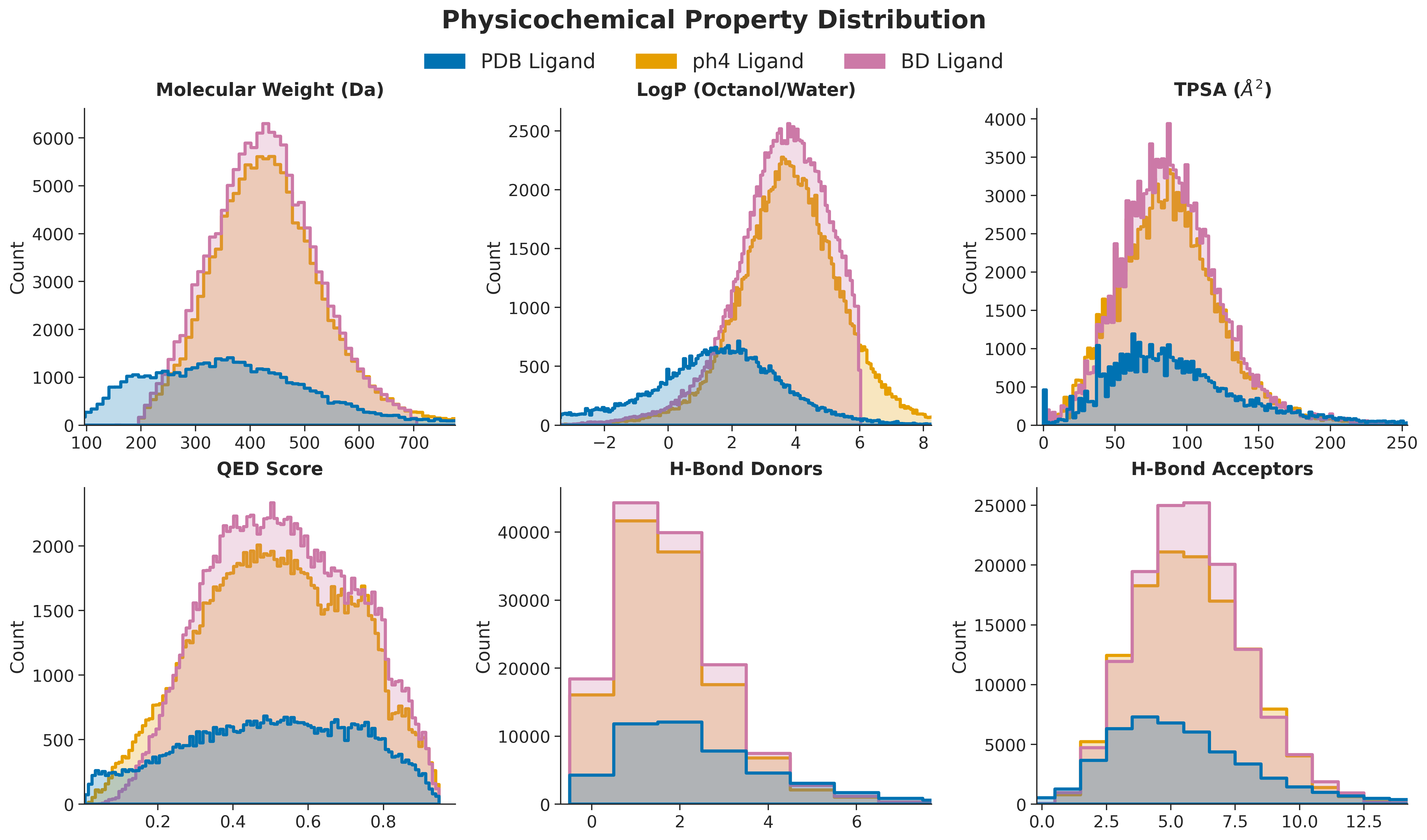}
    \caption{Histograms comparing the physicochemical property distributions of ligands from the PDB (blue), the generated \texttt{ph4} dataset (orange), and the BindingDB (\texttt{BD}) monomer dataset (pink). Evaluated metrics include Molecular Weight (MW), Octanol/Water Partition Coefficient (LogP), Topological Polar Surface Area (TPSA), Quantitative Estimate of Drug-likeness (QED), and Hydrogen Bond Donors/Acceptors. The baseline PDB data exhibits a relatively sparse distribution, whereas the \texttt{ph4} and \texttt{BD} libraries densely populate optimal drug-like ranges, significantly enriching the chemical diversity of the training data.}
    \label{fig:ligand_properties}
    \vspace*{\fill}
\end{figure}

As shown in Figure \ref{fig:ligand_properties}, the raw PDB dataset (blue) exhibits a relatively sparse and flat distribution across critical molecular descriptors. In contrast, the \texttt{ph4} (orange) and \texttt{BD} (pink) ligand libraries dramatically enrich the density of the chemical space, heavily populating optimal ranges for drug-likeness. Specifically, the augmented datasets exhibit higher overall Quantitative Estimate of Drug-likeness (QED) scores, concentrating densely between 0.4 and 0.8. Furthermore, the synthetic libraries provide a massive increase in ligands within the ideal Molecular Weight range (300--500 Da), optimal lipophilicity (LogP between 2 and 4), and appropriate Topological Polar Surface Areas (TPSA $< 140 \text{\AA}^2$). This analysis demonstrates that the \texttt{ph4} and \texttt{BD} datasets provide a vastly denser and more comprehensive representation of drug-like chemical space than the PDB alone.

\section{GRPO Training Configuration}
\label{appendix:training}

\begin{algorithm}[H]
\caption{GRPO Fine-Tuning for \framework{}}
\label{appendix:grpo_algorithm}
\begin{algorithmic}[1]
\State \textbf{Input} initial policy $\pi_{\theta_{\text{init}}}$; inputs $\mathcal{D}$; timestep minibatch size $b$
\State $\pi_\theta \leftarrow \pi_{\theta_{\text{init}}}$; \quad $\pi_{\text{ref}} \leftarrow \pi_{\theta_{\text{init}}}$
\State \textbf{for} step $= 1, \dots, M$ \textbf{do}
\State \hspace{0.5cm} $\pi_{\theta_{\text{old}}} \leftarrow \pi_\theta$; \quad sample input $c \sim \mathcal{D}$
\State \hspace{0.5cm} sample $G$ trajectories $\{x_{0:T}^i\}_{i=1}^{G} \sim \pi_{\theta_{\text{old}}}(\cdot \mid c)$ via reverse-time SDE
\State \hspace{0.5cm} $R^i \leftarrow w_{\text{Ros}} R_{\text{Rosetta}}(x_T^i, c) + w_{\text{Aff}} R_{\text{Affinity}}(x_T^i, c) + w_{\text{Str}} R_{\text{Strain}}(x_T^i, c)$
\State \hspace{0.5cm} $\hat{A}^i \leftarrow \dfrac{R^i - \text{mean}(\{R^j\})}{\text{std}(\{R^j\})}$ \Comment{broadcast over all $t \in \{0,\dots,T{-}1\}$}
\State \hspace{0.5cm} \textbf{for} each timestep minibatch $\mathcal{B} \subseteq \{0,\dots,T{-}1\}$, $|\mathcal{B}|=b$ \textbf{do}
\State \hspace{1.0cm} $r_t^i \leftarrow \dfrac{p_\theta(x_{t+1}^i \mid x_t^i, c)}{p_{\theta_{\text{old}}}(x_{t+1}^i \mid x_t^i, c)}$
\State \hspace{1.0cm} $D_{\text{KL}}^t \leftarrow \beta_{\text{s}} \dfrac{\lVert \mu_\theta^{\text{s}} - \mu_{\text{ref}}^{\text{s}} \rVert^2}{2\sigma^2} + \beta_{\ell} \dfrac{\lVert \mu_\theta^{\ell} - \mu_{\text{ref}}^{\ell} \rVert^2}{2\sigma^2}$ \Comment{separate KL for struc ($s$) / lig ($\ell$) atoms}
\State \hspace{1.0cm} $\mathcal{L}(\theta) = \dfrac{1}{G}\sum_{i=1}^{G}\dfrac{1}{|\mathcal{B}|}\sum_{t \in \mathcal{B}} \left[ \min\!\left( r_t^i \hat{A}^i,\, \mathrm{clip}\!\left(r_t^i,\, 1{-}\epsilon,\, 1{+}\epsilon\right)\hat{A}^i \right) - \beta\, D_{\mathrm{KL}}^{t} \right]$
\State \hspace{1.0cm} $\theta \leftarrow \theta + \eta \nabla_\theta \mathcal{L}(\theta)$
\State \textbf{Output} $\pi_\theta$
\end{algorithmic}
\end{algorithm}

We provide a self-contained description of our GRPO fine-tuning procedure, expanding on Sec. \ref{methods:pifold}.

\paragraph{Setup.} We fine-tune only the diffusion module of \framework{}, keeping the trunk frozen, so the policy $\pi_\theta(a_t \mid s_t) = p_\theta(x_{t+1} \mid x_t, \sigma_t, c)$ operates over the denoising trajectory alone. Following the diffusion-RL formulation established in \cite{black2023training, liu2025flow}, we replace the base model's deterministic ODE sampler with a reverse-time Euler--Maruyama SDE \cite{crowson_kdiffusion_2022} during rollouts to obtain the stochastic actions GRPO requires, injecting action noise without altering the learned score network.

\paragraph{Objective.} For each conditioning input $c$ we roll out $G$ trajectories, compute the terminal reward $R(x_T^i, c)$, and form the group-normalized advantage $\hat{A}^i = (R^i - \mathrm{mean}(R)) / \mathrm{std}(R)$, broadcast across all timesteps. The policy is updated by the clipped surrogate objective (Eq. \ref{preliminary:grpo_objective}) with a KL penalty to the reference policy. Because the SDE transitions are Gaussian with fixed variance $\sigma^2 I$, this KL reduces exactly to $D_{\mathrm{KL}} = \lVert \mu_\theta - \mu_{\mathrm{ref}} \rVert^2 / (2\sigma^2)$; no sample-based KL estimation is needed.

\paragraph{Decoupled regularization.} We apply separate KL coefficients to the ligand and structure (Table \ref{appendix:training_config}). A weaker ligand coefficient permits in-pocket pose exploration, while a stronger structural coefficient preserves the global fold; a single shared coefficient over-constrains the ligand, which we attribute to the pretrained diffusion loss weighting ligand atoms more heavily.

\begin{table}[H]
\centering
\begin{tblr}{
  hline{1,20} = {-}{0.08em},
  hline{2} = {-}{0.05em},
}
\textbf{Hyperparameter}                                          & \textbf{Value} \\
Sequence crop size ($N_{token}$)                                 & 1024 \\
Parameters initialized from                                      & Protenix Mini 0.5 (130M) \\
Training sampling weight ($w_{\text{PDB}}$, $w_{\text{ph4}}$, $w_{\text{Monomer}}$) & (0.5, 0.25, 0.25) \\
Learning rate                                                    & $1.5 \times 10^{-5}$ \\
Learning rate schedule                                           & Cosine annealing \\
Group size ($G$)                                                 & 24 \\
GRPO clip ratio ($\epsilon$)                                     & 0.25 \\
KL coefficients ($\beta_{\text{structure}}$, $\beta_{\text{ligand}}$) & (2e-3, 1e-5) \\ %
Reward weights ($w_{\text{Rosetta}}$, $w_{\text{Affinity}}$, $w_{\text{Strain}}$) & (1.0, 1.0, 0.3) \\
$R_{\min}^{\mathrm{Rosetta}}$, $R_{\max}^{\mathrm{Rosetta}}$     & (-3, 40) \\
$R_{\min}^{\mathrm{Vina}}$, $R_{\max}^{\mathrm{Vina}}$           & (-13, 0) \\
$R_{\min}^{\mathrm{UFF}}$, $R_{\max}^{\mathrm{UFF}}$             & (0, 400) \\
Rollout diffusion steps ($T$)                                    & 20 \\
Rollout recycling cycles                                         & 4 \\
Batch size                                                       & 32 \\
Training steps                                                   & 28,000 \\
Hardware                                                         & 16$\times$ NVIDIA H100 GPUs \\
Training times (days on 16 H100s)                                & $\approx$ 4 days \\
\end{tblr}
\caption{Complete hyperparameter configuration for the \framework{} fine-tuning stage.}
\label{appendix:training_config}
\end{table}

\section{Extended Empirical Results}
\label{appendix:extended_empirical}
In this section, we provide a deeper analysis of \framework{}'s performance, expanding upon the primary findings in the main text. We investigate the statistical robustness of the generated distributions, evaluate our training-time RL approach against inference-time physical steering, present extended non-parametric statistics for downstream tasks, verify the model's resistance to catastrophic forgetting, and demonstrate its utility in real-world virtual screening pipelines.

\textbf{Statistical Robustness of Physical Observables.} While the main text reports aggregate means, generative structural models often exhibit high sample variance across random seeds. To rigorously assess whether \framework{} consistently converges to physically valid conformations rather than occasionally sampling a favorable state by chance, we analyze the 95\% confidence intervals (CIs) of the structural and interfacial metrics.

\begin{figure}[t]
    \centering
    \includegraphics[width=0.99\linewidth]{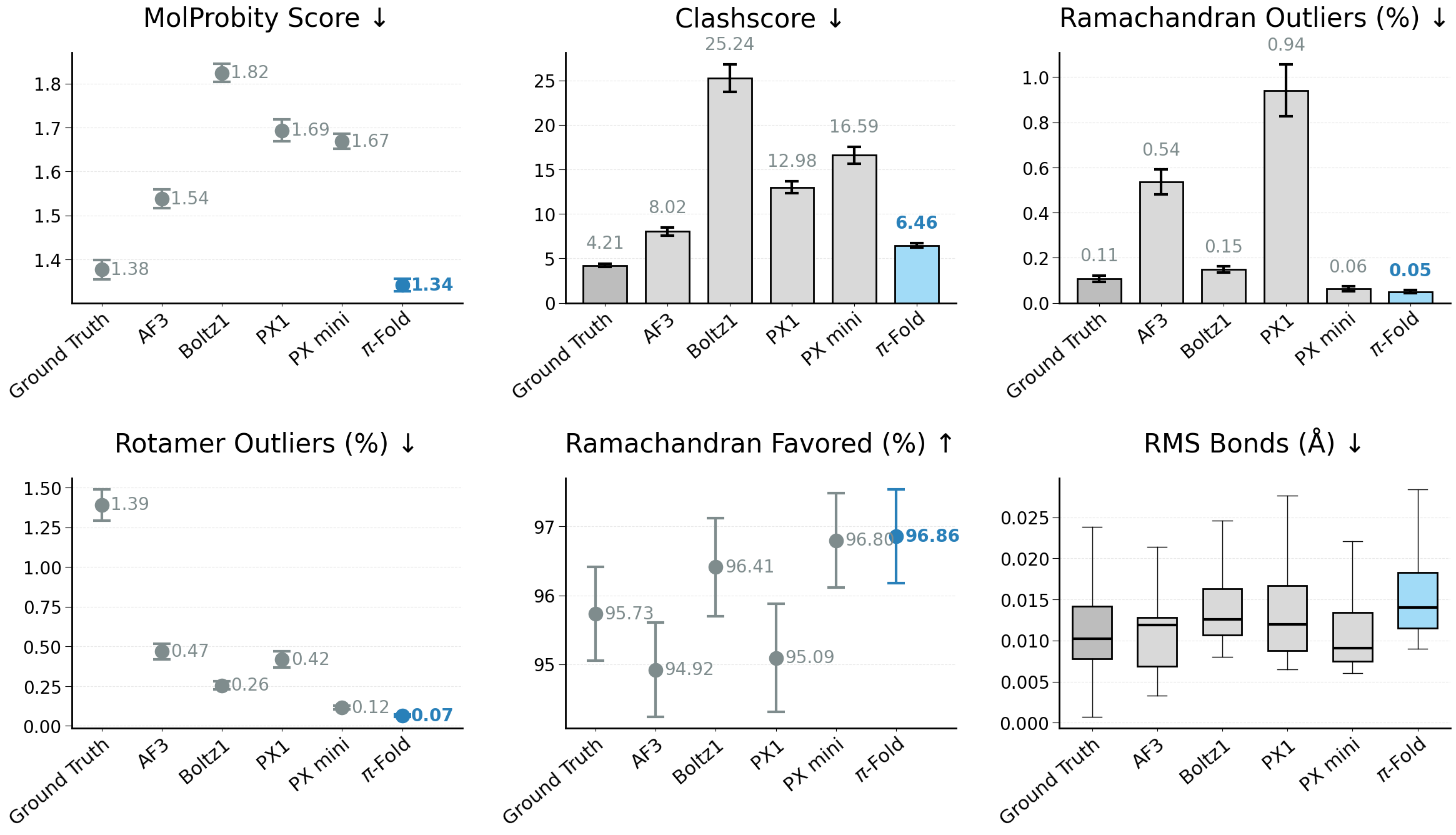}
    \caption{\textbf{Structural quality evaluation on FoldBench.} This figure expands upon Table 1 by including 95\% confidence intervals (error bars) and Root Mean Square (RMS) bond length deviations (box plot, bottom right). \framework{} (blue) achieves the best overall MolProbity score, lowest clashscore, and fewest stereochemical outliers. While \framework{} exhibits a marginally higher median RMS bond deviation than Boltz1, the absolute deviations remain structurally negligible ($< 0.02$\,\AA), representing a favorable physical trade-off for the substantial reduction in steric clashes.}
    \label{fig:extended_molprobity}
\end{figure}

\begin{figure}[H]
    \centering
    \includegraphics[width=0.99\linewidth]{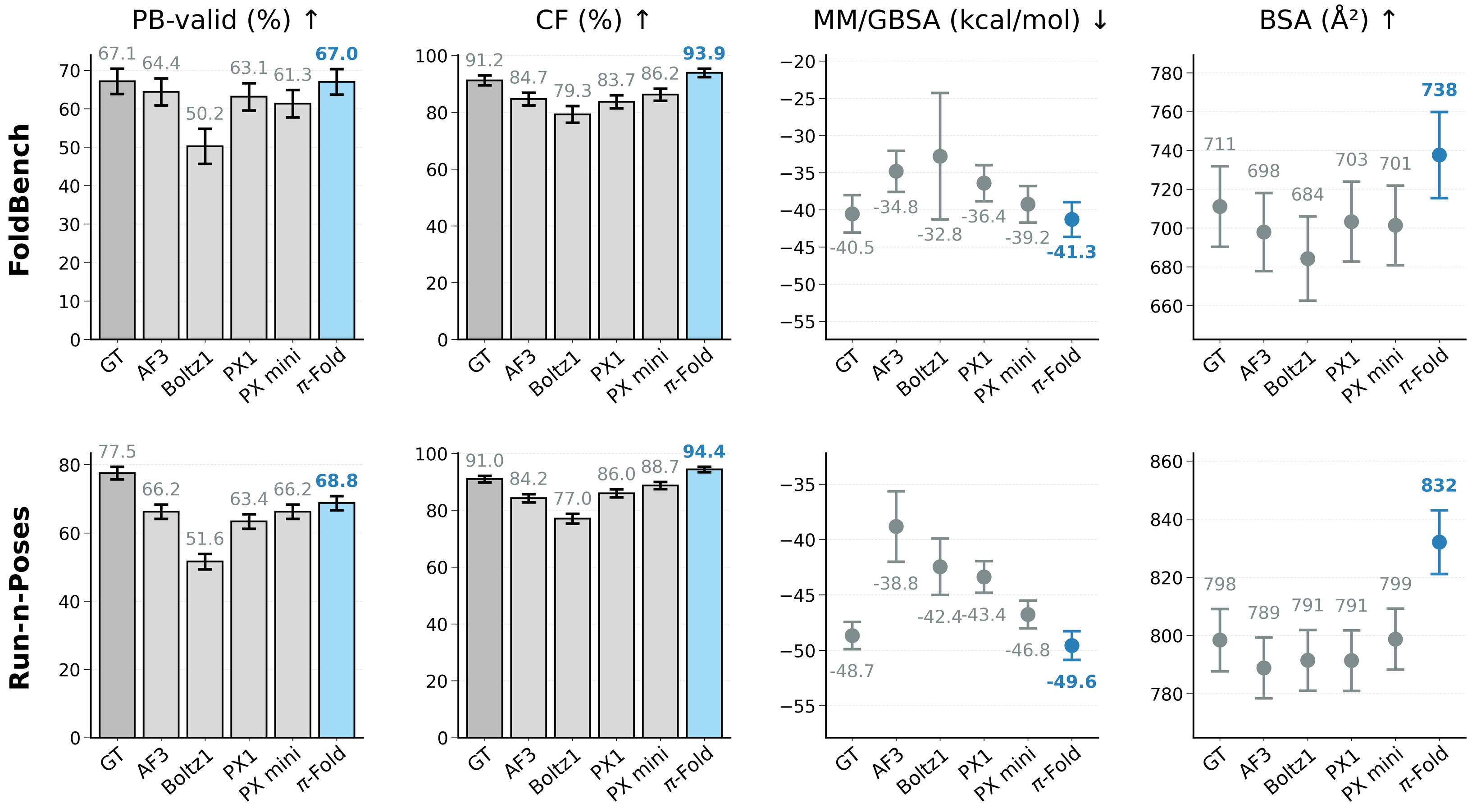}
    \caption{\textbf{Protein--ligand interface evaluation on FoldBench and Run-N-Poses.} Performance is evaluated across four criteria: ligand geometric validity via PoseBusters (PB-valid), percentage of completely clash-free complexes (CF), estimated binding free energy (MM/GBSA), and buried surface area (BSA). Error bars denote 95\% confidence intervals. \framework{} consistently achieves the strongest performance among all evaluated generative models. Consistent with its physics-informed reinforcement learning objective, \framework{} significantly improves geometric validity and reduces steric clashes, while simultaneously forming tighter, more thermodynamically favorable binding interfaces.}
    \label{fig:extended_ligand_grid}
\end{figure}

As illustrated in Figure \ref{fig:extended_molprobity} and Figure \ref{fig:extended_ligand_grid}, \framework{} yields remarkably tight confidence intervals across both FoldBench and Run-N-Poses. In terms of global stereochemistry (Figure \ref{fig:extended_molprobity}), the variance in \framework{}'s rotamer and Ramachandran outliers is near zero, indicating that the policy has fundamentally internalized idealized backbone and side-chain dihedral distributions. While \framework{} exhibits a marginally wider distribution for RMS bond length deviations compared to highly constrained models like Boltz1, the absolute median deviation remains strictly below 0.02\,\AA. In computational biophysics, deviations of this magnitude are considered structurally negligible—falling well within the range of natural thermal fluctuations at physiological temperatures—and represent a highly favorable thermodynamic trade-off for the massive, consistent reduction in steric clashes.

Similarly, at the protein--ligand interface (Figure \ref{fig:extended_ligand_grid}), \framework{} consistently outputs clash-free complexes with tight energetic bounds. The narrow confidence intervals for the MM/GBSA binding free energies suggest that the AutoDock Vina-derived reward successfully taught the model to reliably locate deep, stable thermodynamic wells across diverse pocket topologies.

\textbf{Per-Reward Ablation.} To isolate the contribution of each reward component, we trained three single-reward models---Rosetta-only, Vina-only, and strain-only---for 10k steps on the same data mixture, and evaluated them alongside the full \framework{} model on FoldBench under identical confidence-based selection. We report both geometry/validity metrics and an affinity correlation (gnina CNN on CASP16), which is only partially dependent on the Vina terms used in training.

\begin{table}[H]
    \centering
    \setlength{\tabcolsep}{4pt}
    \small
    \begin{tabular}{lcccc}
        \toprule
        \textbf{Reward} & \textbf{MolProbity $\downarrow$} & \textbf{Clashscore $\downarrow$} & \textbf{PB-valid (\%) $\uparrow$} & \textbf{CASP16 ($R$) $\uparrow$} \\
        \midrule
        Rosetta only
        & \makecell{\textbf{1.113} \\ \scriptsize [1.098, 1.128]}
        & \makecell{\textbf{3.421} \\ \scriptsize [3.241, 3.632]}
        & \textbf{73.8}
        & 0.474 \\
        \addlinespace
        Strain only
        & \makecell{1.583 \\ \scriptsize [1.567, 1.599]}
        & \makecell{12.893 \\ \scriptsize [12.334, 13.480]}
        & 69.5
        & 0.479 \\
        \addlinespace
        Vina only
        & \makecell{1.790 \\ \scriptsize [1.773, 1.806]}
        & \makecell{21.567 \\ \scriptsize [20.407, 22.946]}
        & 60.7
        & 0.466 \\
        \addlinespace
        \textbf{\framework{}}
        & \makecell{1.367 \\ \scriptsize [1.352, 1.383]}
        & \makecell{7.030 \\ \scriptsize [6.754, 7.322]}
        & 70.1
        & \textbf{0.529} \\
        \bottomrule
    \end{tabular}
    \caption{Per-reward ablation on FoldBench and CASP16 (10k steps, confidence-based selection). Each single reward optimizes its own axis---Rosetta drives stereochemistry (best MolProbity, clashscore, PB-valid), while Vina-only is worst on every geometry and validity metric. On independent affinity (gnina), Vina-only does not reproduce the full model's correlation, indicating the affinity gains are not reward-hacking. Only the composite reward is strong across all axes.}
    \label{tab:per_reward_ablation}
\end{table}

Each single reward optimizes its own objective at the expense of the others. Rosetta-only yields the best stereochemistry and even the best PB-valid, since its clash and geometry penalties already exclude most invalid poses; strain-only, which constrains torsional energy rather than clashes, ranks lower. Vina-only is the worst on every geometry and validity metric---optimizing affinity in isolation degrades structure, the reward-hacking the composite is designed to prevent. Critically, on the independent scorer, Vina-only does not reproduce \framework{}'s affinity correlation (0.466 vs.\ 0.529): if the gains were simply Vina-reward hacking, Vina-only would be expected to lead, yet it trails. This indicates the composite captures genuine affinity-relevant geometry rather than exploiting the reward.

\textbf{RL vs SFT.} To isolate whether the performance gains of \framework{} stem strictly from the physics-informed RL framework or simply from exposure to the augmented training data distribution, we conducted a controlled ablation comparing our GRPO-based RL against standard Supervised Fine-Tuning (SFT). Both the \framework{} (RL) and SFT models were fine-tuned on the same augmented data mixture (50\% PDB, 25\% ph4 synthetic, and 25\% monomer distillation) for 8,000 steps. To provide the strongest possible baseline for SFT, all training targets in the augmented dataset were pre-processed using a Rosetta relaxation protocol. This ensured that the SFT model was trained via maximum-likelihood on idealized, clash-free ground-truth coordinates. Both models utilized identical network configurations, though SFT was tuned using its own empirically optimal learning rate. For a fair inference comparison, both models were evaluated under a reduced sampling budget of 2 seeds with 5 diffusion samples each.

\begin{table}[H]
    \centering
    \setlength{\tabcolsep}{3pt} 
    \small
    \begin{tabular}{lccccc} 
        \toprule
        \textbf{Model} & \textbf{Molprobity $\downarrow$} & \textbf{Clashscore $\downarrow$} & \textbf{Rama\_outliers $\downarrow$} & \textbf{Rota\_outliers $\downarrow$} & \textbf{Rama\_favored $\uparrow$} \\ 
        \midrule
        Baseline 
        & \makecell{1.67 \\ \scriptsize [1.65, 1.67]} 
        & \makecell{16.59 \\ \scriptsize [15.74, 17.58]} 
        & \makecell{0.06 \\ \scriptsize [0.05, 0.07]} 
        & \makecell{0.12 \\ \scriptsize [0.10, 0.13]} 
        & \makecell{96.80 \\ \scriptsize [96.10, 97.46]} \\
        SFT
        & \makecell{1.43 \\ \scriptsize [1.41, 1.44]} 
        & \makecell{8.68 \\ \scriptsize [8.12, 9.23]} 
        & \makecell{0.07 \\ \scriptsize [0.06, 0.08]} 
        & \makecell{0.07 \\ \scriptsize [0.06, 0.08]} 
        & \makecell{96.72 \\ \scriptsize [96.0, 97.44]} \\
        \addlinespace
        RL
        & \makecell{1.39 \\ \scriptsize [1.37, 1.41]} 
        & \makecell{7.92 \\ \scriptsize [7.05, 8.78]} 
        & \makecell{0.05 \\ \scriptsize [0.04, 0.06]} 
        & \makecell{0.07 \\ \scriptsize [0.06, 0.08]} 
        & \makecell{96.77 \\ \scriptsize [96.05, 97.49]} \\
        \bottomrule
    \end{tabular}
    \caption{Ablation comparing Supervised Fine-Tuning (SFT) and Reinforcement Learning (RL) on the identical augmented dataset for 8,000 steps. Despite the SFT targets being pre-relaxed to remove steric clashes, \framework{} (RL) achieves superior global stereochemistry, demonstrating that direct optimization of physical rewards is essential for high-fidelity structure prediction.}
    \label{tab:rl_vs_sft}
\end{table}

As shown in Table \ref{tab:rl_vs_sft}, training on the enriched, Rosetta-relaxed dataset via SFT yields improvements over the base model, demonstrating that data augmentation does provide some benefit. However, the SFT approach underperforms \framework{} (RL) across the most critical biophysical metrics.

Despite being trained exclusively on idealized, clash-free coordinates, the likelihood-based SFT objective struggles to fully internalize the strict physical rules governing atomic interactions. Because maximum-likelihood training penalizes global coordinate deviations equally, it lacks the sensitivity required to strongly correct localized, high-energy violations like severe atomic overlaps. As a result, the SFT model still exhibits a higher clashscore (8.68 vs 7.92) and a worse overall MolProbity score (1.43 vs 1.39) compared to RL. This confirms that the explicit optimization of physical rewards—rather than just the augmented data distribution—is the primary driver of the model's high physical fidelity.

\textbf{Training-Time RL vs. Inference-Time Steering.} A common alternative to reinforcement learning in structural biology is to apply physical potentials post-hoc during the inference phase. Recent state-of-the-art models, such as Boltz2, introduce an explicit inference-time steering mechanism to mitigate physical hallucinations (e.g., overlapping chains, non-planar aromatic rings, and severe steric clashes). Specifically, Boltz2x employs a Feynman-Kac (FK) steering framework combined with Sequential Monte Carlo (SMC) resampling. Under this paradigm, the reverse diffusion transition kernel is tilted by a time-dependent energy function, which applies flat-bottomed penalties for chiral, planar, and clash violations. At each timestep, multiple particles are proposed, adjusted via gradient descent with respect to the energy potential (backwards universal guidance), and periodically resampled based on importance weights.

\begin{table}[H]
    \centering
    \setlength{\tabcolsep}{3pt} 
    \begin{tabular}{lccccc} 
        \toprule
        \textbf{Model} & \textbf{Molprobity $\downarrow$} & \textbf{Clashscore $\downarrow$} & \textbf{Rama\_outliers $\downarrow$} & \textbf{Rota\_outliers $\downarrow$} & \textbf{Rama\_favored $\uparrow$} \\ 
        \midrule
        Boltz2  
        & \makecell{1.51 \\ \scriptsize [1.48, 1.53]} 
        & \makecell{10.83 \\ \scriptsize [10.13, 11.53]} 
        & \makecell{0.046 \\ \scriptsize [0.035, 0.057]} 
        & \makecell{0.245 \\ \scriptsize [0.201, 0.289]} 
        & \makecell{97.24 \\ \scriptsize [96.42, 98.05]} \\
        \addlinespace
        Boltz2x 
        & \makecell{1.51 \\ \scriptsize [1.48, 1.53]} 
        & \makecell{10.69 \\ \scriptsize [9.99, 11.38]} 
        & \makecell{0.052 \\ \scriptsize [0.040, 0.064]} 
        & \makecell{0.256 \\ \scriptsize [0.211, 0.301]} 
        & \makecell{97.22 \\ \scriptsize [96.40, 98.03]} \\
        \addlinespace
        \textbf{\framework{}} 
        & \makecell{\textbf{1.27} \\ \scriptsize [1.26, 1.29]} 
        & \makecell{\textbf{5.34} \\ \scriptsize [5.10, 5.59]} 
        & \makecell{\textbf{0.036} \\ \scriptsize [0.028, 0.044]} 
        & \makecell{\textbf{0.062} \\ \scriptsize [0.050, 0.073]} 
        & \makecell{\textbf{97.39} \\ \scriptsize [96.57, 98.21]} \\
        \bottomrule
    \end{tabular}
    \caption{Structural quality comparison on a temporally filtered subset of FoldBench ($n=784$). All metrics are reported as the mean $\pm$ the 95\% confidence interval. Boltz2x denotes the Boltz2 model running with explicit inference-time physical potentials to steer predicted poses toward physical plausibility. Notably, despite Boltz2x employing post-hoc physical steering during sampling, \framework{} achieves significantly better performance across all criteria, reducing steric clashes by half and achieving near-zero side-chain rotamer outliers. These results demonstrate that internalizing physics into the model policy directly during training via reinforcement learning yields fundamentally superior stereochemical consistency compared to inference-time corrections.}
    \label{tab:temporal_foldbench}
\end{table}

To evaluate the efficacy of our RL approach against this sophisticated inference-time steering, we compare \framework{} to Boltz2 and its steered variant, Boltz2x. To ensure a rigorously fair, zero-shot evaluation without data leakage, we restrict this analysis to a temporally filtered subset of FoldBench containing only structures deposited after the Boltz2 training data cutoff (June 1, 2023).

As shown in Table \ref{tab:temporal_foldbench}, while Boltz2x's inference-time SMC steering provides a marginal improvement over the unsteered Boltz2 model, it still fundamentally fails to resolve severe structural violations. In contrast, \framework{}—which amortizes the physical constraints directly into the neural network weights during training—halves the steric clashscore (5.34 vs 10.69) and virtually eliminates rotamer outliers. These results reveal a core limitation of inference-time steering: for physical constraints that are rarely satisfied by the base data distribution, post-hoc gradient steps and particle filtering frequently fail to locate the rare, physically valid conformer, often becoming trapped in high-energy local minima.

\textbf{Extended Downstream Evaluation.} While Pearson correlation captures linear relationships, virtual screening and drug discovery pipelines rely heavily on the accurate relative ranking of candidate compounds. In Table \ref{tab:downstream_metrics}, we extend the downstream biophysical analysis to include Spearman ($\rho$) and Kendall ($\tau$) rank correlations, as well as centered Mean Absolute Error (cen. MAE). 

\begin{table}[H]
\centering
\begin{tabular}{l l c c c c}
\toprule
\textbf{Dataset} & \textbf{Model} & \textbf{Pearson ($R$) $\uparrow$} & \textbf{Spearman ($\rho$) $\uparrow$} & \textbf{Kendall ($\tau$) $\uparrow$} & \textbf{MAE $\downarrow$} \\
\midrule

\multirow{7}{*}{\textbf{CASP16}}
 & Boltz2$^*$   & 0.624 & 0.608 & 0.431 & 0.944 \\
 \cmidrule{2-6}
 & \textbf{\framework{}} & \textbf{0.468} & \textbf{0.429} & 0.297 & \textbf{1.917} \\
 & PX Mini      & 0.356 & 0.345 & 0.236 & 2.202 \\
 & PX1          & 0.344 & 0.410 & \textbf{0.327} & 2.200 \\
 & Boltz2       & 0.338 & 0.350 & 0.247 & 2.299 \\
 & AF3          & 0.254 & 0.418 & 0.293 & 3.087 \\
 & Boltz1       & 0.146 & 0.191 & 0.142 & 3.015 \\
\midrule

\multirow{7}{*}{\textbf{OpenFE}}
 & Boltz2$^*$   & 0.626 & 0.607 & 0.437 & 1.131 \\
 \cmidrule{2-6}
 & \textbf{\framework{}} & \textbf{0.558} & 0.447 & \textbf{0.344} & 1.727 \\
 & PX Mini      & 0.537 & 0.446 & 0.312 & 1.856 \\
 & AF3          & 0.542 & \textbf{0.487} & 0.312 & 1.755 \\
 & PX1          & 0.543 & 0.474 & 0.335 & 1.708 \\
 & Boltz2       & 0.534 & 0.452 & 0.318 & \textbf{1.663} \\
 & Boltz1       & 0.220 & 0.420 & 0.295 & 2.901 \\
\midrule

\multirow{5}{*}{\textbf{SKEMPI}}
 & \textbf{\framework{}} & \textbf{0.631} & \textbf{0.564} & 0.414 & 1.288 \\
 & AF3          & 0.613 & 0.536 & 0.385 & 1.313 \\
 & PX Mini      & 0.611 & 0.561 & \textbf{0.444} & 1.277 \\
 & PX1          & 0.611 & 0.530 & 0.379 & 1.302 \\
 & Boltz1       & 0.603 & 0.526 & 0.392 & \textbf{1.273} \\

\bottomrule
\end{tabular}
\caption{Quantitative evaluation on downstream experimental binding affinity and mutation effect benchmarks. Performance is measured via Pearson correlation ($R$), Spearman rank correlation ($\rho$), Kendall rank correlation ($\tau$), and centered Mean Absolute Error (MAE). For the protein--ligand datasets (CASP16 and OpenFE), evaluation is conducted by scoring explicitly generated 3D atomic coordinates using the Gnina energy function. For SKEMPI (protein--protein interface mutations), generated 3D structures are scored using CATH-DDG. Boltz2$^*$ circumvents structure-based Gnina scoring by predicting binding affinity directly via an auxiliary scalar confidence head. To provide a fair structural comparison, we also include Boltz2's explicitly generated 3D geometries using the identical Gnina protocol applied to all other methods. When evaluated strictly on structural geometry, Boltz2's performance drops significantly. Among all generative architectures evaluated purely on the biophysical quality of their explicit 3D conformations, \framework{} consistently yields the highest Pearson correlation and low MAE on ligand tasks, demonstrating that physics-informed RL bridges the gap between pure structure generation and actionable thermodynamic modeling.}
\label{tab:downstream_metrics}
\end{table}

Crucially, this extended table highlights a critical vulnerability in current structure prediction evaluations. While Boltz2 appears to achieve high correlation scores via its auxiliary affinity head (Boltz2$^*$), this scalar prediction is decoupled from the actual 3D geometry it generates. When we force Boltz2 to be evaluated strictly on the physical validity of its explicitly generated 3D atomic coordinates, using the identical combined Gnina protocol applied to all other models (Boltz2 (Gnina)), its performance drops significantly. On CASP16, its Pearson correlation drops from 0.624 to 0.338. This discrepancy underscores the value of \framework{}'s approach: by explicitly training the generative trajectory to maximize biophysical rewards, the model yields true, actionable 3D geometries rather than relying on black-box scalar approximations. Among all structure-generating models, \framework{} consistently achieves the low MAE and highest Pearson correlation.

\textbf{SDE Formulation vs. Karras Stochastic Sampler.} As detailed in Section \ref{methods:pifold}, \framework{} explicitly utilizes a reverse-time Euler-Maruyama SDE during the GRPO fine-tuning phase to provide the action stochasticity necessary for policy exploration. However, during the final evaluation of the model, we observed that applying different numerical integration strategies during inference heavily impacts the physical fidelity of the generated structures. To justify our inference-time sampling protocol, we conducted an ablation comparing our training-time Euler-Maruyama SDE against the standard stochastic AF3 sampler (based on EDM noise churning) used by the base architecture of the final training checkpoint.

As shown in Table \ref{tab:sde_vs_karras}, while the Euler-Maruyama SDE is employed during training, substituting it with the AF3 sampler during inference empirically yields superior structural geometries. Specifically, the AF3 sampler reduces the clashscore from 8.97 to 6.45 and improves the overall MolProbity score from 1.50 to 1.34, while also lowering backbone and side-chain outliers. Based on these empirical results, we adopt the AF3 stochastic sampler for all downstream evaluations.

\begin{table}[t]
    \centering
    \setlength{\tabcolsep}{3pt} 
    \small
    \begin{tabular}{lccccc} 
        \toprule
        \textbf{Model} & \textbf{MolProbity $\downarrow$} & \textbf{Clashscore $\downarrow$} & \textbf{Rama\_outliers $\downarrow$} & \textbf{Rota\_outliers $\downarrow$} & \textbf{Rama\_favored $\uparrow$} \\ 
        \midrule
        SDE 
        & \makecell{1.50 \\ \scriptsize [1.49, 1.52]} 
        & \makecell{8.97 \\ \scriptsize [8.68, 9.26]} 
        & \makecell{0.07 \\ \scriptsize [0.07, 0.08]} 
        & \makecell{0.18 \\ \scriptsize [0.16, 0.2]} 
        & \makecell{96.33 \\ \scriptsize [95.61, 97.05]} \\
        \addlinespace
        AF3 Sampler
        & \makecell{1.34 \\ \scriptsize [1.33, 1.35]} 
        & \makecell{6.45 \\ \scriptsize [6.15, 6.78]} 
        & \makecell{0.05 \\ \scriptsize [0.04, 0.06]} 
        & \makecell{0.07 \\ \scriptsize [0.06, 0.08]} 
        & \makecell{96.86 \\ \scriptsize [96.16, 97.52]} \\
        \bottomrule
    \end{tabular}
    \caption{Ablation of inference-time sampling strategies using the fully trained \framework{} model on FoldBench. All metrics are reported as the mean $\pm$ the 95\% confidence interval. While the Euler-Maruyama SDE is utilized during training to enable tractable GRPO updates, empirical evaluation demonstrates that the standard AF3 stochastic sampler yields superior physical fidelity and stereochemistry during inference.}
    \label{tab:sde_vs_karras}
\end{table}

\textbf{Virtual Screening.} Recent independent evaluations of biomolecular foundation models have highlighted a critical vulnerability in large-scale virtual screening \cite{wan2026reliability}: while models like Boltz-2 can achieve moderate global correlations on massive compound libraries, their ranking capabilities often collapse entirely when evaluating the most potent candidates. This failure stems from a deep reliance on training data distributions. To demonstrate that physics-informed reinforcement learning mitigates this limitation, we evaluated \framework{} on two rigorous virtual screening datasets (3CLPro and TNKS2). These datasets comprise over 38,000 expertly designed compounds, benchmarked against high-precision ESMACS binding free energy calculations. 

\begin{figure}[t]
    \centering

    \begin{minipage}[c]{0.4\textwidth}
        \centering
        \includegraphics[width=\linewidth]{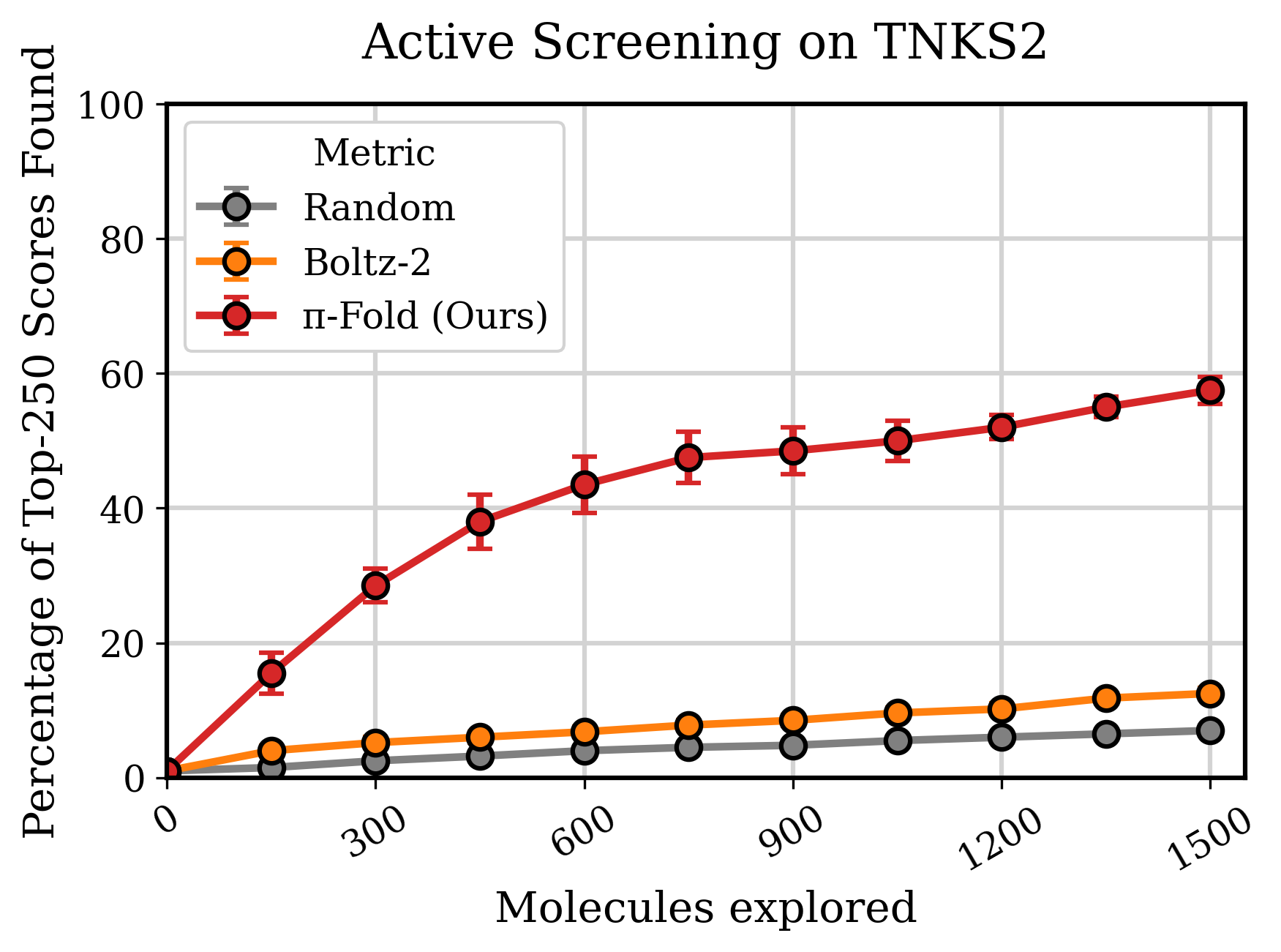}
    \end{minipage}
    \begin{minipage}[c]{0.40\textwidth}
        \centering
        \setlength{\tabcolsep}{3pt}
        \begin{tabular}{llcc}
            \toprule
            \textbf{Target} & \textbf{Model} & \textbf{Full} & \textbf{Top 1000} \\ 
            \midrule
            \multirow{2}{*}{3CLPro}
                & Boltz2 & 0.236 & -0.100 \\
                & \framework{} & \textbf{0.250} & \textbf{0.050} \\ 
            \midrule
            \multirow{2}{*}{TNKS2}
                & Boltz2 & 0.446 & -0.100 \\
                & \framework{} & \textbf{0.521} & \textbf{0.200} \\ 
            \bottomrule
        \end{tabular}
    \end{minipage}

    \caption{\textbf{Left:} Active screening on TNKS2 using Bayesian optimization to find the top 250 true ESMACS hits. Driven by \framework{}'s structural predictions, the framework recovers nearly 60\% of the hits after exploring 1,500 molecules. 
    \textbf{Right:} Pearson correlation ($R$) against ESMACS free energies. While Boltz-2's ranking collapses on the most potent Top-1000 candidates, \framework{} maintains a positive predictive signal.}
    \label{fig:active_screening}
\end{figure}

As shown in the table within Figure \ref{fig:active_screening}, while Boltz-2 achieves a moderate correlation on the full TNKS2 dataset ($R=0.446$), it suffers a catastrophic drop to a negative correlation ($R=-0.100$) when ranking the top 1000 compounds. In contrast, \framework{} maintains a positive predictive signal. By internalizing physical priors (via Rosetta and UFF strain rewards) rather than relying purely on data-driven heuristics, \framework{} generates high-fidelity 3D poses that allow established scoring functions (e.g., Vina) to accurately generalize to unseen, high-affinity interactions. Crucially, the physics-based fine-tuning anchors the model's geometry to physical reality, preventing the hallucination of unrealistic binding modes that commonly deceive black-box affinity predictors.

In practical drug discovery, the primary goal is early enrichment—identifying the highest-affinity molecules while synthesizing and screening the smallest possible fraction of the chemical library. To simulate this real-world scenario, we conducted an active screening experiment on the TNKS2 dataset using Bayesian optimization, following a protocol conceptually similar to MolPAL \cite{graff2021accelerating} to hunt for the top 250 true ESMACS hits. As depicted in Figure \ref{fig:active_screening}, \framework{} vastly accelerates hit discovery. After exploring just 1,500 molecules, the active learning agent driven by \framework{}'s structurally sound predictions successfully recovers nearly 60\% of the top 250 hits. Meanwhile, Boltz-2's predictions guide the optimization only marginally better than a random, blind search. These findings confirm that training with explicit physics-based rewards yields generalizable 3D conformations that are fundamentally superior for downstream, iterative drug design.

\section{Extended Human Evaluation}
\label{sec:casestudies}

\renewcommand{\arraystretch}{1.3}
\begin{longtable}{|p{1.5cm}|p{2.5cm}|p{4.0cm}|p{5.0cm}|}
\hline
\textbf{PDB ID} & \textbf{Complex type} & \textbf{Human evaluation} & \textbf{Notes} \\ \hline
7wkp (FoldBench) & Protein-RNA & All three models are reasonable & \framework{}'s RNA has a tendency to wrap around the protein \\ \hline
8xc1 (FoldBench) & Protein-RNA & All three models are reasonable & \framework{}'s RNA tends to wrap around the protein and is slightly different from the ground-truth\\ \hline
9aur (FoldBench) & Protein-RNA & \framework{} is better & AF3 and PX1's RNA extend outwards of the protein\\ \hline
7wii (FoldBench) & RNA-ligand & AF3 and PX1 are better & \framework{} predict the wrong ligand binding site. AF3 and PX1 get the correct pocket with slight variations \\ \hline
9g7c (FoldBench) & Monomer RNA & All three models are incorrect & All models predict disordered structures different from the groundtruth \\ \hline
7ftp (FoldBench) & Protein-ligand & \framework{} and AF3 are better & \framework{} and AF3's ligand is in the correct orientation and recovers interactions with residue N322\\ \hline
7eka (FoldBench) & Protein-ligand & All three models are incorrect & All models predict the wrong binding site \\ \hline
7fwo (FoldBench) & Protein-ligand & \framework{} and AF3 are better & \framework{}'s and AF3's ligand correctly recovers oxygen interaction with residue R130 \\ \hline
8uxs (FoldBench) & Protein-ligand & All three models are correct and similar & All three models correctly predicted the pocket and orientation of the ligand, with only slight variations with the tert-butylphenyl group. \\ \hline
8ooj (runs-n-poses) & Protein-ligand & AF3 is better & All three models predicted a correct pose and interactions. However, \framework{} and PX1 bent the angle of the triple bond. \\ \hline
8qtg (FoldBench) & Protein-ligand (allosteric pocket) & \framework{} is better & \framework{} correctly predicted the allosteric binding site and interacting residues (F230, Y227), failing only with the precise orientation of the ligand. AF3 and PX1 predicted the wrong binding site and retrieved few or no physical interactions. \\ \hline
8tbu (FoldBench) & Protein-ligand (allosteric pocket) & \framework{} and PX1 are better & \framework{} and PX1 correctly predicted the allosteric binding site and orientation of the ligand, despite having no input of the crystallized water molecule. AF3 predicted the correct pocket but with a wrong orientation \\ \hline
8txh (FoldBench) & Protein-ligand (allosteric pocket) & \framework{} and AF3 are better & \framework{} and AF3 correctly predicted the allosteric pocket and retrieved several interactions (with D13 (critical mutation), G61, D70, H96). AF3 additionally retrieved E64. PX1 predicted the wrong pocket.\\ \hline
7zib (FoldBench) & Protein-ligand (mutation) & \framework{} is better & All three models predicted the correct pocket and ligand's orientation. \framework{} best resembles the ground truth and establishes the most interactions. \\ \hline
8un3 (FoldBench) & Protein-ligand (multi-ligands and mutation) & AF3 is better & \framework{} and PX1 predicted the wrong pocket. AF3 correctly predicted the mutation-targeting pocket. \\ \hline
7t1d (FoldBench) & Protein-ligand (multi-ligands) & AF3 is better & AF3 best resembles the groundtruth orientation while \framework{} and PX1 get different functional groups in wrong positions \\ \hline
8oo5 (FoldBench) & Protein-ligand (multi-ligands) & AF3 is better & AF3 and PX1 predicted the correct pockets for both ligands, while \framework{} only retrieved one pocket successfully. Between AF3 and PX1, AF3 better resembles the ground truth. \\ \hline
8i71 (FoldBench) & Protein-ligand (allosteric pocket and mutation) &  \framework{} and PX1 are better & \framework{} and PX1 predict the correct pocket (protein dimer or hexamer). AF3 predict a wrong pocket \\ \hline
8b9e (FoldBench) & Protein-ligand (mutation) & All three models are correct and similar & All three models predicted the correct ligand orientation, with slight variations in the thiophene ring. \\ \hline
7qzx (FoldBench) & Protein-ligand & AF3 is better & AF3 and \framework{} recovers all hydrogen bonds from the groundtruth while PX1 miss one interactions. AF3 additionally predicts the correct position of the ring \\ \hline
7ftu (runs-n-poses) & Protein-ligand (low pocket similarity) & \framework{} and PX1 are better & \framework{} and PX1 correctly predicted the pocket and retrieved several interactions (with R216 and S218). PX1 additionally retrieved T51, but the sulfoamide group is misplaced. AF3 predicted the wrong pocket. \\ \hline
8p0m (runs-n-poses) & Protein-ligand (low pocket similarity) & \framework{} and PX1 are better & \framework{} and PX1 correctly predicted the pocket and retrieved interactions with residues K84 and E203. AF3 predicted the wrong pocket.\\ \hline
7xek (runs-n-poses) & Protein-ligand & \framework{} and PX1 are better & All three models predicted similar and correct poses, but AF3's ligand severely clashed with R359 of protein.\\ \hline
8clq (runs-n-poses) & Protein-ligand (mutation) & \framework{} is better & H286Y mutation alters the pocket, but AF3's ligand still clashes with the mutated Y286. PX1 forces Y286 to clash with nearby S112 \\ \hline
8v8j (runs-n-poses) & Protein-ligand (mutation and cryptic pocket) & All three are incorrect & All three models cannot predict the cryptic pocket induced by this ligand. Out of the three poses, \framework{}'s prediction identifies more feasible interactions than AF3 and PX1 \\ \hline
8t4o (runs-n-poses) & Protein-ligand (multi-ligands) & \framework{} is better & Two ligands are packed together in a pocket. AF3 predicted a wrong pocket for the main ligand of interest (Y5C), while \framework{} and PX1 correctly predicted the ligands' packing. \framework{}'s orientation of the fluorine atom and the pyrrolopyrimidine ring better resembles the ground truth \\ \hline
8otv & Protein-ligand (low pocket similarity) & PX1 is better & All three models predicted the correct orientation of the ligand and recovered the interactions. However, \framework{} and AF3's prediction are slightly translated from the ground-truth, while PX1 is the best prediction \\ \hline
8skn (runs-n-poses) & Protein-ligand & All three are incorrect but feasible sites & The ground-truth structure shows a ligand bound to the protein-protein interface between two chains. None of the models predicted the correct pocket, but the sites are feasible. \\ \hline
7fuf (runs-n-poses) & Protein-ligand & All three are incorrect & The ligand orientation of the predictions are incorrect. Out of the three predictions, \framework{}'s pose established the most interactions \\ \hline
8b96 (FoldBench) & Protein-ligand & All three are correct and similar & All three models' predictions are in the correct orientation. Out of the three predictions, \framework{}'s pose established the most interactions \\ \hline
\caption{Human Evaluation Results of Structure Prediction Models}
\end{longtable}
\label{tab:evaluation_notes}

\begin{center}
\setlength{\tabcolsep}{0pt} %

\begin{longtable}{|c|c|c|c|}
\hline
\endfirsthead

\hline
\endhead

\hline
\endfoot

\hline
\endlastfoot

\gridimg{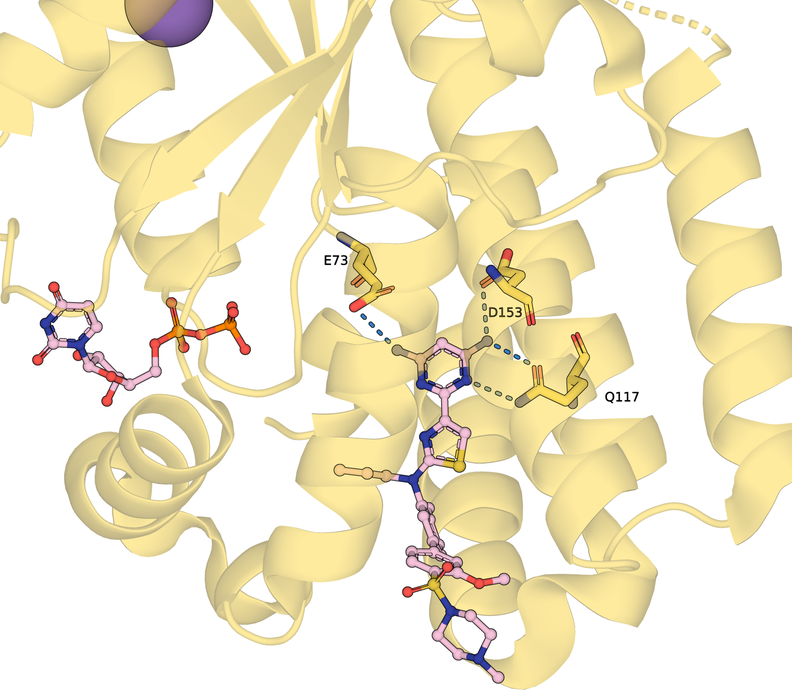}{7ZIB - GT} &
\gridimg{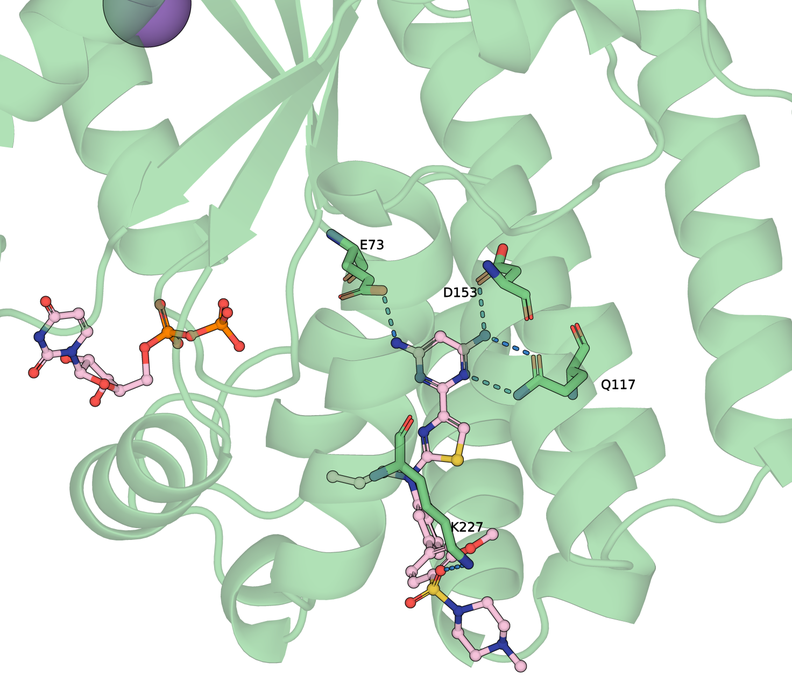}{\framework{}} &
\gridimg{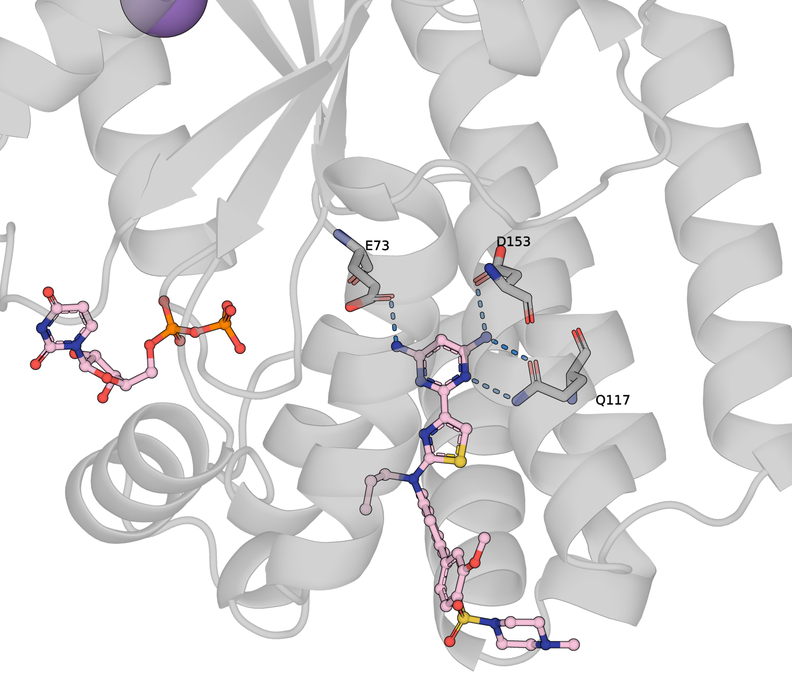}{AF3} &
\gridimg{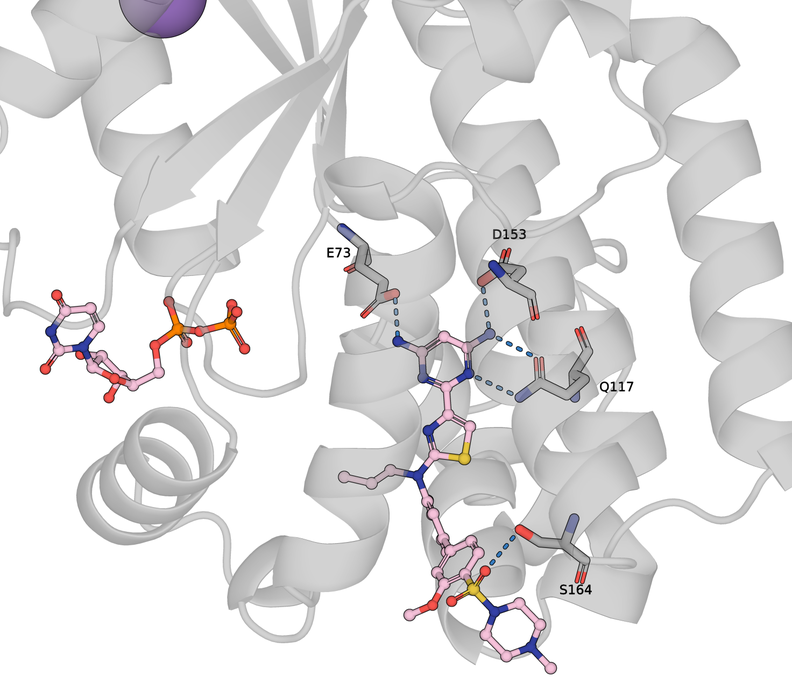}{PX1} \\
\hline

\gridimg{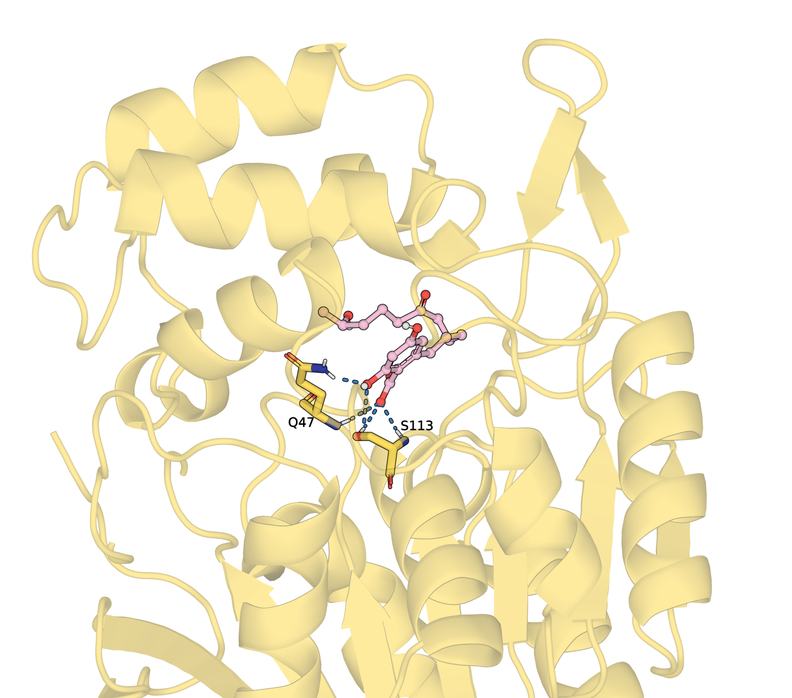}{8CLQ - GT} &
\gridimg{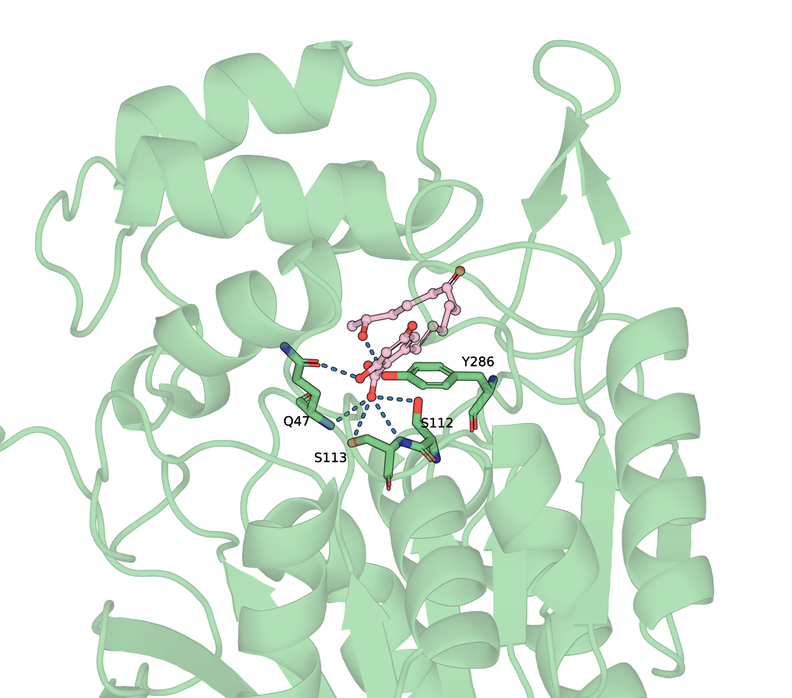}{\framework{}} &
\gridimg{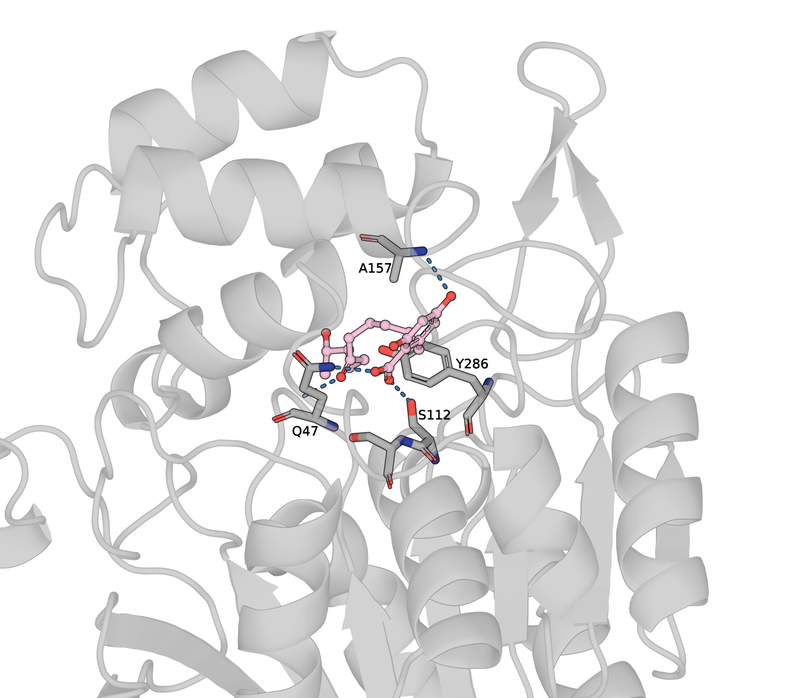}{AF3} &
\gridimg{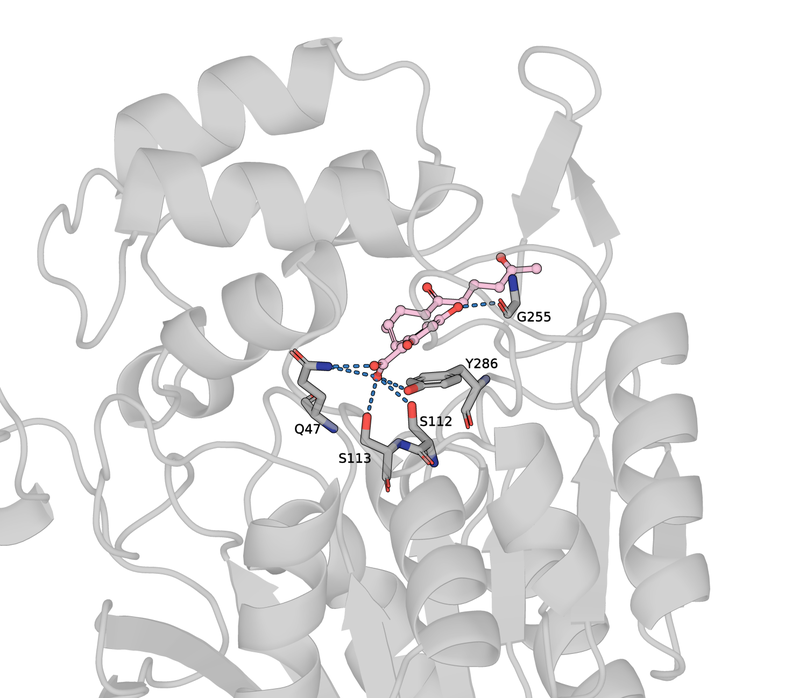}{PX1} \\
\hline

\gridimg{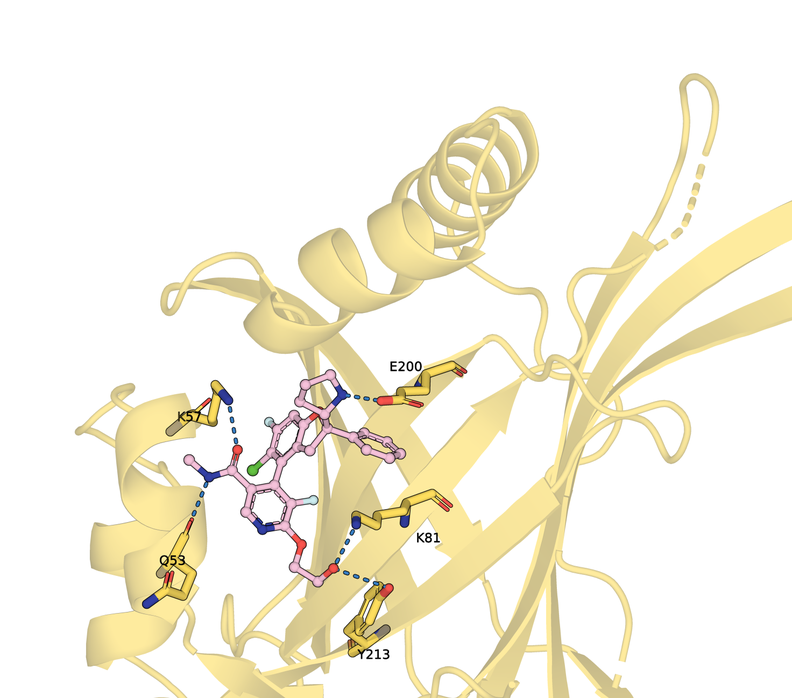}{8P0M - GT} &
\gridimg{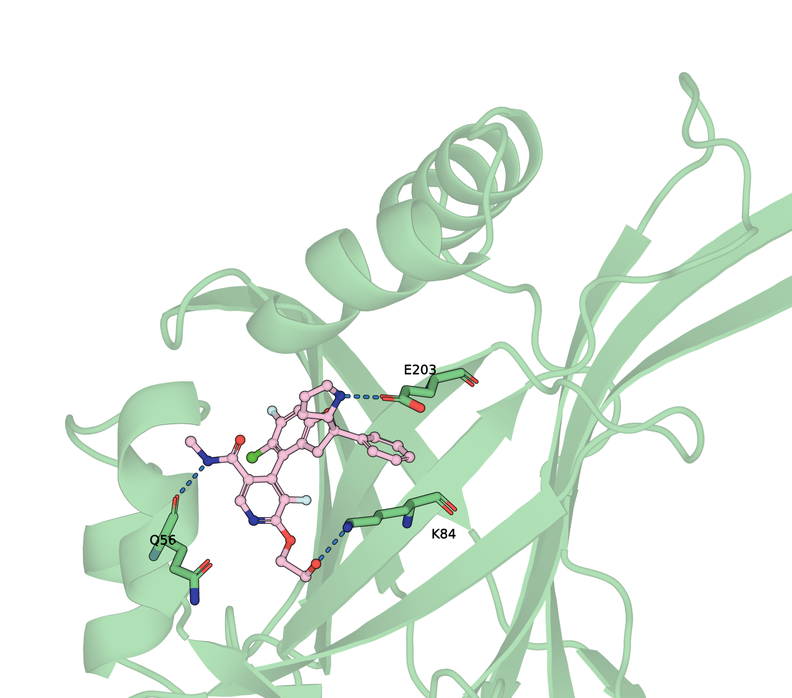}{\framework{}} &
\gridimg{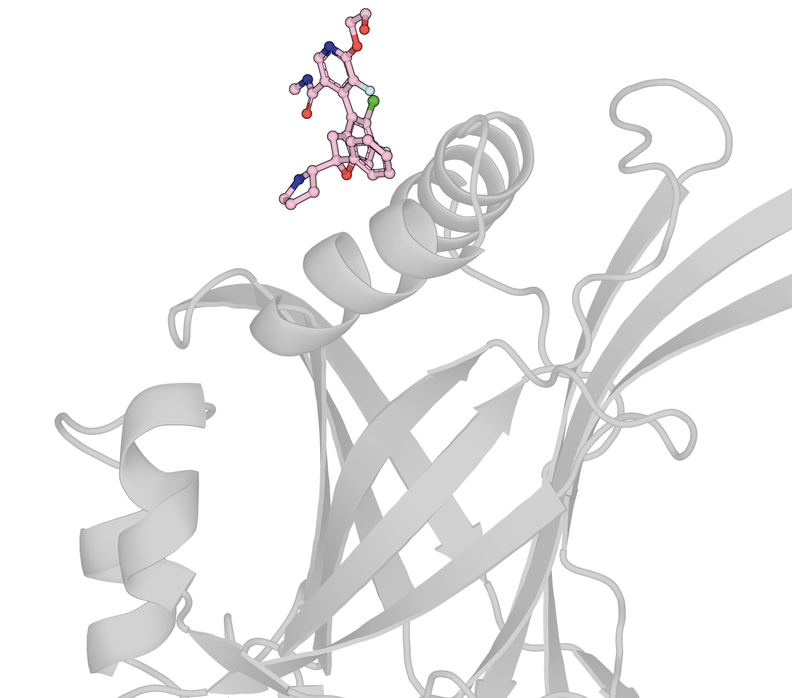}{AF3} &
\gridimg{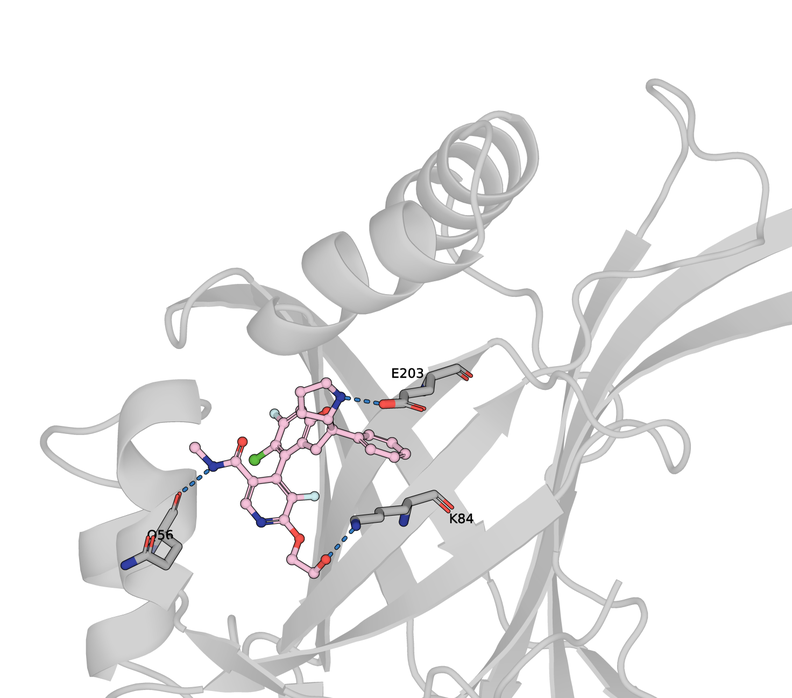}{PX1} \\
\hline

\gridimg{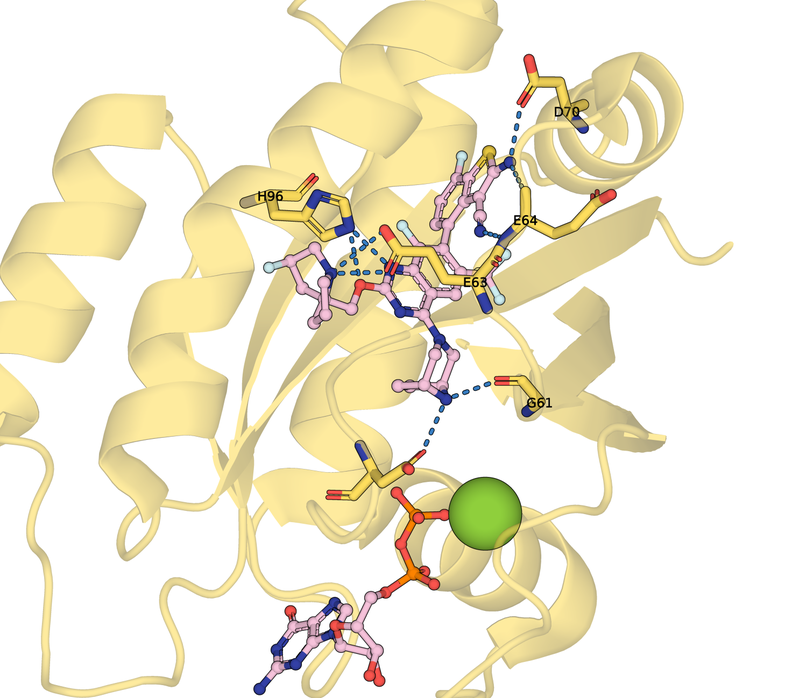}{8TXH - GT} &
\gridimg{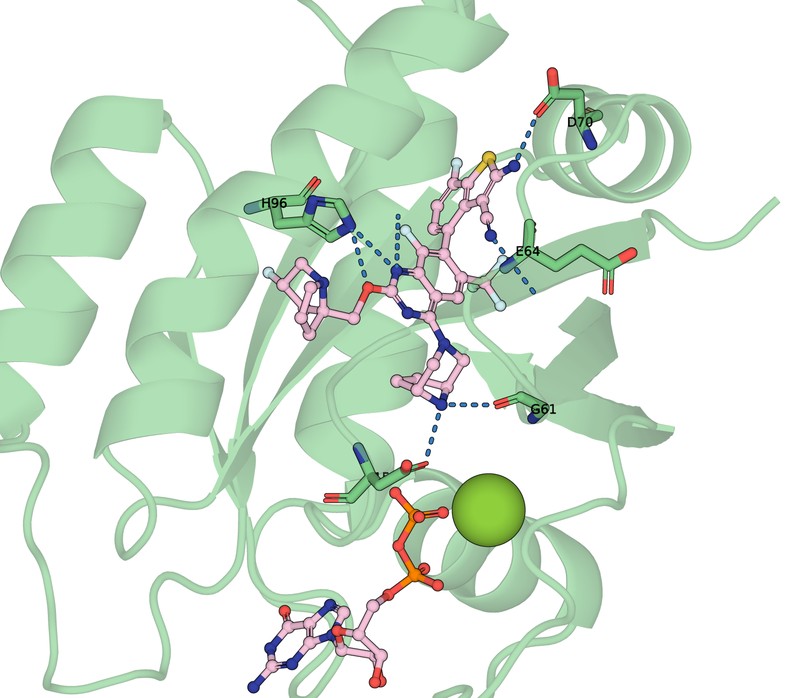}{\framework{}} &
\gridimg{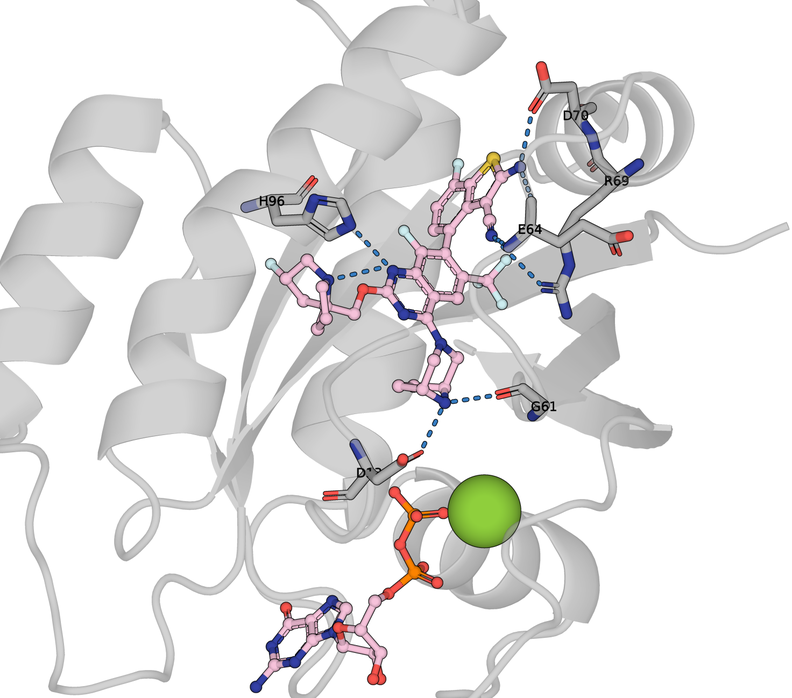}{AF3} &
\gridimg{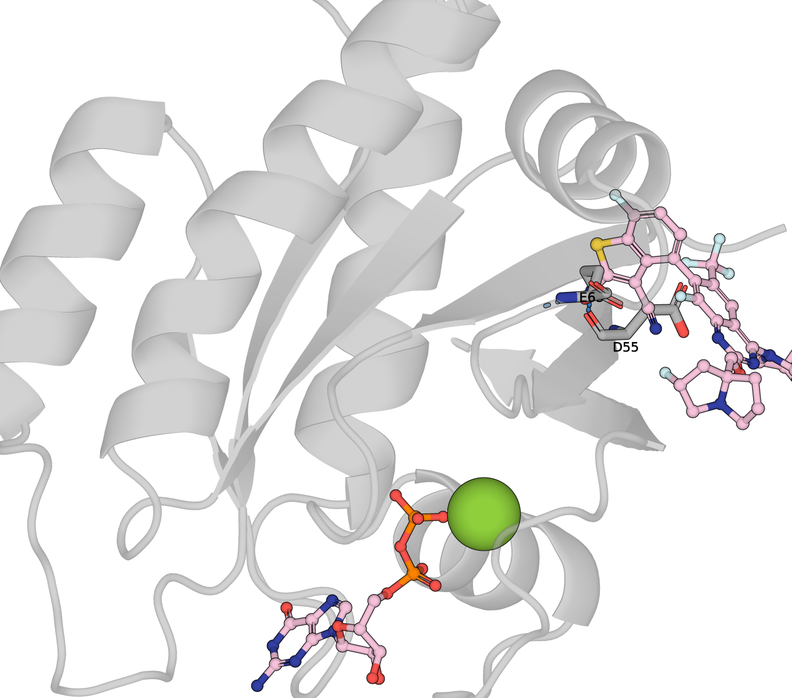}{PX1} \\
\hline

\gridimg{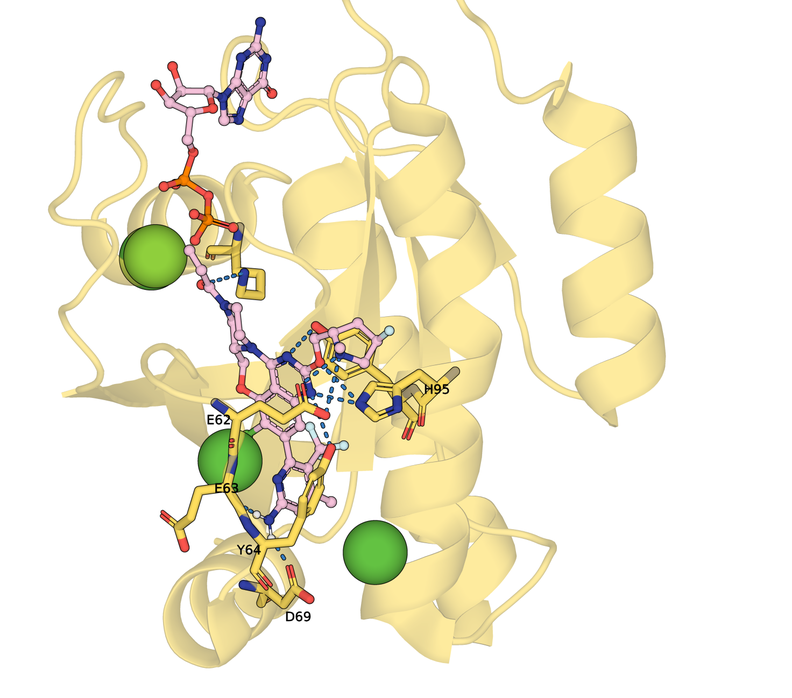}{8UN3 - GT} &
\gridimg{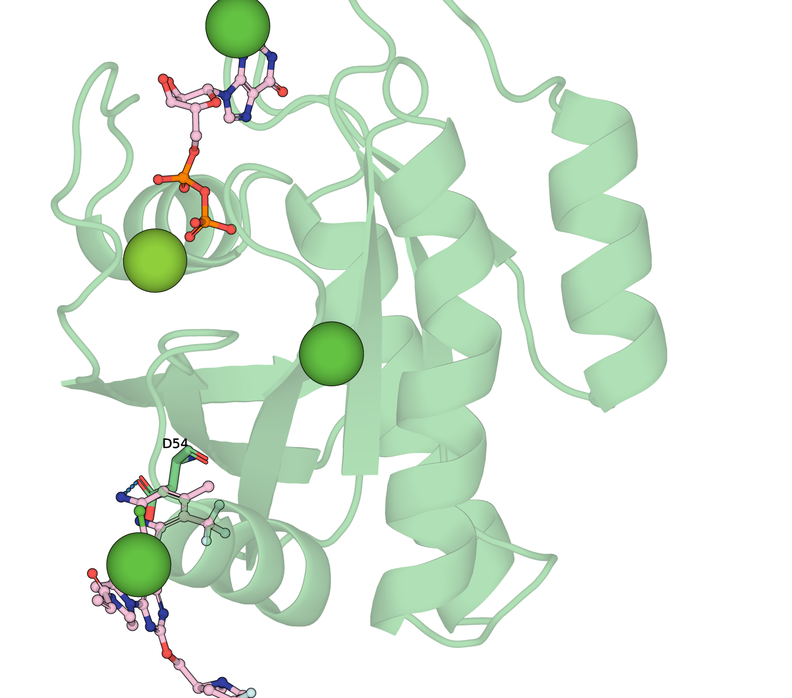}{\framework{}} &
\gridimg{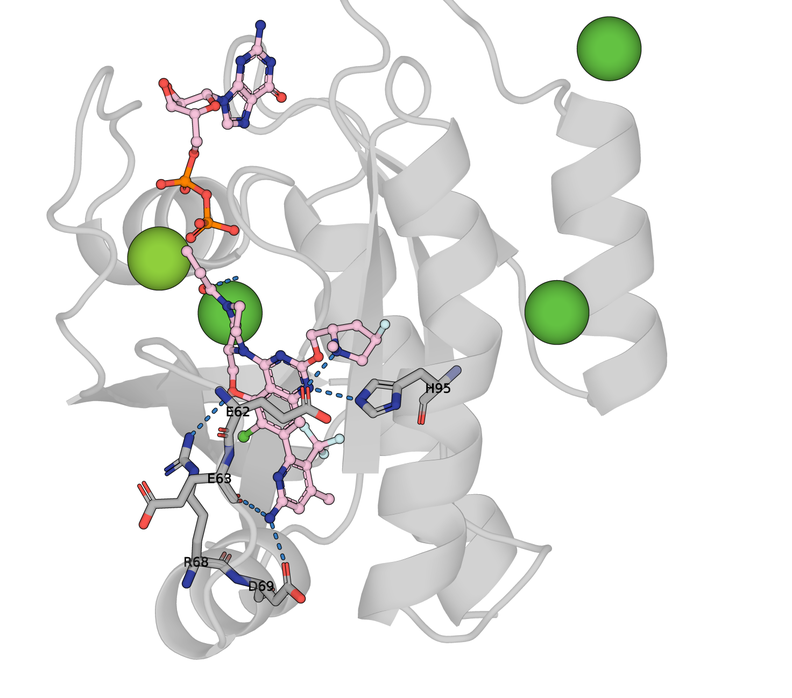}{AF3} &
\gridimg{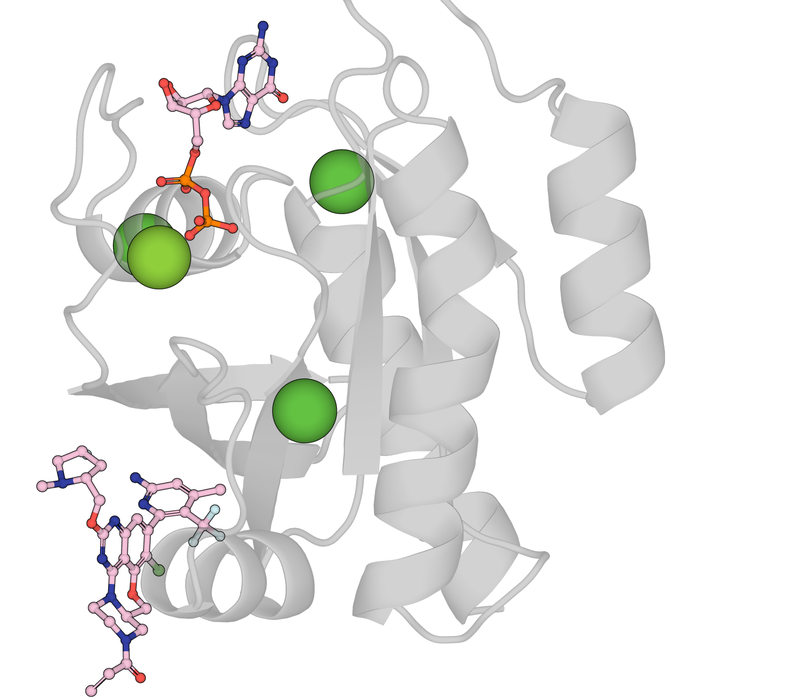}{PX1} \\
\hline

\gridimg{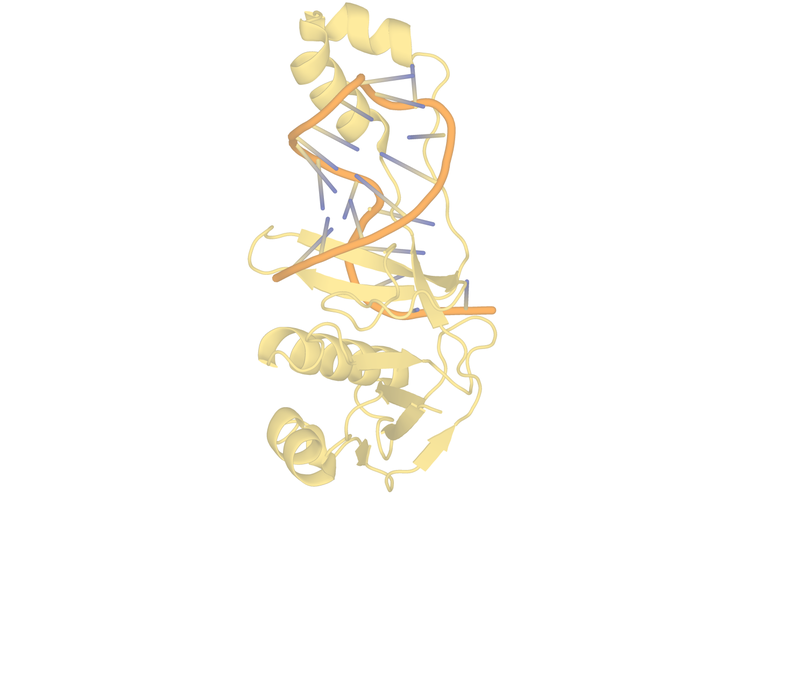}{7WKP - GT} &
\gridimg{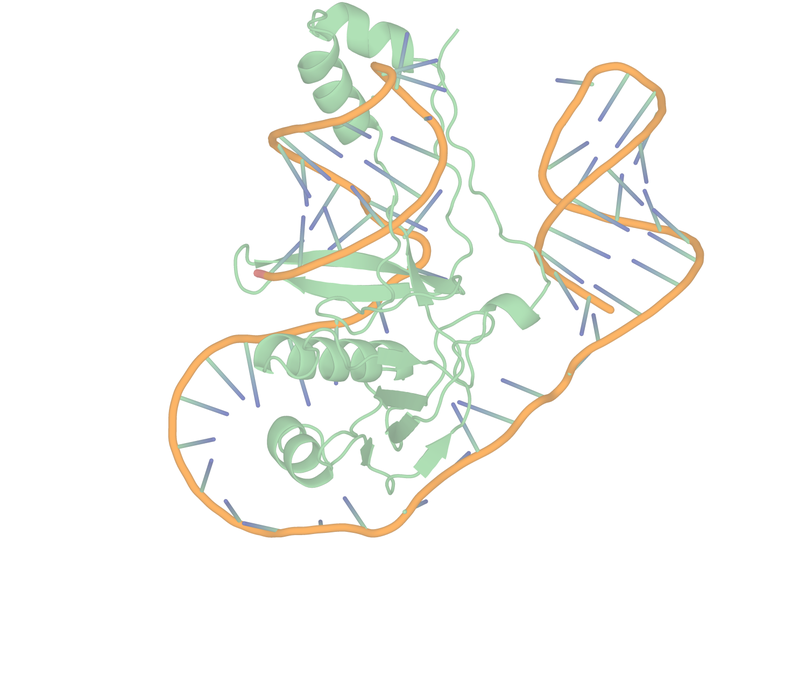}{\framework{}} &
\gridimg{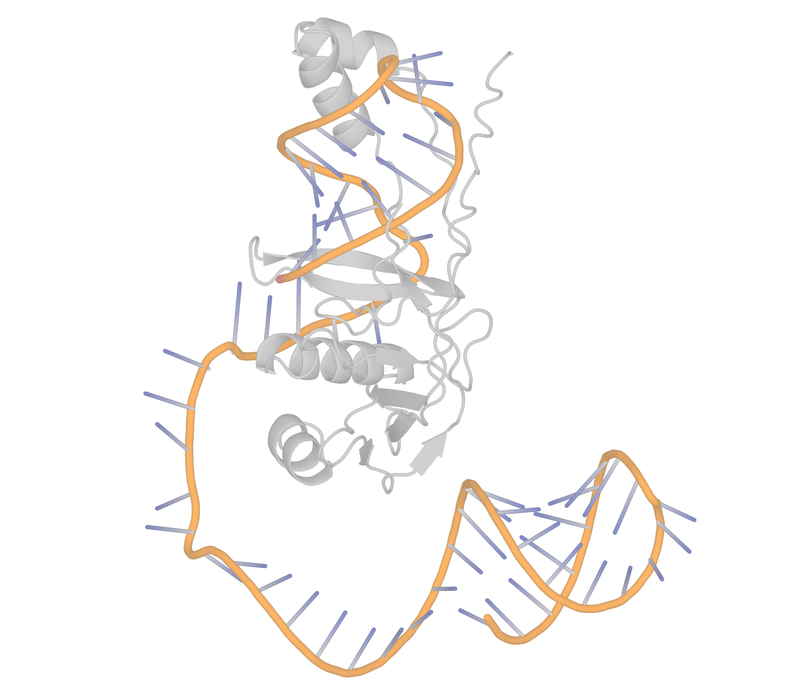}{AF3} &
\gridimg{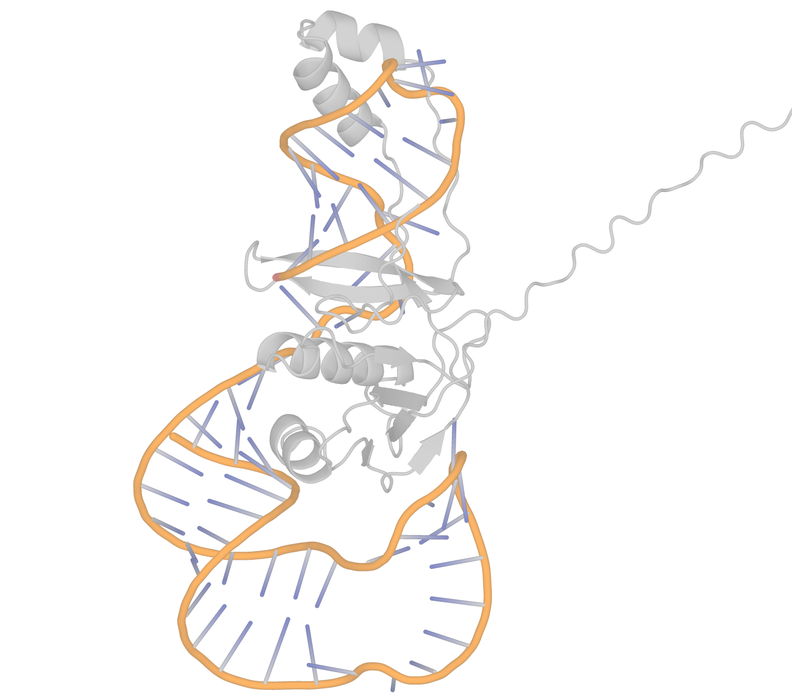}{PX1} \\
\hline

\gridimg{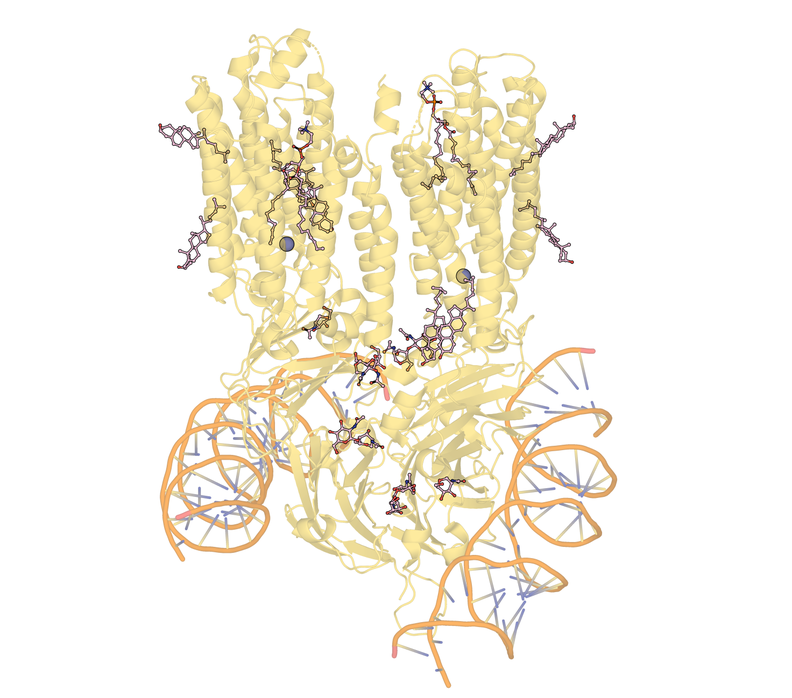}{8XC1 - GT} &
\gridimg{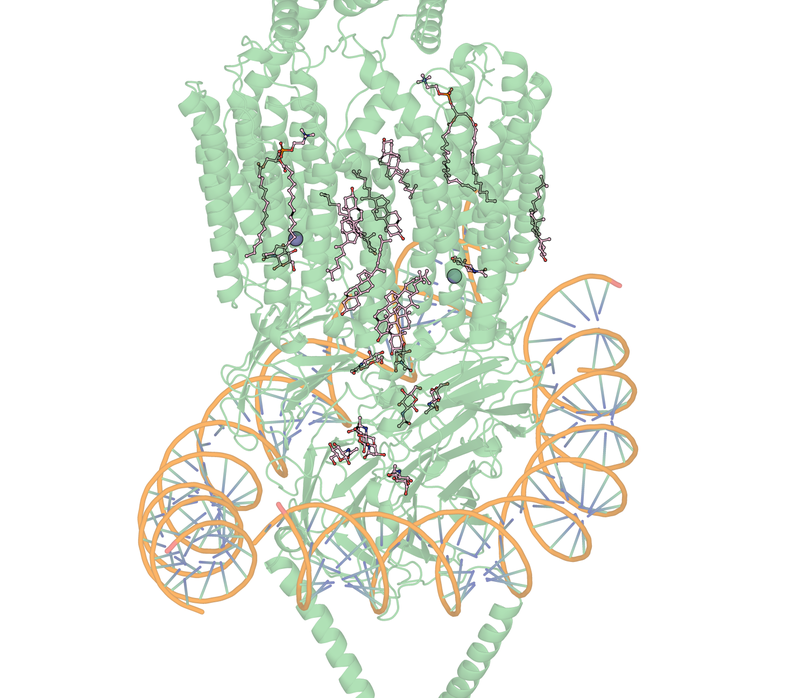}{\framework{}} &
\gridimg{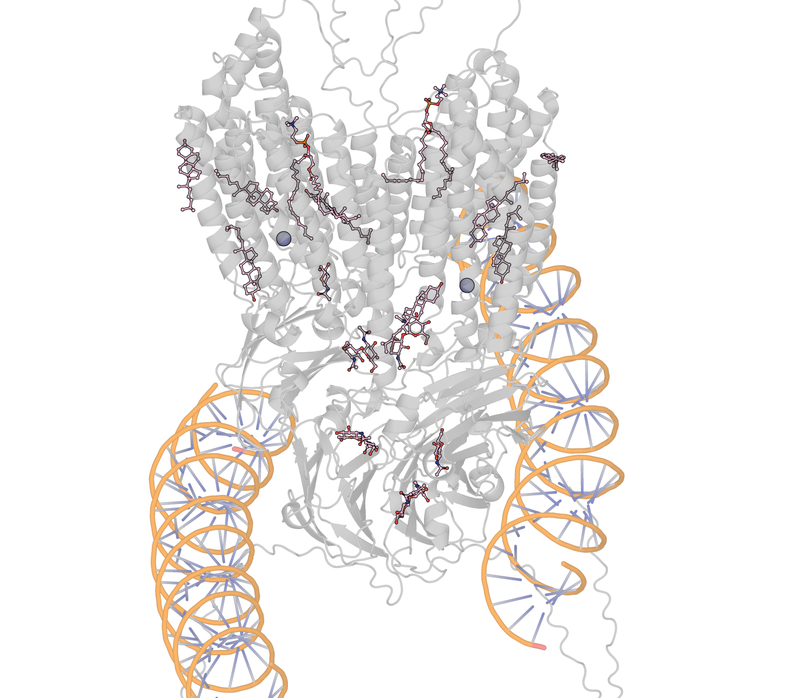}{AF3} &
\gridimg{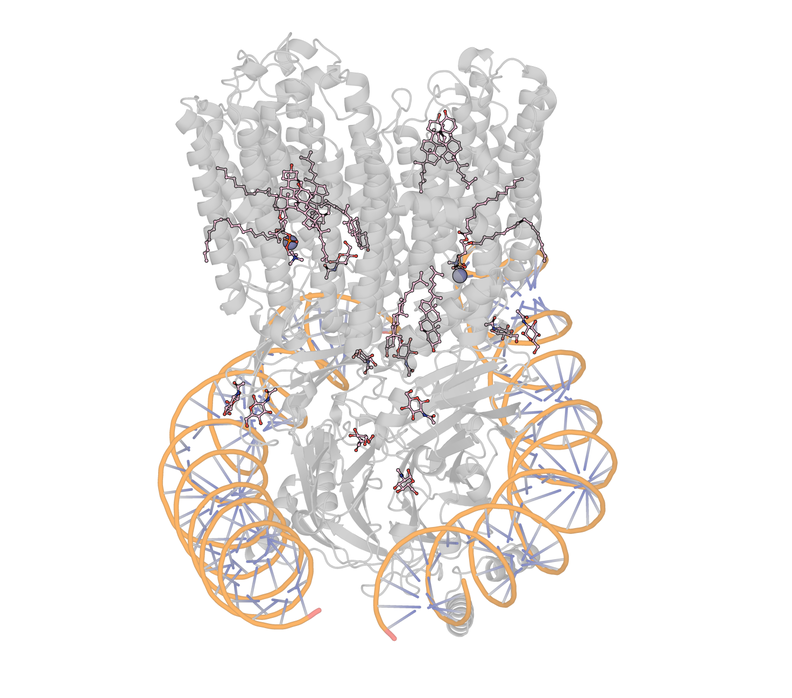}{PX1} \\
\hline

\gridimg{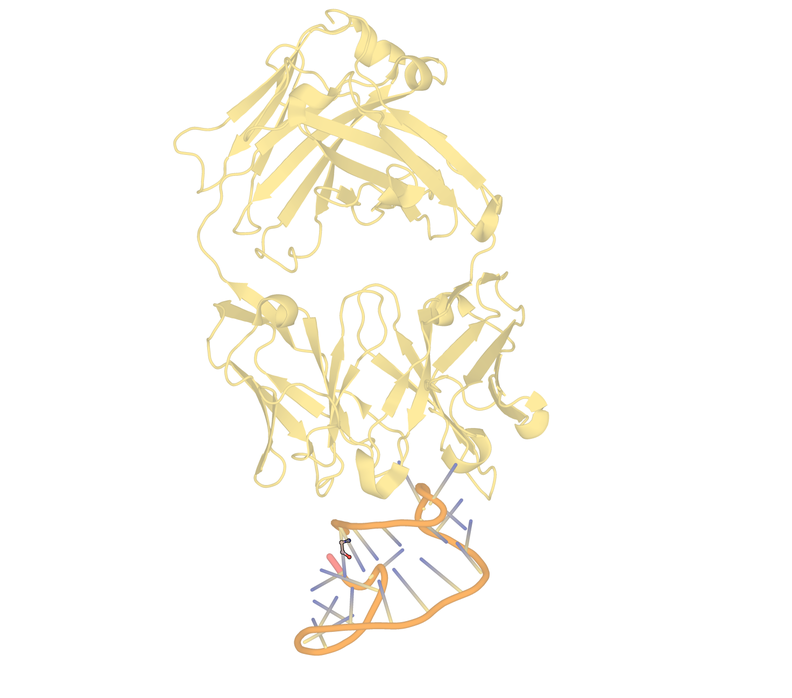}{9AUR - GT} &
\gridimg{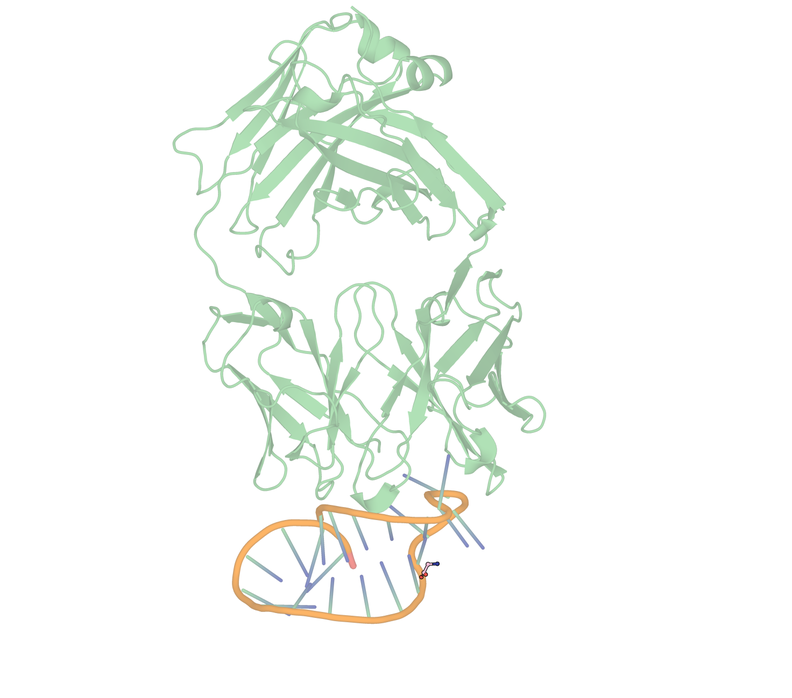}{\framework{}} &
\gridimg{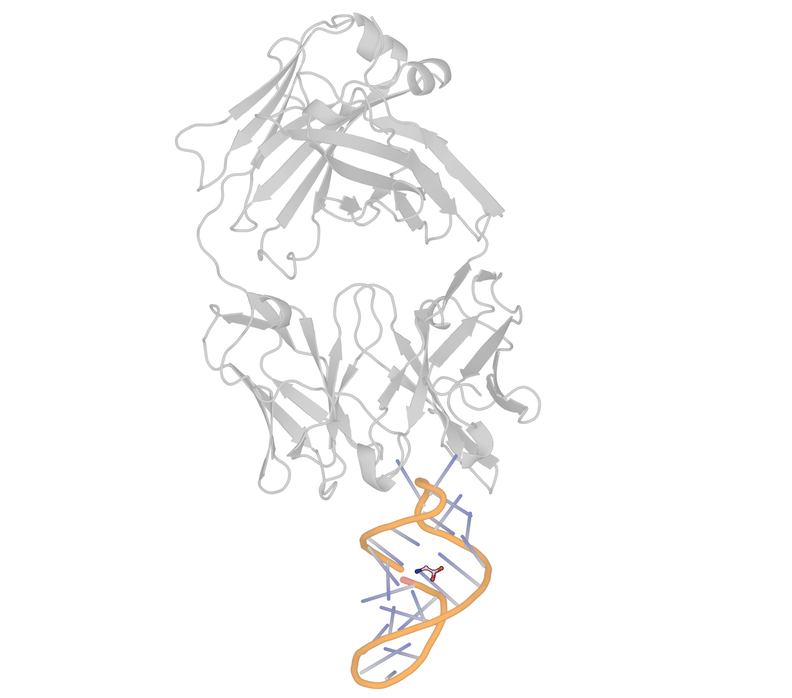}{AF3} &
\gridimg{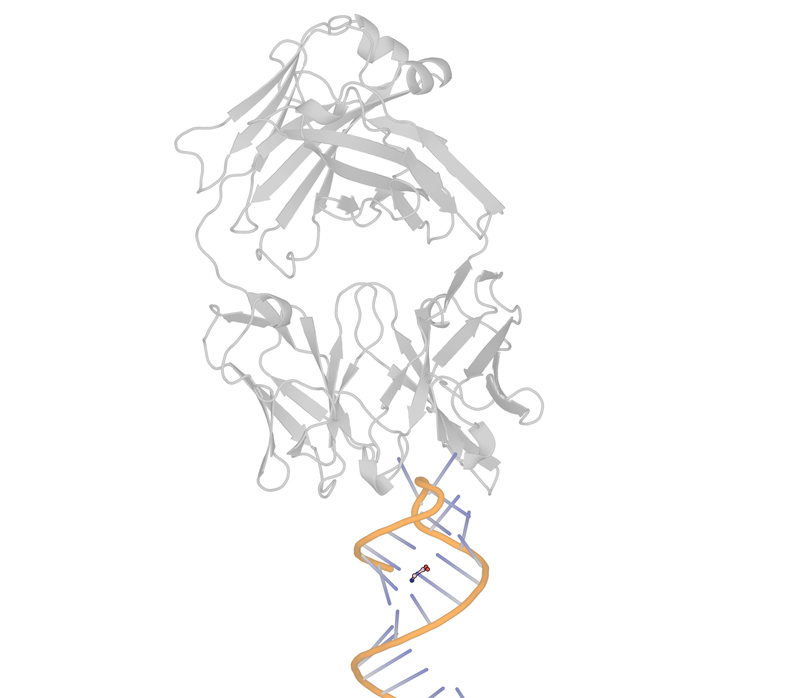}{PX1} \\
\hline

\gridimg{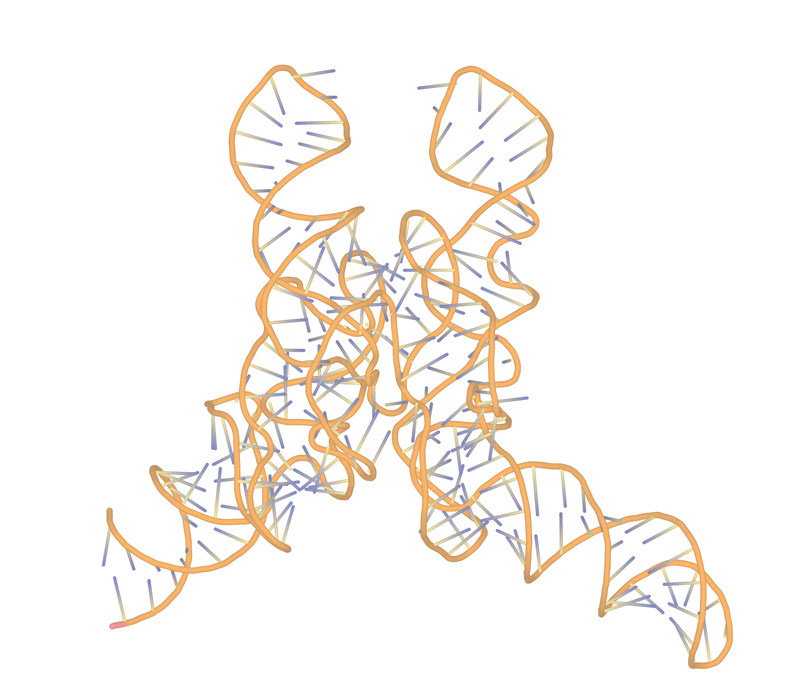}{9G7C - GT} &
\gridimg{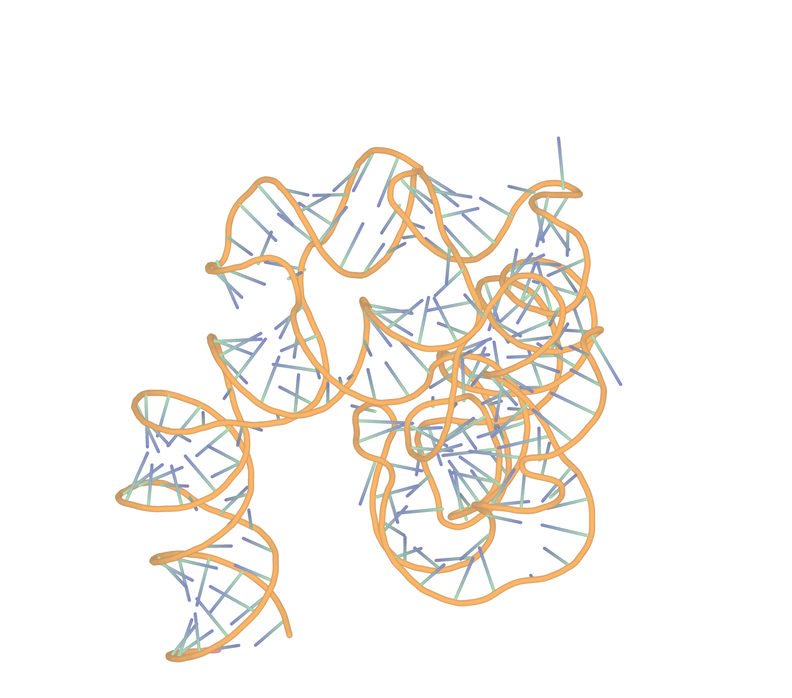}{\framework{}} &
\gridimg{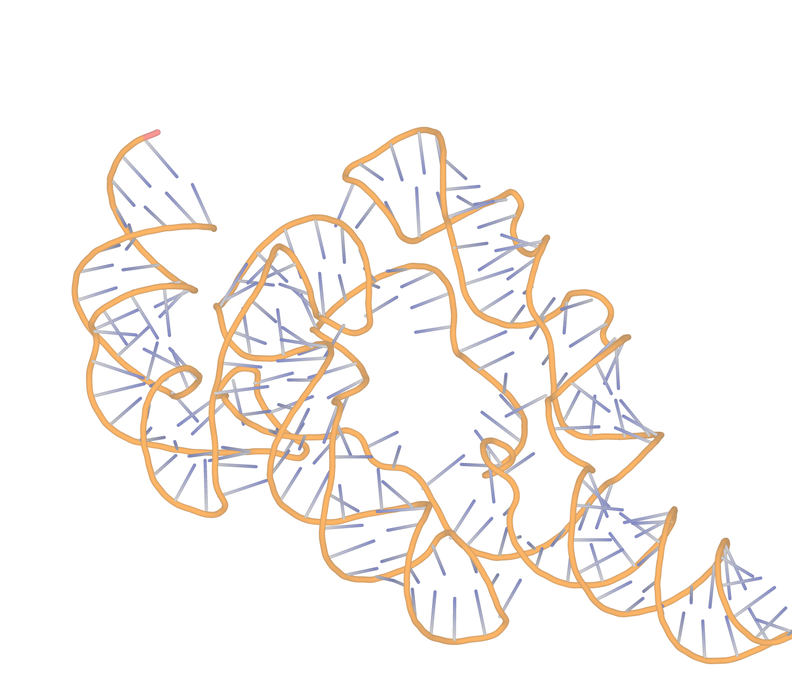}{AF3} &
\gridimg{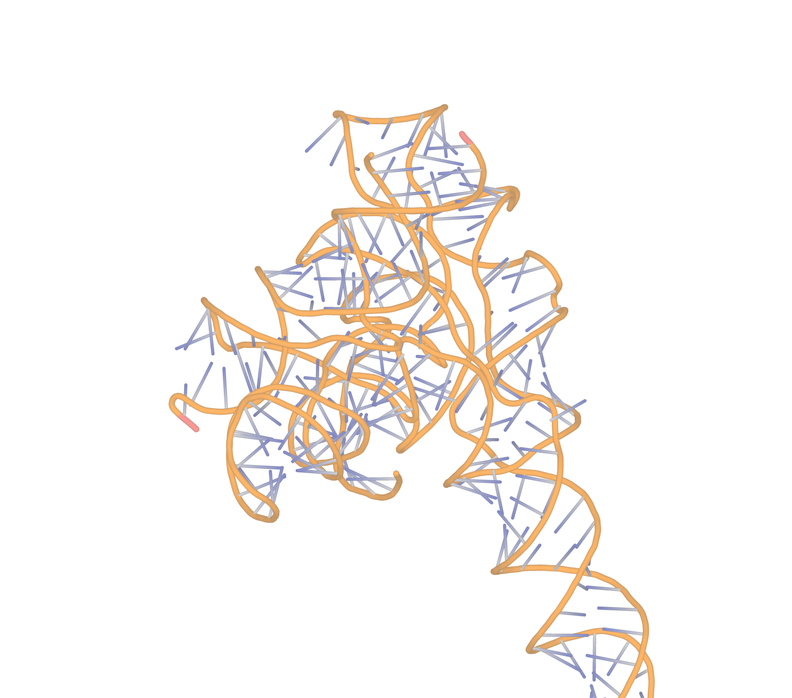}{PX1} \\
\hline

\gridimg{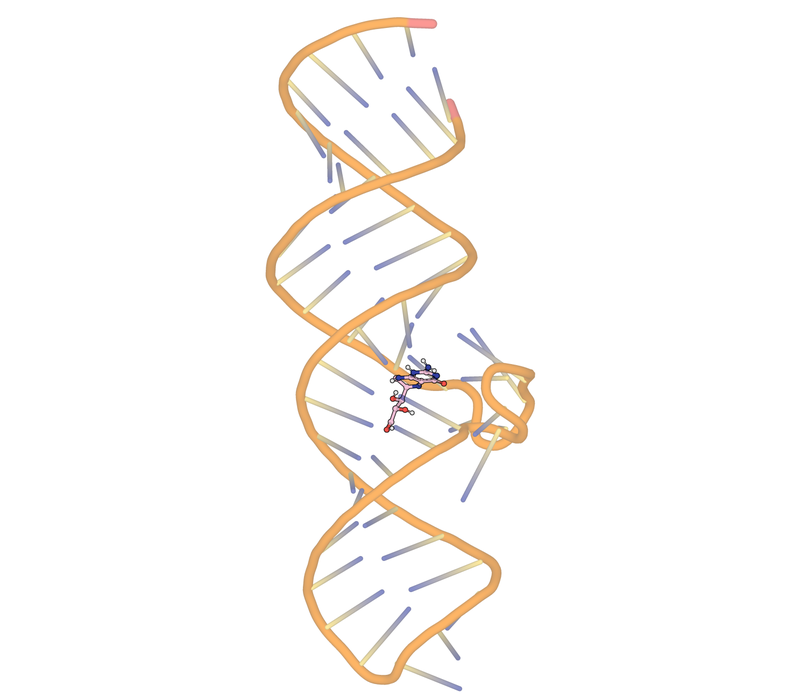}{7WII - GT} &
\gridimg{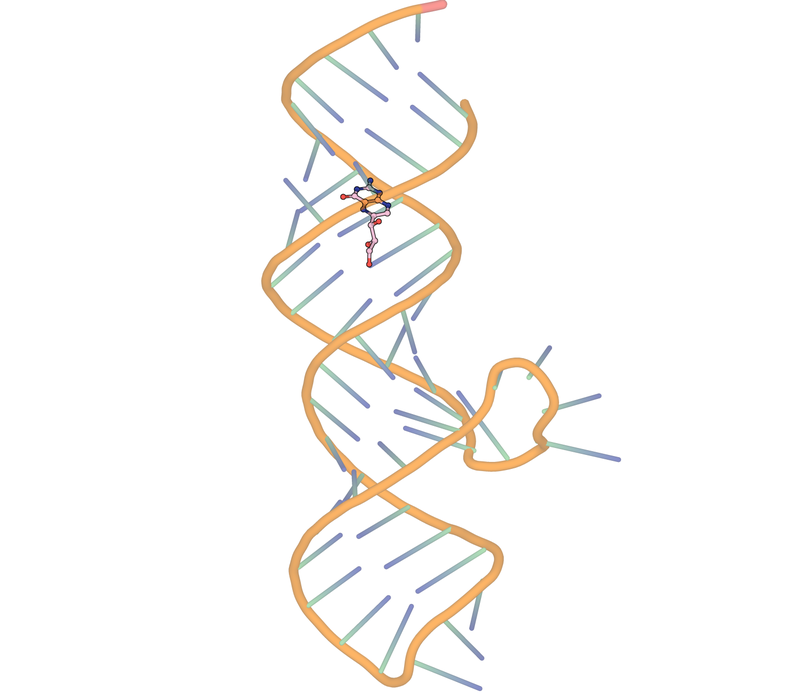}{\framework{}} &
\gridimg{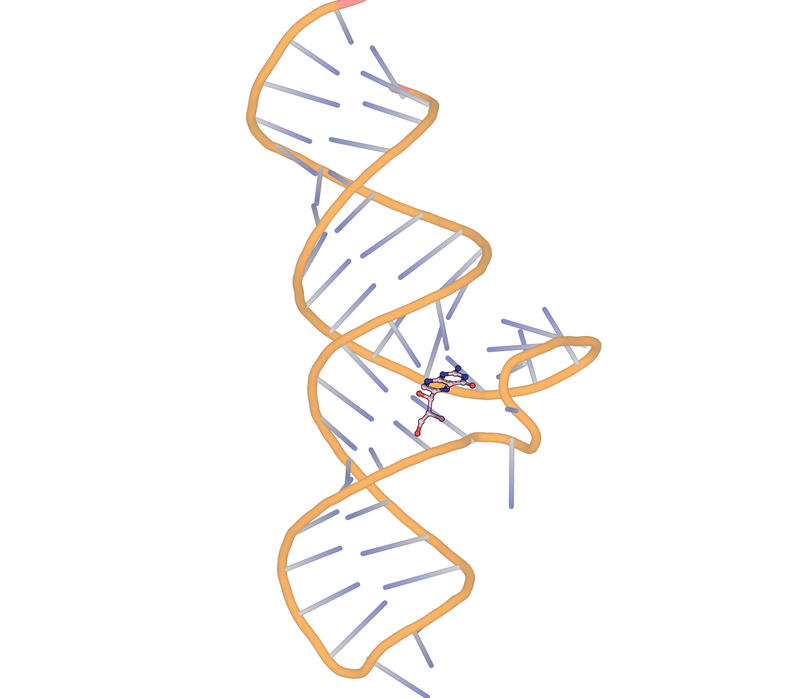}{AF3} &
\gridimg{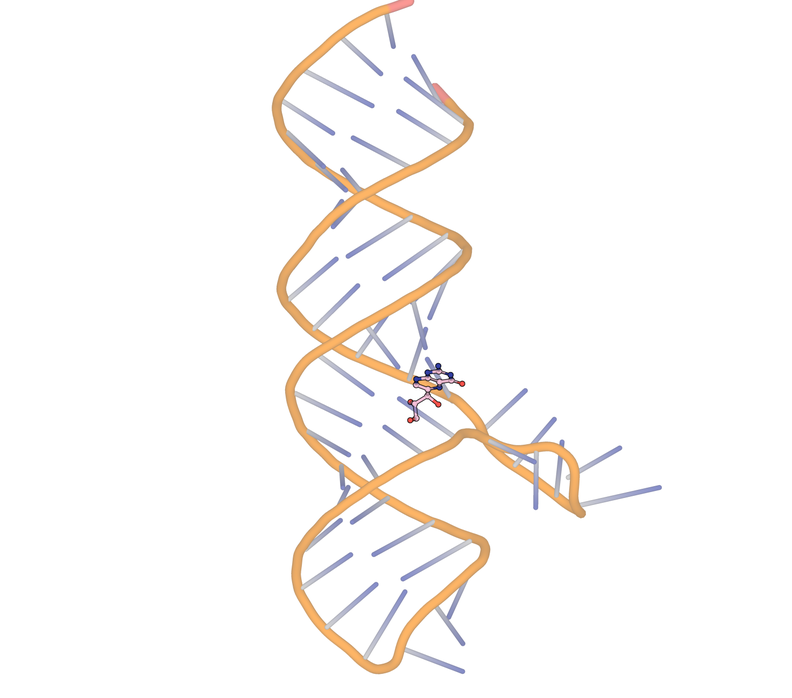}{PX1} \\
\hline

\end{longtable}
\end{center}

%% file: bibliography.bib
@article{karras2022elucidating,
  title={Elucidating the design space of diffusion-based generative models},
  author={Karras, Tero and Aittala, Miika and Aila, Timo and Laine, Samuli},
  journal={Advances in neural information processing systems},
  volume={35},
  pages={26565--26577},
  year={2022}
}

@article{jumper2021highly,
  title={Highly accurate protein structure prediction with AlphaFold},
  author={Jumper, John and Evans, Richard and Pritzel, Alexander and Green, Tim and Figurnov, Michael and Ronneberger, Olaf and Tunyasuvunakool, Kathryn and Bates, Russ and {\v{Z}}{\'\i}dek, Augustin and Potapenko, Anna and others},
  journal={nature},
  volume={596},
  number={7873},
  pages={583--589},
  year={2021},
  publisher={Nature Publishing Group UK London}
}

@article{bytedance2025protenix,
  title={Protenix-advancing structure prediction through a comprehensive AlphaFold3 reproduction},
  author={ByteDance AML AI4Science Team and Chen, Xinshi and Zhang, Yuxuan and Lu, Chan and Ma, Wenzhi and Guan, Jiaqi and Gong, Chengyue and Yang, Jincai and Zhang, Hanyu and Zhang, Ke and others},
  journal={BioRxiv},
  pages={2025--01},
  year={2025},
  publisher={Cold Spring Harbor Laboratory}
}

@article{song2020score,
  title={Score-based generative modeling through stochastic differential equations},
  author={Song, Yang and Sohl-Dickstein, Jascha and Kingma, Diederik P and Kumar, Abhishek and Ermon, Stefano and Poole, Ben},
  journal={arXiv preprint arXiv:2011.13456},
  year={2020}
}

@article{black2023training,
  title={Training diffusion models with reinforcement learning},
  author={Black, Kevin and Janner, Michael and Du, Yilun and Kostrikov, Ilya and Levine, Sergey},
  journal={arXiv preprint arXiv:2305.13301},
  year={2023}
}

@article{alford2017rosetta,
  title={The Rosetta all-atom energy function for macromolecular modeling and design},
  author={Alford, Rebecca F and Leaver-Fay, Andrew and Jeliazkov, Jeliazko R and O’Meara, Matthew J and DiMaio, Frank P and Park, Hahnbeom and Shapovalov, Maxim V and Renfrew, P Douglas and Mulligan, Vikram K and Kappel, Kalli and others},
  journal={Journal of chemical theory and computation},
  volume={13},
  number={6},
  pages={3031--3048},
  year={2017},
  publisher={ACS Publications}
}

@article{trott2010autodock,
  title={AutoDock Vina: improving the speed and accuracy of docking with a new scoring function, efficient optimization, and multithreading},
  author={Trott, Oleg and Olson, Arthur J},
  journal={Journal of computational chemistry},
  volume={31},
  number={2},
  pages={455--461},
  year={2010},
  publisher={Wiley Online Library}
}

@article{landrum2013rdkit,
  title={Rdkit documentation},
  author={Landrum, Greg},
  journal={Release},
  volume={1},
  number={1-79},
  pages={4},
  year={2013}
}

@article{bequignon2023papyrus,
  title={Papyrus: a large-scale curated dataset aimed at bioactivity predictions},
  author={Bequignon, Olivier JM and Bongers, Brandon J and Jespers, Willem and IJzerman, Adriaan P and van der Water, B and van Westen, Gerard JP},
  journal={Journal of cheminformatics},
  volume={15},
  number={1},
  pages={3},
  year={2023},
  publisher={Springer}
}

@article{alphafold3,
  title     = {Accurate structure prediction of biomolecular interactions with AlphaFold~3},
  author    = {Abramson, Josh and others},
  journal   = {Nature},
  year      = {2024},
}

@article {baek2024rosettafold,
	author = {Baek, Minkyung and McHugh, Ryan and Anishchenko, Ivan and Baker, David and DiMaio, Frank},
	title = {Accurate prediction of nucleic acid and protein-nucleic acid complexes using RoseTTAFoldNA},
	elocation-id = {2022.09.09.507333},
	year = {2022},
	doi = {10.1101/2022.09.09.507333},
	publisher = {Cold Spring Harbor Laboratory},
	URL = {https://www.biorxiv.org/content/early/2022/09/10/2022.09.09.507333},
	eprint = {https://www.biorxiv.org/content/early/2022/09/10/2022.09.09.507333.full.pdf},
	journal = {bioRxiv}
}

@article {boltz2024,
	author = {Wohlwend, Jeremy and Corso, Gabriele and Passaro, Saro and Getz, Noah and Reveiz, Mateo and Leidal, Ken and Swiderski, Wojtek and Atkinson, Liam and Portnoi, Tally and Chinn, Itamar and Silterra, Jacob and Jaakkola, Tommi and Barzilay, Regina},
	title = {Boltz-1 Democratizing Biomolecular Interaction Modeling},
	elocation-id = {2024.11.19.624167},
	year = {2025},
	doi = {10.1101/2024.11.19.624167},
	publisher = {Cold Spring Harbor Laboratory},
	URL = {https://www.biorxiv.org/content/early/2025/05/06/2024.11.19.624167},
	eprint = {https://www.biorxiv.org/content/early/2025/05/06/2024.11.19.624167.full.pdf},
	journal = {bioRxiv}
}

@article {chai2024,
	author = {Chai Discovery team and Boitreaud, Jacques and Dent, Jack and McPartlon, Matthew and Meier, Joshua and Reis, Vinicius and Rogozhonikov, Alex and Wu, Kevin},
	title = {Chai-1: Decoding the molecular interactions of life},
	elocation-id = {2024.10.10.615955},
	year = {2024},
	doi = {10.1101/2024.10.10.615955},
	publisher = {Cold Spring Harbor Laboratory},
	URL = {https://www.biorxiv.org/content/early/2024/10/11/2024.10.10.615955},
	eprint = {https://www.biorxiv.org/content/early/2024/10/11/2024.10.10.615955.full.pdf},
	journal = {bioRxiv}
}

@article{vskrinjar2025have,
  title={Have protein-ligand co-folding methods moved beyond memorisation?},
  author={{\v{S}}krinjar, Peter and Eberhardt, J{\'e}r{\^o}me and Durairaj, Janani and Schwede, Torsten},
  journal={BioRxiv},
  pages={2025--02},
  year={2025},
  publisher={Cold Spring Harbor Laboratory}
}

@article{evans2021protein,
  title={Protein complex prediction with AlphaFold-Multimer},
  author={Evans, Richard and O’Neill, Michael and Pritzel, Alexander and Antropova, Natasha and Senior, Andrew and Green, Tim and {\v{Z}}{\'\i}dek, Augustin and Bates, Russ and Blackwell, Sam and Yim, Jason and others},
  journal={biorxiv},
  pages={2021--10},
  year={2021},
  publisher={Cold Spring Harbor Laboratory}
}

@software{openfold3-preview,
  title = {OpenFold3-preview},
  author = {{The OpenFold3 Team}},
  year = {2025},
  version = {0.1.0},
  doi = {10.5281/zenodo.17485510},
  url = {https://github.com/aqlaboratory/openfold-3}
}

@article{watson2023novo,
  title={De novo design of protein structure and function with RFdiffusion},
  author={Watson, Joseph L and Juergens, David and Bennett, Nathaniel R and Trippe, Brian L and Yim, Jason and Eisenach, Helen E and Ahern, Woody and Borst, Andrew J and Ragotte, Robert J and Milles, Lukas F and others},
  journal={Nature},
  volume={620},
  number={7976},
  pages={1089--1100},
  year={2023},
  publisher={Nature Publishing Group UK London}
}

@article{corso2022diffdock,
  title={Diffdock: Diffusion steps, twists, and turns for molecular docking},
  author={Corso, Gabriele and St{\"a}rk, Hannes and Jing, Bowen and Barzilay, Regina and Jaakkola, Tommi},
  journal={arXiv preprint arXiv:2210.01776},
  year={2022}
}

@article{ouyang2022training,
  title={Training language models to follow instructions with human feedback},
  author={Ouyang, Long and Wu, Jeffrey and Jiang, Xu and Almeida, Diogo and Wainwright, Carroll and Mishkin, Pamela and Zhang, Chong and Agarwal, Sandhini and Slama, Katarina and Ray, Alex and others},
  journal={Advances in neural information processing systems},
  volume={35},
  pages={27730--27744},
  year={2022}
}

@article{fan2023dpok,
  title={Dpok: Reinforcement learning for fine-tuning text-to-image diffusion models},
  author={Fan, Ying and Watkins, Olivia and Du, Yuqing and Liu, Hao and Ryu, Moonkyung and Boutilier, Craig and Abbeel, Pieter and Ghavamzadeh, Mohammad and Lee, Kangwook and Lee, Kimin},
  journal={Advances in Neural Information Processing Systems},
  volume={36},
  pages={79858--79885},
  year={2023}
}

@inproceedings{wallace2024diffusion,
  title={Diffusion model alignment using direct preference optimization},
  author={Wallace, Bram and Dang, Meihua and Rafailov, Rafael and Zhou, Linqi and Lou, Aaron and Purushwalkam, Senthil and Ermon, Stefano and Xiong, Caiming and Joty, Shafiq and Naik, Nikhil},
  booktitle={Proceedings of the IEEE/CVF Conference on Computer Vision and Pattern Recognition},
  pages={8228--8238},
  year={2024}
}

@article{xu2023imagereward,
  title={Imagereward: Learning and evaluating human preferences for text-to-image generation},
  author={Xu, Jiazheng and Liu, Xiao and Wu, Yuchen and Tong, Yuxuan and Li, Qinkai and Ding, Ming and Tang, Jie and Dong, Yuxiao},
  journal={Advances in Neural Information Processing Systems},
  volume={36},
  pages={15903--15935},
  year={2023}
}

@article{xue2025dancegrpo,
  title={DanceGRPO: Unleashing GRPO on Visual Generation},
  author={Xue, Zeyue and Wu, Jie and Gao, Yu and Kong, Fangyuan and Zhu, Lingting and Chen, Mengzhao and Liu, Zhiheng and Liu, Wei and Guo, Qiushan and Huang, Weilin and others},
  journal={arXiv preprint arXiv:2505.07818},
  year={2025}
}

@article{liu2025flow,
  title={Flow-grpo: Training flow matching models via online rl},
  author={Liu, Jie and Liu, Gongye and Liang, Jiajun and Li, Yangguang and Liu, Jiaheng and Wang, Xintao and Wan, Pengfei and Zhang, Di and Ouyang, Wanli},
  journal={arXiv preprint arXiv:2505.05470},
  year={2025}
}

@article{guo2025deepseek,
  title={Deepseek-r1: Incentivizing reasoning capability in llms via reinforcement learning},
  author={Guo, Daya and Yang, Dejian and Zhang, Haowei and Song, Junxiao and Zhang, Ruoyu and Xu, Runxin and Zhu, Qihao and Ma, Shirong and Wang, Peiyi and Bi, Xiao and others},
  journal={arXiv preprint arXiv:2501.12948},
  year={2025}
}

@article{schulman2017proximal,
  title={Proximal policy optimization algorithms},
  author={Schulman, John and Wolski, Filip and Dhariwal, Prafulla and Radford, Alec and Klimov, Oleg},
  journal={arXiv preprint arXiv:1707.06347},
  year={2017}
}

@article{rafailov2023direct,
  title={Direct preference optimization: Your language model is secretly a reward model},
  author={Rafailov, Rafael and Sharma, Archit and Mitchell, Eric and Manning, Christopher D and Ermon, Stefano and Finn, Chelsea},
  journal={Advances in neural information processing systems},
  volume={36},
  pages={53728--53741},
  year={2023}
}

@article{friesner2004glide,
  title={Glide: a new approach for rapid, accurate docking and scoring. 1. Method and assessment of docking accuracy},
  author={Friesner, Richard A and Banks, Jay L and Murphy, Robert B and Halgren, Thomas A and Klicic, Jasna J and Mainz, Daniel T and Repasky, Matthew P and Knoll, Eric H and Shelley, Mee and Perry, Jason K and others},
  journal={Journal of medicinal chemistry},
  volume={47},
  number={7},
  pages={1739--1749},
  year={2004},
  publisher={ACS Publications}
}

@article{verdonk2003improved,
  title={Improved protein--ligand docking using GOLD},
  author={Verdonk, Marcel L and Cole, Jason C and Hartshorn, Michael J and Murray, Christopher W and Taylor, Richard D},
  journal={Proteins: Structure, Function, and Bioinformatics},
  volume={52},
  number={4},
  pages={609--623},
  year={2003},
  publisher={Wiley Online Library}
}

@article{kuntz1982geometric,
  title={A geometric approach to macromolecule-ligand interactions},
  author={Kuntz, Irwin D and Blaney, Jeffrey M and Oatley, Stuart J and Langridge, Robert and Ferrin, Thomas E},
  journal={Journal of molecular biology},
  volume={161},
  number={2},
  pages={269--288},
  year={1982},
  publisher={Elsevier}
}

@article{masters2025investigating,
  title={Investigating whether deep learning models for co-folding learn the physics of protein-ligand interactions},
  author={Masters, Matthew R and Mahmoud, Amr H and Lill, Markus A},
  journal={Nature Communications},
  volume={16},
  number={1},
  pages={8854},
  year={2025},
  publisher={Nature Publishing Group UK London}
}

@article{passaro2025boltz,
  title={Boltz-2: Towards accurate and efficient binding affinity prediction},
  author={Passaro, Saro and Corso, Gabriele and Wohlwend, Jeremy and Reveiz, Mateo and Thaler, Stephan and Somnath, Vignesh Ram and Getz, Noah and Portnoi, Tally and Roy, Julien and Stark, Hannes and others},
  journal={BioRxiv},
  year={2025}
}

@article{hayes2025simulating,
  title={Simulating 500 million years of evolution with a language model},
  author={Hayes, Thomas and Rao, Roshan and Akin, Halil and Sofroniew, Nicholas J and Oktay, Deniz and Lin, Zeming and Verkuil, Robert and Tran, Vincent Q and Deaton, Jonathan and Wiggert, Marius and others},
  journal={Science},
  volume={387},
  number={6736},
  pages={850--858},
  year={2025},
  publisher={American Association for the Advancement of Science}
}

@article{qiao2024state,
  title={State-specific protein--ligand complex structure prediction with a multiscale deep generative model},
  author={Qiao, Zhuoran and Nie, Weili and Vahdat, Arash and Miller III, Thomas F and Anandkumar, Animashree},
  journal={Nature Machine Intelligence},
  volume={6},
  number={2},
  pages={195--208},
  year={2024},
  publisher={Nature Publishing Group UK London}
}

@article{nakata2023end,
  title={End-to-end protein--ligand complex structure generation with diffusion-based generative models},
  author={Nakata, Shuya and Mori, Yoshiharu and Tanaka, Shigenori},
  journal={BMC bioinformatics},
  volume={24},
  number={1},
  pages={233},
  year={2023},
  publisher={Springer}
}

@inproceedings{hoogeboom2022equivariant,
  title={Equivariant diffusion for molecule generation in 3d},
  author={Hoogeboom, Emiel and Satorras, V{\i}ctor Garcia and Vignac, Cl{\'e}ment and Welling, Max},
  booktitle={International conference on machine learning},
  pages={8867--8887},
  year={2022},
  organization={PMLR}
}

@article{zhou2025guiding,
  title={Guiding Diffusion Models with Reinforcement Learning for Stable Molecule Generation},
  author={Zhou, Zhijian and An, Junyi and Liu, Zongkai and Shi, Yunfei and Zhang, Xuan and Cao, Fenglei and Qu, Chao and Qi, Yuan},
  journal={arXiv preprint arXiv:2508.16521},
  year={2025}
}

@article{wang2025proteinzero,
  title={ProteinZero: Self-Improving Protein Generation via Online Reinforcement Learning},
  author={Wang, Ziwen and Fan, Jiajun and Guo, Ruihan and Nguyen, Thao and Ji, Heng and Liu, Ge},
  journal={arXiv preprint arXiv:2506.07459},
  year={2025}
}

@article{ho2020denoising,
  title={Denoising diffusion probabilistic models},
  author={Ho, Jonathan and Jain, Ajay and Abbeel, Pieter},
  journal={Advances in neural information processing systems},
  volume={33},
  pages={6840--6851},
  year={2020}
}

@article{shao2024deepseekmath,
  title={Deepseekmath: Pushing the limits of mathematical reasoning in open language models},
  author={Shao, Zhihong and Wang, Peiyi and Zhu, Qihao and Xu, Runxin and Song, Junxiao and Bi, Xiao and Zhang, Haowei and Zhang, Mingchuan and Li, YK and Wu, Yang and others},
  journal={arXiv preprint arXiv:2402.03300},
  year={2024}
}

@article{gong2025protenix,
  title={Protenix-mini: Efficient structure predictor via compact architecture, few-step diffusion and switchable plm},
  author={Gong, Chengyue and Chen, Xinshi and Zhang, Yuxuan and Song, Yuxuan and Zhou, Hao and Xiao, Wenzhi},
  journal={arXiv preprint arXiv:2507.11839},
  year={2025}
}

@article{flachsenberg2023PDBScan,
  title={Redocking the PDB},
  author={Flachsenberg, Florian and Ehrt, Christiane and Gutermuth, Torben and Rarey, Matthias},
  journal={Journal of chemical information and modeling},
  volume={64},
  number={1},
  pages={219--237},
  year={2023},
  publisher={ACS Publications}
}

@article{seidel2023conforge,
  title={High-quality conformer generation with CONFORGE: algorithm and performance assessment},
  author={Seidel, Thomas and Permann, Christian and Wieder, Oliver and Kohlbacher, Stefan M and Langer, Thierry},
  journal={Journal of Chemical Information and Modeling},
  volume={63},
  number={17},
  pages={5549--5570},
  year={2023},
  publisher={ACS Publications}
}

@misc{CDPKit,
  author = {Seidel, Thomas},
  title = {Chemical Data Processing Toolkit source code repository},
  journal = {GitHub repository},
  year={2023},
  howpublished = {\url{https://github.com/molinfo-vienna/CDPKit}}
}

@article{smina,
	author = {Koes, David Ryan and Baumgartner, Matthew P. and Camacho, Carlos J.},
	date = {2013/08/26},
	doi = {10.1021/ci300604z},
	isbn = {1549-9596},
	journal = {Journal of Chemical Information and Modeling},
	journal1 = {Journal of Chemical Information and Modeling},
	journal2 = {J. Chem. Inf. Model.},
	month = {08},
	number = {8},
	pages = {1893--1904},
	publisher = {American Chemical Society},
	title = {Lessons Learned in Empirical Scoring with smina from the CSAR 2011 Benchmarking Exercise},
	type = {doi: 10.1021/ci300604z},
	url = {https://doi.org/10.1021/ci300604z},
	volume = {53},
	year = {2013},
	year1 = {2013}}

@article{quiroga2016vinardo,
  title={Vinardo: A scoring function based on autodock vina improves scoring, docking, and virtual screening},
  author={Quiroga, Rodrigo and Villarreal, Marcos A},
  journal={PloS one},
  volume={11},
  number={5},
  pages={e0155183},
  year={2016},
  publisher={Public Library of Science San Francisco, CA USA}
}

@misc{crowson_kdiffusion_2022,
  author = {Katherine Crowson},
  title = {k-diffusion},
  year = {2022},
  publisher = {GitHub},
  journal = {GitHub repository},
  howpublished = {\url{https://github.com/crowsonkb/k-diffusion}},
}

@article{xu2025benchmarking,
  title={Benchmarking all-atom biomolecular structure prediction with FoldBench},
  author={Xu, Sheng and Feng, Qiantai and Qiao, Lifeng and Wu, Hao and Shen, Tao and Cheng, Yu and Zheng, Shuangjia and Sun, Siqi},
  journal={Nature Communications},
  year={2025},
  publisher={Nature Publishing Group UK London}
}

@article{chen2010molprobity,
  title={MolProbity: all-atom structure validation for macromolecular crystallography},
  author={Chen, Vincent B and Arendall, W Bryan and Headd, Jeffrey J and Keedy, Daniel A and Immormino, Robert M and Kapral, Gary J and Murray, Laura W and Richardson, Jane S and Richardson, David C},
  journal={Biological crystallography},
  volume={66},
  number={1},
  pages={12--21},
  year={2010},
  publisher={International Union of Crystallography}
}

@article{buttenschoen2024posebusters,
  title={PoseBusters: AI-based docking methods fail to generate physically valid poses or generalise to novel sequences},
  author={Buttenschoen, Martin and Morris, Garrett M and Deane, Charlotte M},
  journal={Chemical Science},
  volume={15},
  number={9},
  pages={3130--3139},
  year={2024},
  publisher={Royal Society of Chemistry}
}

@article{haddox2025using,
  title={Using experimental results of protein design to guide biomolecular energy-function development},
  author={Haddox, Hugh K and Rocklin, Gabriel J and Motta, Francis C and Strickland, Devin and Halabiya, Samer F and Cordray, Cameron and Park, Hahnbeom and Klavins, Eric and Baker, David and DiMaio, Frank},
  journal={bioRxiv},
  pages={2025--12},
  year={2025},
  publisher={Cold Spring Harbor Laboratory}
}

@article{vazquez2024novo,
  title={De novo design of high-affinity binders of bioactive helical peptides},
  author={V{\'a}zquez Torres, Susana and Leung, Philip JY and Venkatesh, Preetham and Lutz, Isaac D and Hink, Fabian and Huynh, Huu-Hien and Becker, Jessica and Yeh, Andy Hsien-Wei and Juergens, David and Bennett, Nathaniel R and others},
  journal={Nature},
  volume={626},
  number={7998},
  pages={435--442},
  year={2024},
  publisher={Nature Publishing Group UK London}
}

@article{yu2025cath,
  title={CATH-ddG: towards robust mutation effect prediction on protein--protein interactions out of CATH homologous superfamily},
  author={Yu, Guanglei and Bi, Xuehua and Ma, Teng and Li, Yaohang and Wang, Jianxin},
  journal={Bioinformatics},
  volume={41},
  number={Supplement\_1},
  pages={i362--i372},
  year={2025},
  publisher={Oxford University Press}
}

@misc{Baumann2025OpenFreeEnergy,
	author = {Baumann, Hannah and Alibay, Irfan and Horton, Josh and Ries, Benjamin and Henry, Mike and Swope, William C and {Lili-Cao} and Tsidilkovski, Lev and {steinbt2} and Gapsys, Vytautas and Travitz, Alyssa and {Chaya Stern } and Bluck, Joe and {MCompChem} and Kl{\" a}hn, Marco and L{\" o}hr, Thomas and {alexanderhwilliams} and {benefrg} and {l045340} and {nupurbansal}},
	year = {2025},
	month = {oct 3},
	title = {OpenFreeEnergy/{IndustryBenchmarks2024}},
	url = {https://github.com/OpenFreeEnergy/IndustryBenchmarks2024},
	howpublished = {https://github.com/OpenFreeEnergy/IndustryBenchmarks2024},
}

@article{gilson2026assessment,
  title={Assessment of pharmaceutical protein--ligand pose and affinity predictions in CASP16},
  author={Gilson, Michael K and Eberhardt, Jerome and {\v{S}}krinjar, Peter and Durairaj, Janani and Robin, Xavier and Kryshtafovych, Andriy},
  journal={Proteins: Structure, Function, and Bioinformatics},
  volume={94},
  number={1},
  pages={249--266},
  year={2026},
  publisher={Wiley Online Library}
}

@article{jankauskaite2019skempi,
  title={SKEMPI 2.0: an updated benchmark of changes in protein--protein binding energy, kinetics and thermodynamics upon mutation},
  author={Jankauskait{\.e}, Justina and Jim{\'e}nez-Garc{\'\i}a, Brian and Dapk{\=u}nas, Justas and Fern{\'a}ndez-Recio, Juan and Moal, Iain H},
  journal={Bioinformatics},
  volume={35},
  number={3},
  pages={462--469},
  year={2019},
  publisher={Oxford University Press}
}

@article{williams2018molprobity,
  title={MolProbity: more and better reference data for improved all-atom structure validation},
  author={Williams, Christopher J and Headd, Jeffrey J and Moriarty, Nigel W and Prisant, Michael G and Videau, Lizbeth L and Deis, Lindsay N and Verma, Vishal and Keedy, Daniel A and Hintze, Bradley J and Chen, Vincent B and others},
  journal={Protein science},
  volume={27},
  number={1},
  pages={293--315},
  year={2018},
  publisher={Wiley Online Library}
}

@article{su2025iterative,
  title={Iterative Distillation for Reward-Guided Fine-Tuning of Diffusion Models in Biomolecular Design},
  author={Su, Xingyu and Li, Xiner and Uehara, Masatoshi and Kim, Sunwoo and Zhao, Yulai and Scalia, Gabriele and Hajiramezanali, Ehsan and Biancalani, Tommaso and Zhi, Degui and Ji, Shuiwang},
  journal={arXiv preprint arXiv:2507.00445},
  year={2025}
}

@article{yang2023uni,
  title={Uni-GBSA: an open-source and web-based automatic workflow to perform MM/GB (PB) SA calculations for virtual screening},
  author={Yang, Maohua and Bo, Zonghua and Xu, Tao and Xu, Bo and Wang, Dongdong and Zheng, Hang},
  journal={Briefings in Bioinformatics},
  volume={24},
  number={4},
  pages={bbad218},
  year={2023},
  publisher={Oxford University Press}
}

@article{Walters1999REOS,
title = {Recognizing molecules with drug-like properties},
journal = {Current Opinion in Chemical Biology},
volume = {3},
number = {4},
pages = {384-387},
year = {1999},
issn = {1367-5931},
doi = {https://doi.org/10.1016/S1367-5931(99)80058-1},
url = {https://www.sciencedirect.com/science/article/pii/S1367593199800581},
author = {W Patrick Walters and Ajay A Murcko and Mark A Murcko}
}

@article{Liu2024BindingDB,
    author = {Liu, Tiqing and Hwang, Linda and Burley, Stephen K and Nitsche, Carmen I and Southan, Christopher and Walters, W Patrick and Gilson, Michael K},
    title = {BindingDB in 2024: a FAIR knowledgebase of protein-small molecule binding data},
    journal = {Nucleic Acids Research},
    volume = {53},
    number = {D1},
    pages = {D1633-D1644},
    year = {2025},
    month = {01},
    issn = {1362-4962},
    doi = {10.1093/nar/gkae1075},
    url = {https://doi.org/10.1093/nar/gkae1075},
    eprint = {https://academic.oup.com/nar/article-pdf/53/D1/D1633/60785339/gkae1075.pdf},
}

@article{wan2026reliability,
  title={On the Reliability of AI Methods in Drug Discovery: Evaluation of Boltz-2 for Structure and Binding Affinity Prediction},
  author={Wan, Shunzhou and Zhang, Xibei and Xue, Xiao and Coveney, Peter V},
  journal={arXiv preprint arXiv:2603.05532},
  year={2026}
}

@article{graff2021accelerating,
  title={Accelerating high-throughput virtual screening through molecular pool-based active learning},
  author={Graff, David E and Shakhnovich, Eugene I and Coley, Connor W},
  journal={Chemical science},
  volume={12},
  number={22},
  pages={7866--7881},
  year={2021},
  publisher={Royal Society of Chemistry}
}

@article{wang2024fine,
  title={Fine-tuning discrete diffusion models via reward optimization with applications to dna and protein design},
  author={Wang, Chenyu and Uehara, Masatoshi and He, Yichun and Wang, Amy and Biancalani, Tommaso and Lal, Avantika and Jaakkola, Tommi and Levine, Sergey and Wang, Hanchen and Regev, Aviv},
  journal={arXiv preprint arXiv:2410.13643},
  year={2024}
}

@article{protenix2026protenix,
  title={Protenix-v1: Toward high-accuracy open-source biomolecular structure prediction},
  author={Protenix Team and Zhang, Yuxuan and Gong, Chengyue and Zhang, Hanyu and Ma, Wenzhi and Liu, Zhenyu and Chen, Xinshi and Guan, Jiaqi and Wang, Lan and Yang, Yanping and others},
  journal={bioRxiv},
  pages={2026--02},
  year={2026},
  publisher={Cold Spring Harbor Laboratory}
}

@article{bushuiev2023learning,
  title={Learning to design protein-protein interactions with enhanced generalization},
  author={Bushuiev, Anton and Bushuiev, Roman and Kouba, Petr and Filkin, Anatolii and Gabrielova, Marketa and Gabriel, Michal and Sedlar, Jiri and Pluskal, Tomas and Damborsky, Jiri and Mazurenko, Stanislav and others},
  journal={arXiv preprint arXiv:2310.18515},
  year={2023}
}

@article{mcnutt2021gnina,
  title={GNINA 1.0: molecular docking with deep learning},
  author={McNutt, Andrew T and Francoeur, Paul and Aggarwal, Rishal and Masuda, Tomohide and Meli, Rocco and Ragoza, Matthew and Sunseri, Jocelyn and Koes, David Ryan},
  journal={Journal of cheminformatics},
  volume={13},
  number={1},
  pages={43},
  year={2021},
  publisher={Springer}
}

@inproceedings{pei2025enhancing,
  title={Enhancing AlphaFold3 for Protein-Ligand Co-Folding via Reinforcement Learning},
  author={Pei, Yu and Song, Yuxuan and Zhang, Zhilong and Qiu, Keyue and Zhou, Hao and Ma, Wei-Ying},
  booktitle={ICML 2025 Generative AI and Biology (GenBio) Workshop}
}

@misc{marlowe2025,
  author       = {Kapfer, Craig and Stine, Kurt and Narasimhan, Balasubramanian and Mentzel, Christopher and Candès, Emmanuel},
  title        = {Marlowe: Stanford's GPU-based Computational Instrument},
  year         = 2025,
  publisher    = {Zenodo},
  doi          = {10.5281/zenodo.14751899},
  url          = {https://doi.org/10.5281/zenodo.14751899}
}
